\documentclass[final,5p,times,twocolumn,number]{elsarticle}

\usepackage{amsmath}
\usepackage{amssymb}
\usepackage{graphicx}
\usepackage{comment}

\biboptions{square,sort&compress}

\journal{Nuclear Physics A}

\begin{document}

\begin{frontmatter}

\title{Double Helix Level Scheme of $^{170}$Yb Nucleus: The Mesoscopic Paradigm}

\author[TAMU]{N. Nica\corref{cor1}}
\ead{nica@tamu.edu}
\author[Reston]{E.M. Nica}
  
  \cortext[cor1]{Corresponding author.}

  \address[TAMU]{Cyclotron Institute, Texas A\&M University, College Station, Texas 77843, USA}

 \address[Reston]{Metron, Inc., Reston, Virginia 20190, USA}

\begin{abstract}

The Double Helix representation of nuclear rotational states, previously developed for odd-mass nuclei, is extended to the even-even nucleus $^{170}$Yb. The experimentally established rotational structures are reorganized into a Double Helix Level Scheme (DHLS) on the basis of regularities in the observed $\gamma$-ray transition energies and their reduction to an idealized rotational ensemble characterized by a common energy granularity, a hitherto overlooked experimental property that we termed \emph{Repeatability}. The successful construction of the DHLS for $^{170}$Yb
provides an important test of the generality of the
approach beyond odd-mass nuclei and establishes a
methodological basis for systematic investigations
of nuclear rotational structures. Our generalized Bohr--Mottelson parametrization underlying the construction separates the rotational dynamics into macroscopic ($2I$), mesoscopic ($k$), and microscopic ($k'$) contributions. The extension to $^{170}$Yb supports the interpretation of the Double Helix as the average semiclassical mesoscopic metatrajectory of the collective rotational motion of bulk nuclear matter, intermediate between microscopic intrinsic dynamics and the macroscopic collective rotor description. The resulting geometrical construction exhibits a remarkable correspondence with signature and parity quantum numbers, with each helix accommodating two complementary signature–parity combinations, suggesting a deeper physical organization. The results further motivate extending the Double Helix Level Schemes over many cases. Such a ``cartography'' of nuclear rotation may reveal mesoscopic and microscopic regularities that are not readily apparent in conventional level schemes and may ultimately provide new empirical constraints for microscopic descriptions of nuclear rotational motion.

\end{abstract}



\end{frontmatter}

\clearpage

\tableofcontents
\listoftables
\listoffigures

\clearpage

\section{Introduction}
\label{Introduction}

In our previous works~\cite{Nica2024_1,Nica2024_2}, we
revisited the organization of rotational level schemes in well-deformed
nuclei on the basis of an additional experimentally observed granularity of
the $\gamma$-ray transition energies, termed \emph{Repeatability}, and
developed the Double Helix Level Scheme (DHLS) representation for
$^{171}$Yb. In the present work, this approach is reexamined and extended to
the even-even nucleus $^{170}$Yb.

It is particularly noteworthy that a double-helix
geometry has recently emerged independently in a
different domain of nuclear structure physics, namely
in the analysis of nuclear masses by Richardson
et al.~\cite{Richardson2026}. Although the two approaches
address different nuclear observables and employ
different methodologies, the independent emergence of
a similar geometrical organization is remarkable and
motivates further investigation of double-helix
structures in nuclear physics.

Two complementary limiting pictures have played a central role in the
development of nuclear structure physics. At the microscopic level, the shell
model describes the nucleus in terms of individual nucleonic degrees of
freedom moving in an average potential, supplemented by residual interactions
that determine the detailed many-body structure. At the macroscopic level,
the liquid-drop picture largely ignores the microscopic details and describes
the nucleus in terms of bulk nuclear matter, whose collective properties
determine its equilibrium shape, deformation, and global dynamics. The two 
descriptions emphasize opposite limits: the microscopic
picture individualizes the nucleonic motion, whereas the macroscopic picture
incorporates the individual degrees of freedom into the collective behavior
of the nuclear system.

The experimental observation of rotational bands and their characteristic
$I(I+1)$ energy dependence provided the basis for the unified
Bohr--Mottelson description~\cite{Bohr--Mottelson}, where microscopic
intrinsic structure is coupled to macroscopic collective rotation of the
deformed nucleus. The intrinsic configuration determines the 
characteristic quantum numbers of a rotational band, while its higher-spin
members are generated by collective rotation built upon that intrinsic
structure. The resulting framework provides one of the most successful
connections between microscopic and macroscopic descriptions of atomic
nuclei.

For an ideal rotational band, the collective level energies follow a
quadratic $cI(I+1)$ dependence, where $I$ is the total angular momentum and
$c$ is inversely related to the moment of inertia. Taking $c$ as constant
corresponds to an idealized rotor with a fixed moment of inertia. The
associated $\gamma$-ray transition energies are then linear functions of
$I$, and consecutive $\Delta I=2$ intraband transitions are separated by
the constant quantity $8c$ in a $\gamma$-ray spectrum. 
The ideal Bohr--Mottelson rotational band
therefore possesses a characteristic $8c$ energy granularity.

Real rotational bands depart from this ideal limit because their moments of
inertia evolve with angular momentum as the intrinsic nuclear structure
changes. Nevertheless, the ideal regularity can survive on average when an
effective moment of inertia is used to characterize the collective
rotational behavior. Experimentally, such an effective moment of inertia
can also be related to the average separation of rotational ridges in
coincidence matrices~\cite{1992HE05,2002BR10}. Thus, although individual
transition energies fluctuate around the ideal-rotor values, an underlying
average rotational granularity remains experimentally meaningful.

When the ensemble of rotational bands is considered, the standard rotor
relations imply an $8c$ granularity for transitions belonging to bands of
the same signature and a $4c$ separation when bands of opposite signature
are included. A $4c$ overall granularity is therefore naturally expected
from the conventional rotational organization. Differential analyses of
experimental $\gamma$-ray coincidences, however, reveal an additional and
finer regularity. In particular, the analysis of $^{171}$Yb reported in
Ref.~\cite{Nica2024_2} exhibited a pronounced $2c$ granularity, or
equidistance property, beyond the $8c$ and $4c$ structure expected from the
conventional ideal-rotor organization. This experimentally observed pattern
was termed \emph{Repeatability}.

An important aspect of the present approach is the observational origin of
this result. The $2c$ Repeatability was not introduced as an assumption but 
naturally emerged when the experimental
rotational data were examined through differential correlations between
measured $\gamma$-ray energies. As is well known, a different view
of existing experimental data can reveal a previously unrecognized
regularity and thereby introduce a new empirical constraint on their
physical description.

This distinction is particularly important for the interpretation of the
Double Helix. It should not be
understood as a substitute for a microscopic description. Rather, the
observation precedes the question of its microscopic origin. The first
experimental problem is to establish whether the $2c$ Repeatability
constitutes a recurrent property of rotational spectra and to determine
what it implies. It permits the rotational bands of a nucleus to be
treated as a single organized ensemble rather than as individual
sequences. The resulting generalized Bohr--Mottelson parametrization
provides the empirical basis from which the Double Helix Level Scheme
emerges.

The present work investigates this organization in the even-even nucleus
$^{170}$Yb. The even-even case provides an important test of whether the
Repeatability and Double Helix structures previously identified in an
odd-mass nucleus represent more general properties of high-spin rotational
spectra. The analysis therefore directly follows the observational sequence
established above, from the experimentally identified $2c$ Repeatability to
the generalized rotational parametrization and the resulting compact and unified 
geometrical representation.

As shown below, this generalization leads to a direct correspondence
between the experimentally observed $2c$ energy scale, the integer-number
organization of the generalized average bands, and their 
geometrical representation on the Double Helix. This additional organization
does not contradict but rather supplements the established microscopic and
collective descriptions of nuclear rotation. The conventional
$8c$ ideal-rotor periodicity, for example, is retained within the finer $2c$
organization rather than replaced by it.

The longer-term objective of this approach is the construction of a
systematic \emph{cartography}\footnote{We use the term cartography here 
for the systematic exploration of the properties of the experimental rotational 
trajectories in the complementary DH representations.} of Double Helix Level 
Schemes over broad sets of nuclei. This can establish the generality of the $2c$ 
Repeatability property and its associated mesoscopic implications for nuclear 
structure, identify additional microscopic and mesoscopic patterns that are 
difficult to recognize in conventional level schemes, and ultimately provide
additional empirical constraints for microscopic descriptions of nuclear
rotation. The $2c$ Repeatability therefore represents a previously unrecognized
empirical constraint on collective nuclear rotation whose physical origin
remains to be established. The present $^{170}$Yb analysis represents one step toward this
objective.

Beyond the construction of the average Double Helix structure, the
present analysis is extended in three successive directions. First, the
experimental rotational bands are tracked as real trajectories on the
DHLS, revealing the correlated motion of the ensemble with local changes of
rotational direction (backbending). Second, these trajectories are examined through
their local phase evolution, providing a representation
of the departures from the ideal Double Helix motion. Third, the
generalized angular-momentum representation isolates cumulative
$k'$ contributions, providing a measure of the influence of these contributions associated
with microscopic degrees of freedom. Together, these three
aspects of investigation establish the basis for an intranuclear cartography of
rotational motion in $^{170}$Yb.

The present work builds directly on the methodology and geometrical construction
developed in Refs.~\cite{Nica2024_1,Nica2024_2}. Although these studies
were applied specifically to the odd-mass $^{171}$Yb nucleus, the general Double Helix
construction was formulated for both even- and odd-mass nuclei.
Ref.~\cite{Nica2024_1} provides the detailed construction of the Double Helix from the
$2c$ Repeatability and therefore serves as the principal methodological reference for the
present analysis. Reference~\cite{Nica2024_2} emphasizes the first experimental
manifestation of Repeatability in the differential ``bitmap'' distributions of measured
$\gamma$-ray coincidences. This article introduces a mesoscopic empirical link 
between the two familiar macroscopic and microscopic limits. It also provides the 
first even-even test of this feature.

An additional objective of the present work is to
provide a detailed methodological reference for
the construction and analysis of Double Helix Level
Schemes in other nuclei. The various complementary
representations and analytical procedures presented
here are intended to facilitate systematic comparative
studies of nuclear rotational structures and the
development of a broader cartography of nuclear rotation.

\section{Double Helix representation and generalized Bohr--Mottelson parametrization}
\label{sec:DH_parameterization}

\subsection{Ideal-rotor granularity}

The starting point is the standard energy dependence of an ideal rotational
band,
\begin{equation}
 E(I)=cI(I+1),
 \label{eq:BM_levels}
\end{equation}
where $c$ is the rotational energy parameter defined as the inverse of the
second moment of inertia $\Im_{}^{(2)}$, $c=\hbar^2/2\Im_{}^{(2)}$. 
For consecutive $\Delta I=2$ transitions,
\begin{equation}
 E_\gamma(I)
 =E(I)-E(I-2)
 =2c(2I-1),
 \label{eq:BM_gamma}
\end{equation}
and consequently
\begin{equation}
 \Delta E_\gamma
 =E_\gamma(I)-E_\gamma(I-2)
 =8c.
 \label{eq:BM_delta}
\end{equation}
The same ideal-rotor property can therefore be expressed in three equivalent
ways: a quadratic $I(I+1)$ dependence of the level energies, a linear
dependence of $E_\gamma$ on $I$, and a constant $8c$ spacing of consecutive
in-band $\gamma$-ray energies.

The constant-$c$ limit represents an idealized rotational sequence with a
fixed effective moment of inertia, such as that of a rigid body, $\Im_{rig}^{(2)}$. 
Real rotational bands deviate from this
limit because their moments of inertia vary as intrinsic structure evolves.
The $8c$ relation should consequently be understood here as an average
granularity characterizing the idealized collective rotational motion 
that corresponds to the effective moment of inertia, $\Im_{eff}^{(2)}$, 
which describes the average rotational motion of the whole nucleus rather
than as an exact property of every experimental transition.

\subsection{Experimental Repeatability}
\label{Experimental Repeatability}

To investigate the granularity of the rotational spectrum independently of
the conventional band representation, the experimental coincidence energies
can be considered as a set of pairs
$(E_{\gamma,i}^{x},E_{\gamma,i}^{y})$. Differences between any two
coincidence pairs,
\begin{equation}
 (\Delta E_{\gamma}^{x},\Delta E_{\gamma}^{y})
 =
 (E_{\gamma,i}^{x}-E_{\gamma,j}^{x},
  E_{\gamma,i}^{y}-E_{\gamma,j}^{y}),
 \label{eq:differential_bitmap}
\end{equation}
generate a differential two-dimensional distribution. Because only the
energies of the experimental coincidences are used, rather than the original
coincidence intensities, this distribution will be referred to here as a
differential ``bitmap.''

\begin{figure*}[h]
\includegraphics[scale=0.35]{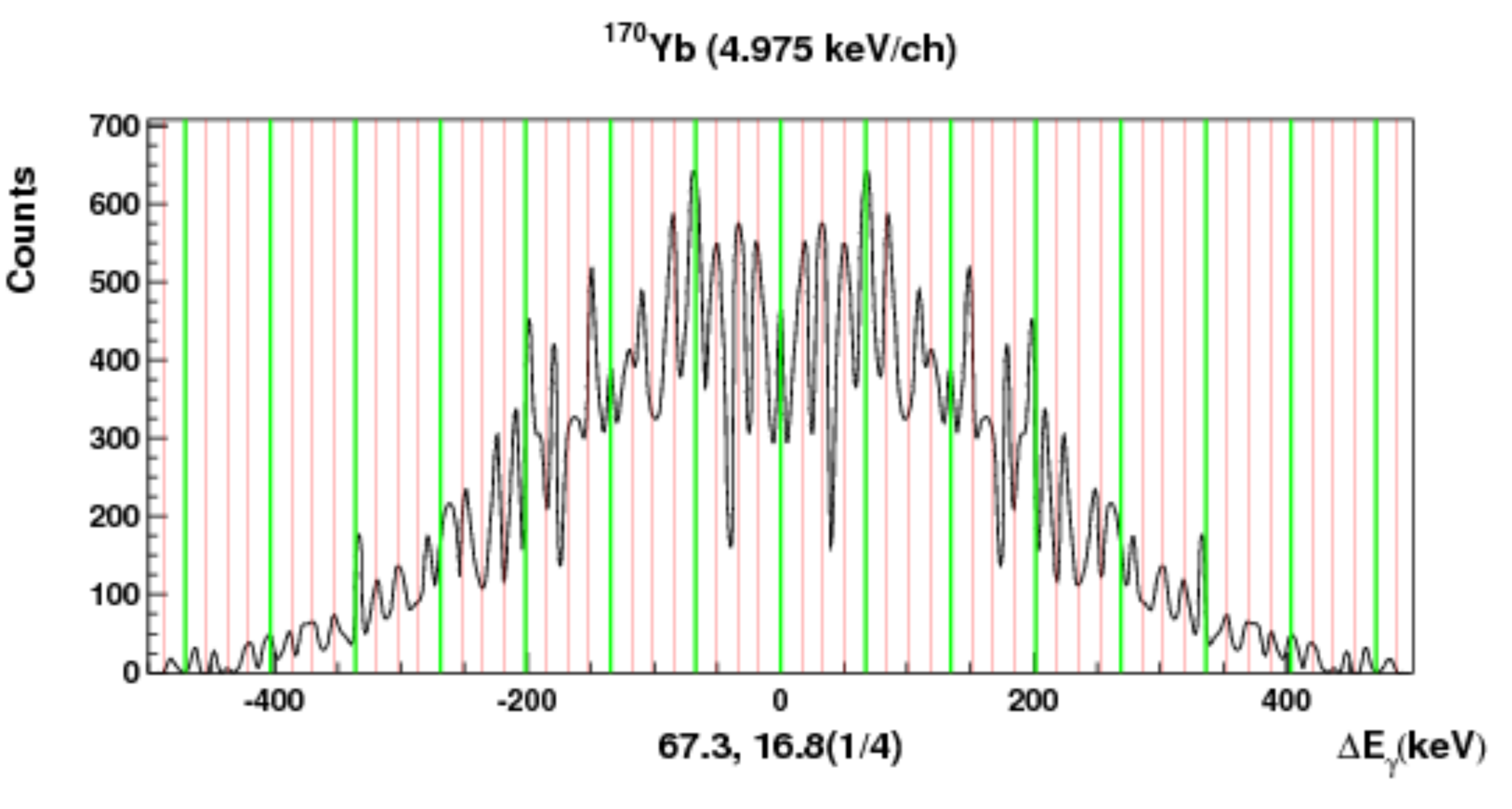}	
\centering
\caption{One-dimensional projection of the Repeatability
$(\Delta E_{\gamma}^{x},\Delta E_{\gamma}^{y})$ differential bitmap
distribution for $^{170}$Yb, with the $4c$ granularity suppressed as
described in the text. The average $8c$ granularity is marked by thick
green lines and the finer $2c$ granularity by thin brown lines. In
addition to the $8c \approx 67.3$~keV average granularity of the ideal
Bohr--Mottelson rotor, the finer $2c=16.8$~keV granularity emerges
throughout the distribution despite the fluctuations. The values of the two granularities
can be determined with reasonable precision from the positions of the higher-order periodic maxima in the figure.
This method is a version of that shown in Section \ref{Experimental determination of 8c}.}
\label{170Yb_repeatability}
\end{figure*}

For the present $^{170}$Yb analysis, differences involving pairs of bands
with different signatures are excluded. This removes the conventional $4c$
contribution associated with opposite signatures while retaining the basic
$8c$ intraband rotor granularity. As seen in Figure \ref{170Yb_repeatability} 
the resulting distribution nevertheless
shows a pronounced \emph{finer average spacing of approximately $2c$}.
This additional granularity is not explicit in the conventional ideal-rotor band organization
and constitutes the Repeatability property introduced in
Ref.~\cite{Nica2024_2}; it is new experimental evidence of a regularity in the experimental
$\gamma$-ray energies.
The observation of the same finer organization in the present even-even case
is particularly important because the subsequent DHLS construction follows
from this empirical property. The $2c$ Repeatability is therefore established
independently of the Double Helix geometry and provides the experimental
basis for the construction that follows.

\subsection{Experimental determination of $8c$}
\label{Experimental determination of 8c}

The $(\Delta E_{\gamma}^{x},\Delta E_{\gamma}^{y})$ distribution can also
be used to obtain an experimental value of the characteristic $8c$
rotational quantity. For two transitions with spins $I$ and $J$, the
ideal-rotor relation gives
\begin{equation}
 \frac{E_{\gamma}(I)-E_{\gamma}(J)}{I-J}
 =
 \frac{4c(I-J)}{I-J}
 =
 4c .
 \label{eq:4c_exp}
\end{equation}
Thus, the transition-energy difference normalized to the corresponding
spin difference determines the quantity $4c$. Since consecutive
$\Delta I=2$ transitions within an ideal rotational band are separated by
$8c$, the characteristic transition-energy increment associated with one
intraband step is obtained by multiplying the normalized quantity by the
spin interval $\Delta I=2$,
\begin{equation}
 2\frac{E_{\gamma}(I)-E_{\gamma}(J)}{I-J}
 =
 8c .
 \label{eq:8c_exp}
\end{equation}
The factor of two therefore has a direct physical meaning: it converts the
transition-energy variation per unit of angular momentum into the energy
increment corresponding to one complete $\Delta I=2$ intraband step of the
ideal rotor.

Accordingly, each coordinate of the experimental
$(\Delta E_{\gamma}^{x},\Delta E_{\gamma}^{y})$ distribution is normalized
to its corresponding spin difference and multiplied by a factor of two.
In this way, the complete differential bitmap is transformed into a
two-dimensional distribution expressed directly on the $8c$ scale.

\begin{figure}[h]
\includegraphics[scale=0.32]{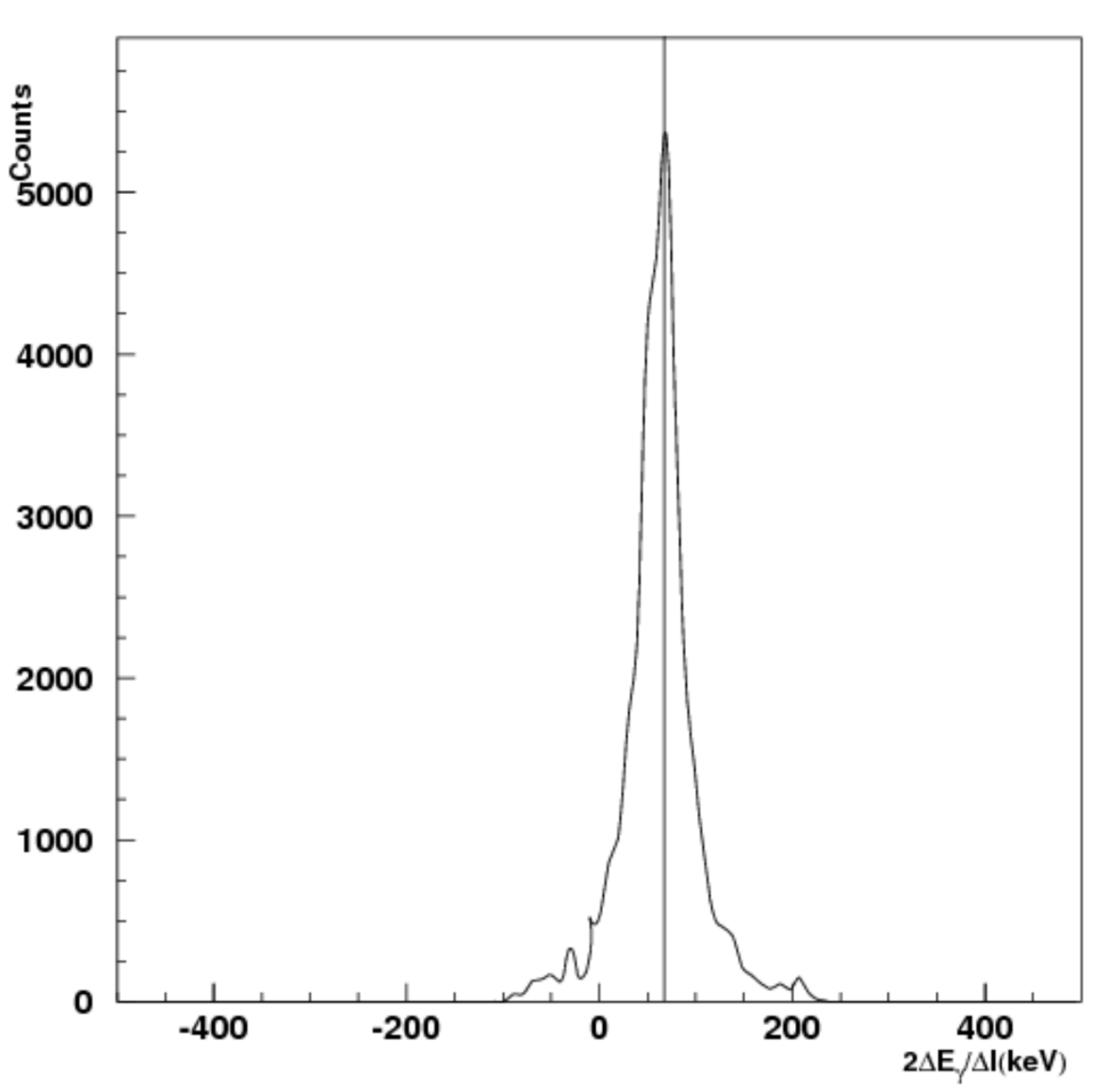}	
\centering
\caption{One-dimensional projection of the $8c$ differential bitmap
distribution for $^{170}$Yb described in the text.}
\label{8c_y26}
\end{figure}

The resulting two-dimensional distribution is subsequently projected onto
either coordinate axis. The one-dimensional projection shown in
Figure~\ref{8c_y26} exhibits a well-defined maximum at
\begin{equation}
 8c \approx 67.3~\mathrm{keV},
 \label{eq:8c_170Yb}
\end{equation}
which provides an experimental determination of the effective rotational
parameter for $^{170}$Yb. The corresponding value of $c$, and hence the
effective moment of inertia, follows directly from this experimentally
determined $8c$ quantity.

This procedure provides an alternative determination of the effective
rotational parameter, and consequently of the effective moment of inertia,
to the established method based on the average separation between
coincidence ridges in first-diagonal symmetrized coincidence matrices
\cite{1992HE05,2002BR10}. In the present analysis, the two-dimensional
distribution is likewise symmetrized with respect to its first diagonal.
Consequently, its projections onto the $x$ and $y$ axes yield equivalent
one-dimensional $8c$ distributions, and the extracted value is independent
of the choice of projection axis.

\subsection{Generalized Bohr--Mottelson parametrization}
\label{Generalized Bohr--Mottelson parametrization}

The experimentally observed $2c$ Repeatability can be incorporated into the
standard linear Bohr--Mottelson expression for the transition energies by
introducing an integer offset $k$,
\begin{equation}
 E_\gamma(I)=2c(2I+k-1),
 \qquad k=0,\pm1,\pm2,\ldots .
 \label{eq:DH_average}
\end{equation}
For $k=0$, Eq.~(\ref{eq:DH_average}) reduces to the conventional ideal-rotor
expression, Eq.~(\ref{eq:BM_gamma}). Successive integer values of $k$ displace
the transition energies by $2c$, while preserving their common linear
dependence on $I$. Thus, the experimentally observed $2c$ Repeatability is
reproduced by a simple extension of the standard rotational parametrization.

An important consequence of Eq.~(\ref{eq:DH_average}) becomes evident when
the rotational transition energies are represented as $E_\gamma$ versus spin
$I$. For a common value of $c$, different integer values of $k$ generate a
set of parallel and equidistant straight lines, separated by $2c$. Experimental
rotational bands generally exhibit the same approximately linear dependence,
with different offsets and with deviations from the ideal straight
lines. A representative example is provided by the rotational bands of
$^{171}$Yb shown in Figure~1 of Ref.~\cite{Nica2024_1}, which form a beam of
approximately parallel experimental sequences (with more notable deviations for both Band 3 sequences).

As discussed in Ref.~\cite{Nica2024_2}, the differential coincidence
distribution and the $E_\gamma$--$I$ representation provide two complementary
ways of exposing the same underlying regularity. In the first representation,
the differences between experimental coincidence pairs,
$(\Delta E_\gamma^x,\Delta E_\gamma^y)$, reveal the characteristic energy
granularity directly, as illustrated for $^{171}$Yb in Figure~1 of
Ref.~\cite{Nica2024_2}. In the second representation, the same regularity
appears through the relative offsets of the approximately parallel
$E_\gamma$--$I$ sequences. Although the two representations have very
different appearances, they therefore sample the same experimentally
observed $2c$ Repeatability.

\begin{figure*}[h]
\includegraphics[scale=0.35]{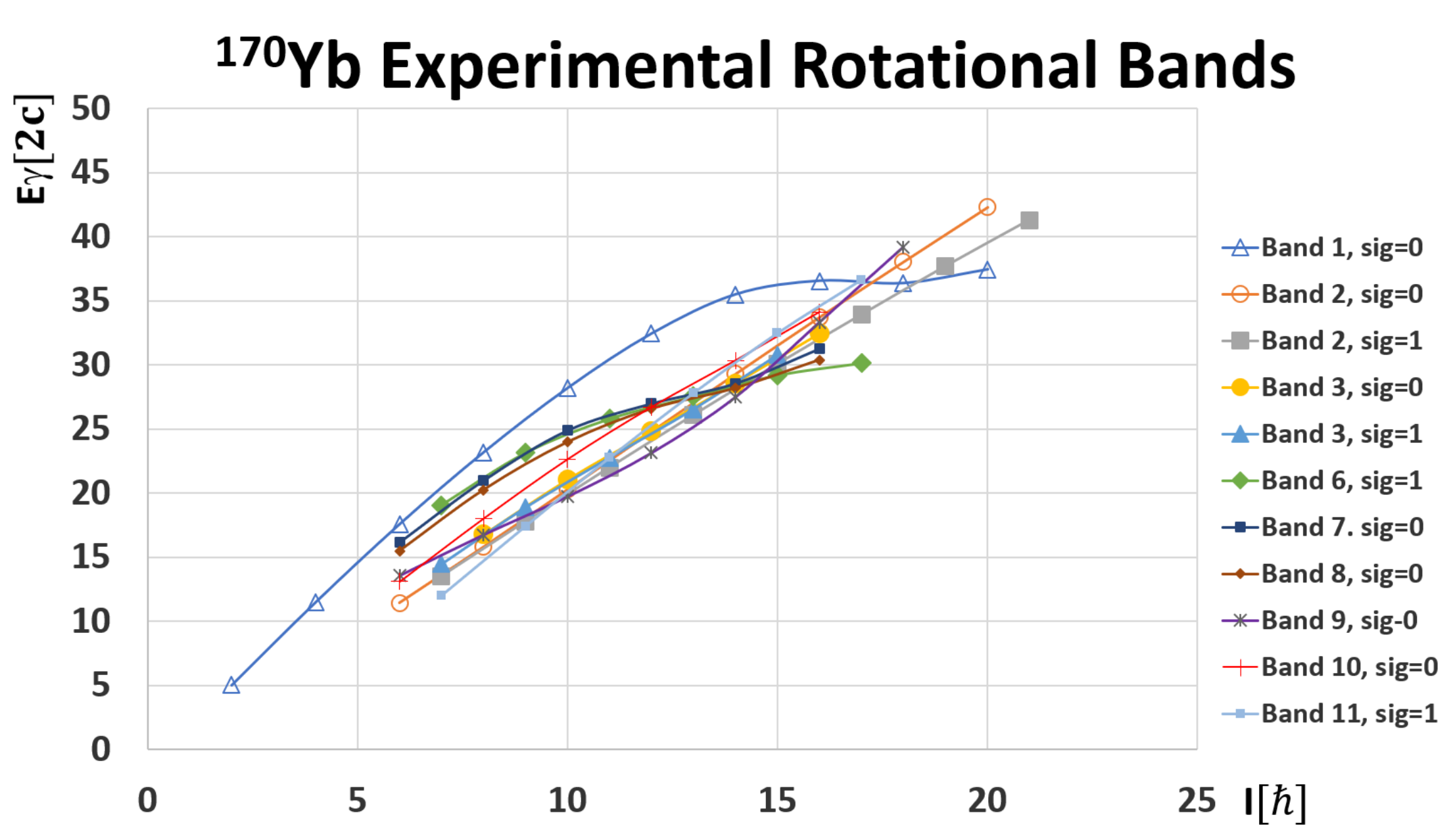}	
\centering
\caption{Experimental $\gamma$-ray energies versus spin $I$
for the rotational bands of $^{170}$Yb, from
Ref.~\cite{1998AR08}.}
\label{170Yb_Rotational_Bands}
\end{figure*}

Figure~\ref{170Yb_Rotational_Bands} presents the corresponding experimental
$E_\gamma$--$I$ dependences for the rotational bands of $^{170}$Yb reported
in Ref.~\cite{1998AR08}. Compared with the corresponding representation for
$^{171}$Yb, the $^{170}$Yb beam appears more perturbed, with larger deviations
of individual experimental sequences from a common set of parallel straight
lines. Nevertheless, the same overall organization remains recognizable.
More importantly, the $2c$ granularity is independently observed in the
one-dimensional projections of the
$(\Delta E_\gamma^x,\Delta E_\gamma^y)$ distribution for $^{170}$Yb
(Figure~\ref{170Yb_repeatability} of the present work), in analogy with that previously observed for
$^{171}$Yb (Figure~1 of Ref.~\cite{Nica2024_2}). The differential analysis and
the $E_\gamma$--$I$ representation therefore provide mutually consistent
evidence for the same underlying Repeatability in the two nuclei.

\subsection{Generalized Bohr--Mottelson fitted bands}

On this basis, a least-squares treatment of the experimental $E_\gamma$
values is used to determine the optimum common slope of the rotational
sequences and, consequently, a unique effective rotational parameter $c$,
together with the corresponding integer $k$ assignments. 

\begin{figure*}[h]
\includegraphics[scale=0.38]{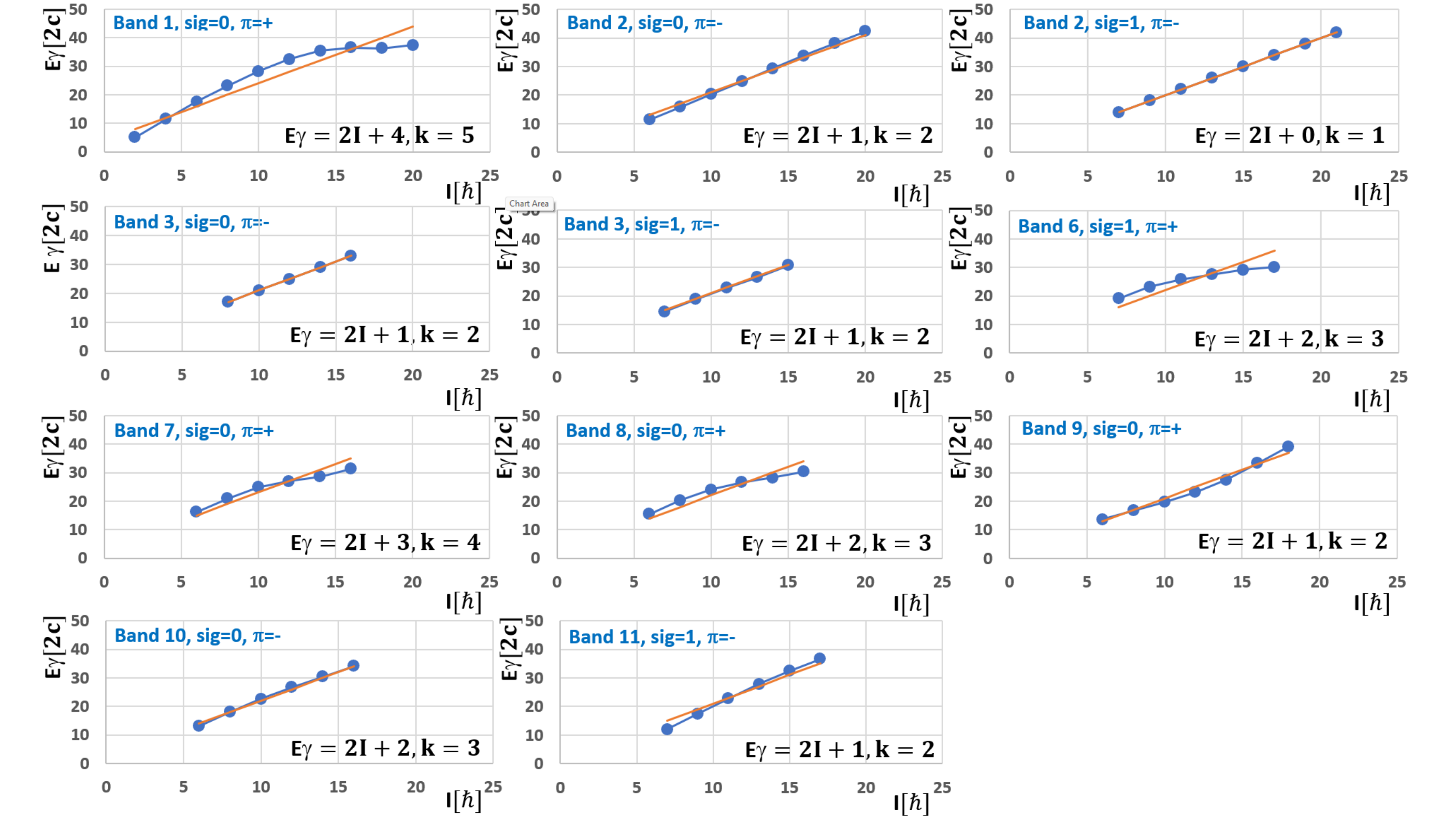}	
\centering
\caption{$^{170}$Yb bands: least-squares fits of the experimental
$\gamma$-ray energies (blue disks connected by blue curves) with the $(2I+k-1)$ straight lines used to determine the
average slope $2c$ and the $k$ values of the individual bands. The
fitted straight lines (brown) are superimposed on the experimental
points. Experimental data from Ref.~\cite{1998AR08}.}
\label{Figs_Gamma_and_fits}
\end{figure*}

\begin{figure*}[h]
\includegraphics[scale=0.35]{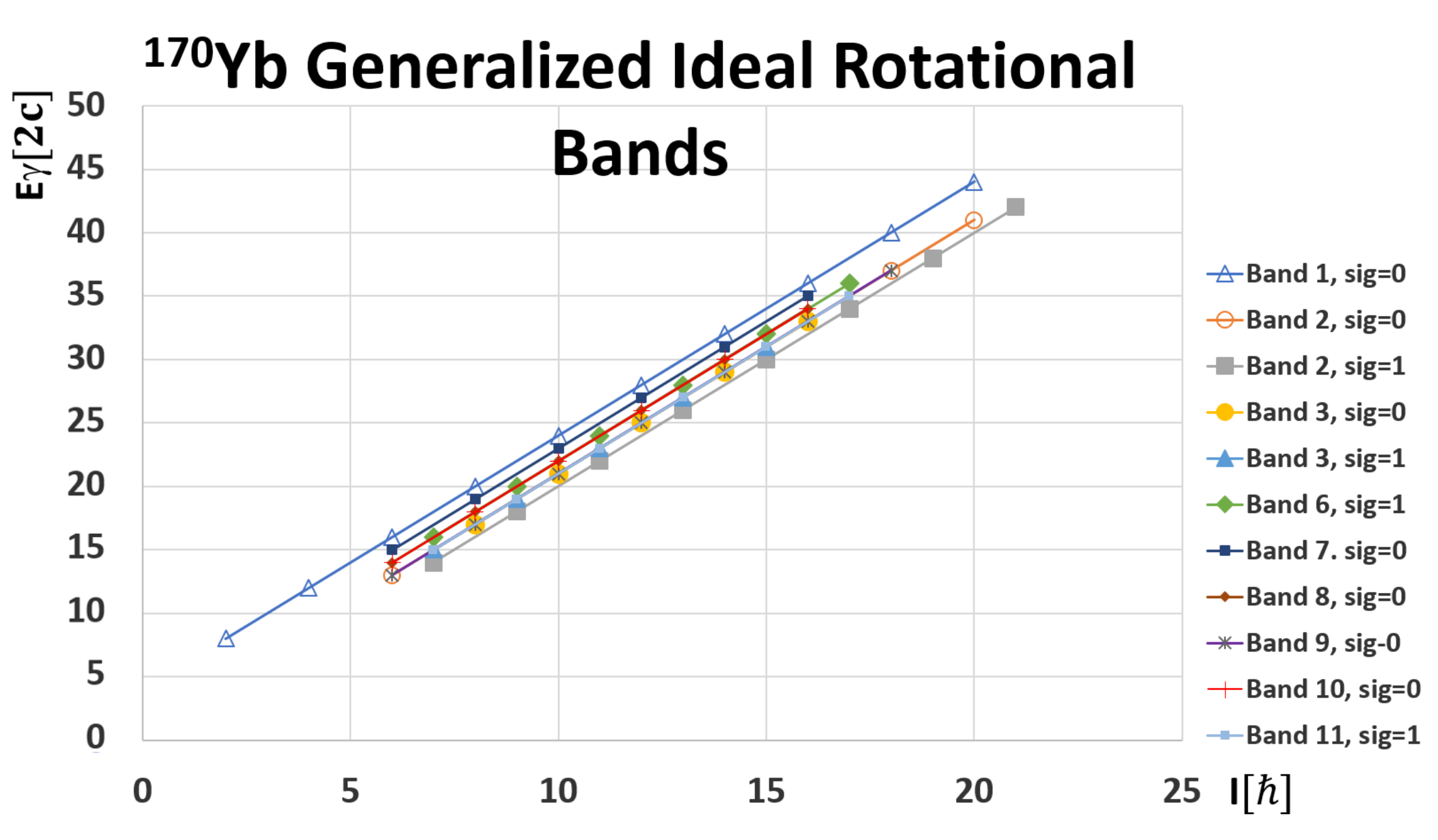}	
\centering
\caption{Generalized Bohr--Mottelson $(2I+k-1)$ ideal rotational bands
describing the average behavior of the experimental bands of
$^{170}$Yb, as determined by the fit in
Figure~\ref{Figs_Gamma_and_fits}.}
\label{170Yb_Generalized_Ideal_Rotational_Bands}
\end{figure*}

The fit minimizes the total squared deviations of the experimental bands 
from the idealized straight-line trajectories defined by the generalized 
Bohr--Mottelson formula. Therefore, unlike the usual methodologies that 
make a separate fit for each band, we fit the ensemble of all the bands together: 
\begin{equation}
\min_{2c, k} \sum_{\text{bands}} \sum_{I} \left[ E_{\gamma}^{\text{exp}}(I) - 2c(2I + k - 1) \right]^2
\label{fit}
\end{equation}
The results of this fit are shown in Figures~\ref{Figs_Gamma_and_fits} and
\ref{170Yb_Generalized_Ideal_Rotational_Bands}. The first figure presents the 
plots of the experimental bands with their fitted straight lines. 
Although all bands were included in the fit, the short sequences of Bands 4 and 5 (both signatures) 
and Band 8 (\(sig=1\)), each containing no more than three transitions, are omitted from the figure. 
The analogous plots for $^{171}$Yb are presented in Figure~2 of Ref.~\cite{Nica2024_1}. 
We can see that the set of experimental bands of $^{171}$Yb is more uniformly
parallel and equidistant, with Bands 3 deviating strongly from the ideal shape. 
The set of $^{170}$Yb shows larger overall deviations from the ideal parallel and equidistant 
profile, with the most pronounced deviations for Bands 1, 6, 7, 8 and 9; of these, Band
1 (yrast) presents the largest deviation. 

Figure~\ref{170Yb_Generalized_Ideal_Rotational_Bands} presents separately the 
parallel set of the generalized Bohr--Mottelson fitted lines, for comparison with those 
in Figure 3 of Ref.~\cite{Nica2024_1} for $^{171}$Yb. 
The $k$-offset values range from $1$ to $5$ for $^{170}$Yb. For comparison, they range from $-1$ to $6$ for $^{171}$Yb, with the values $3$ and $5$ absent. 
The fitted common rotational parameter for $^{170}$Yb is $2c=16.82$ keV, whence 
$\Im_{eff}^{(2)}=59.5 \hbar^2/$MeV. The corresponding values obtained in \cite{Nica2024_1} for 
$^{171}$Yb are $2c=17.75$ keV and $\Im_{eff}^{(2)}=56.3 \hbar^2/$MeV,
respectively. Beyond the numerical values, the even-even $^{170}$Yb and odd-mass $^{171}$Yb nuclei display similar overall patterns, providing an initial indication that the organization may extend across both types of systems.

It is important to note that the $8c$ value obtained by multiplying by four the fitted
$2c$ value,
\begin{equation}
 8c = 67.28~\mathrm{keV},
 \label{eq:8c_170Yb_fit}
\end{equation}
agrees with the independent value $8c\approx 67.3~\mathrm{keV}$ obtained in
Eq.~\ref{eq:8c_170Yb} of Section~\ref{Experimental determination of 8c} from the normalized
$(\Delta E_{\gamma}^{x},\Delta E_{\gamma}^{y})$ distribution. This agreement provides an
important internal consistency check between two independent analyses of the experimental
rotational data: the normalized differential distribution and the global least-squares
treatment of the $E_{\gamma}$--$I$ ensemble. Both recover the same effective rotational
scale, while the finer $2c$ Repeatability organizes that scale into four elementary intervals.

The fitted sequences share a common effective rotational parameter $c$ and
therefore a common effective moment of inertia. In this restricted average
sense, they form an ensemble of idealized rotational bands related by the
integer offset $k$ of $2c$. The parameter $k$ consequently provides a mesoscopic
organization of the experimental rotational sequences: the $2I$ term
determines their common rotational progression, whereas $k$ determines their
relative positions within the ensemble. The conventional $8c$ intraband
periodicity of the ideal $\Delta I=2$ rotor is thereby embedded within the
finer overall $2c$ organization of the complete ensemble.

\section{From the $2c$ ensemble to the Double Helix}
\label{From the 2c ensemble to the Double Helix}

\subsection{Building up the Double Helix}
\label{Building up the Double Helix}

This apparently elementary extension has an important consequence. Rather
than describing each rotational band independently, Eq.~(\ref{eq:DH_average})
allows the ensemble of bands to be represented by a family of approximately
parallel lines in an $E_\gamma$-versus-$I$ representation, as shown in
Figure~\ref{170Yb_Generalized_Ideal_Rotational_Bands}. The $2I$ term determines
their common rotational progression, whereas $k$ determines the relative
offset of each average band. In the restricted average sense discussed above,
the fitted sequences share the same $\Delta E_\gamma=8c$ and therefore the
same effective moment of inertia $\Im_{eff}^{(2)}$. They can consequently be
viewed as different $2c$-displaced identical-band realizations of a common 
idealized rotor, in the broader context of the well-established identical-band 
phenomenology \cite{1995BB19}, and as illustrated in Figure 4 of Ref.~\cite{Nica2024_1},
whose conventional $k=0$ prototype is the single ideal rotational band shown
in Figure~5 of Ref.~\cite{Nica2024_1}.

The common $2c$ granularity therefore organizes the average rotational states
at regular $2c$ intervals while retaining the conventional ideal-rotor
structure through $8c=4(2c)$. The generalized Bohr--Mottelson parametrization
thus embeds the familiar $I(I+1)$ rotor within the finer ensemble organization
revealed by Repeatability.

\begin{figure}[h]
\includegraphics[scale=0.6]{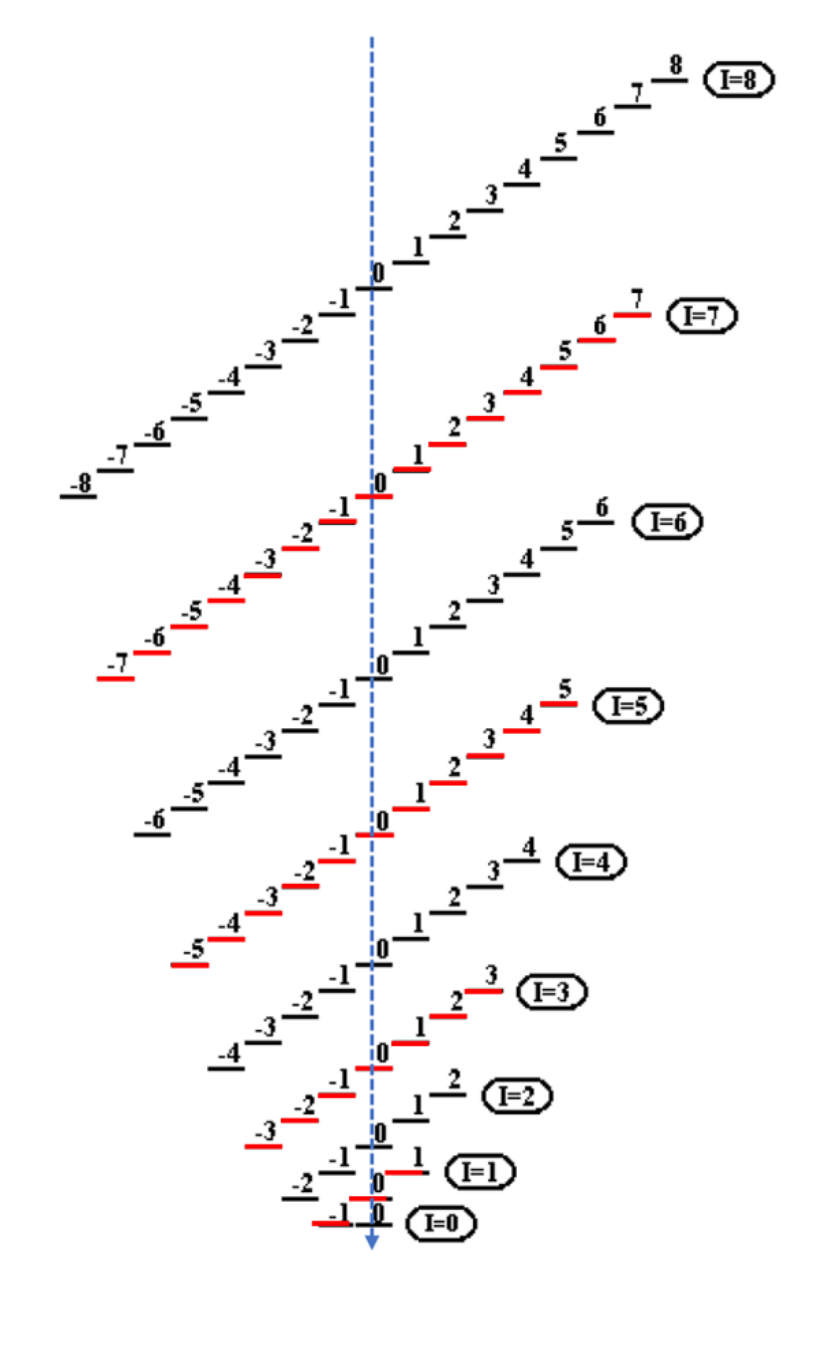}	
\centering
\caption {Level structure of generalized Bohr--Mottelson ideal rotor for integer $I$ spins used to represent the $2c(2I+k-1)$ $\gamma$-ray energies that describe the average rotational behavior of the experimental rotational bands by combining the quadratic scale given by the "floor" levels on the vertical line with the $2c$ linear scale between consecutive tilted "stairs", or vicinity levels.
Reprinted from N. Nica, At. Data Nucl. Data Tables 160, (2024), 101682, with permission from Elsevier.}
\label{Opened generalized ideal rotor}
\end{figure}

\begin{figure}[h]
\includegraphics[scale=0.5]{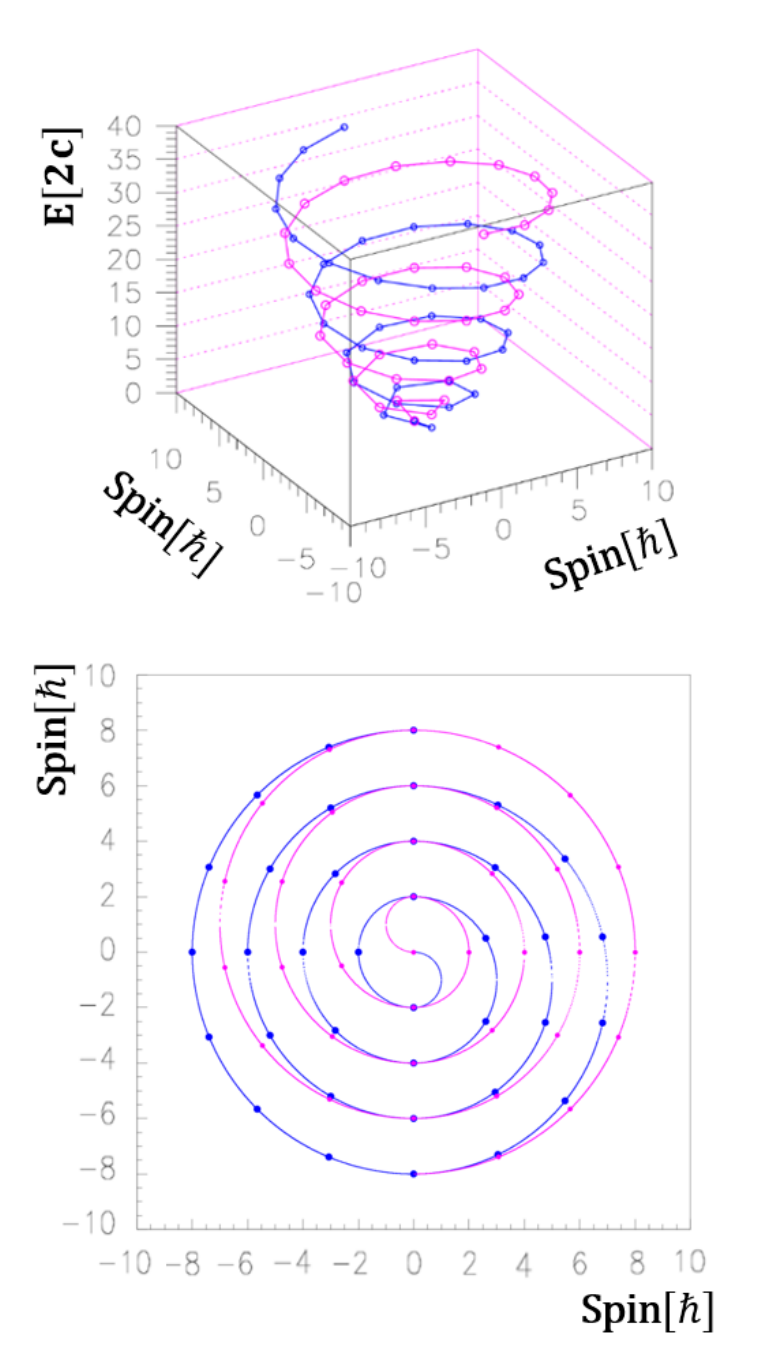}	
\centering
\caption{Three-dimensional double-helicoid structure for integer spins
$I$, obtained by bending up the open level structure of
Figure~\ref{Opened generalized ideal rotor}, as described in \cite{Nica2024_1}.
Upper panel: $3D$ double helicoid, with the even-spin helicoid in blue and
the odd-spin helicoid in magenta. Lower panel: $2D$ projection viewed
from above. The discrete helicoid structures are connected by arbitrary
lines (straight in $3D$ and curved in $2D$) to guide the eye. Reprinted
from N. Nica, At. Data Nucl. Data Tables 160 (2024) 101682, with
permission from Elsevier.}
\label{Double helicoid}
\end{figure}

\begin{figure}[h]
\includegraphics[scale=0.48]{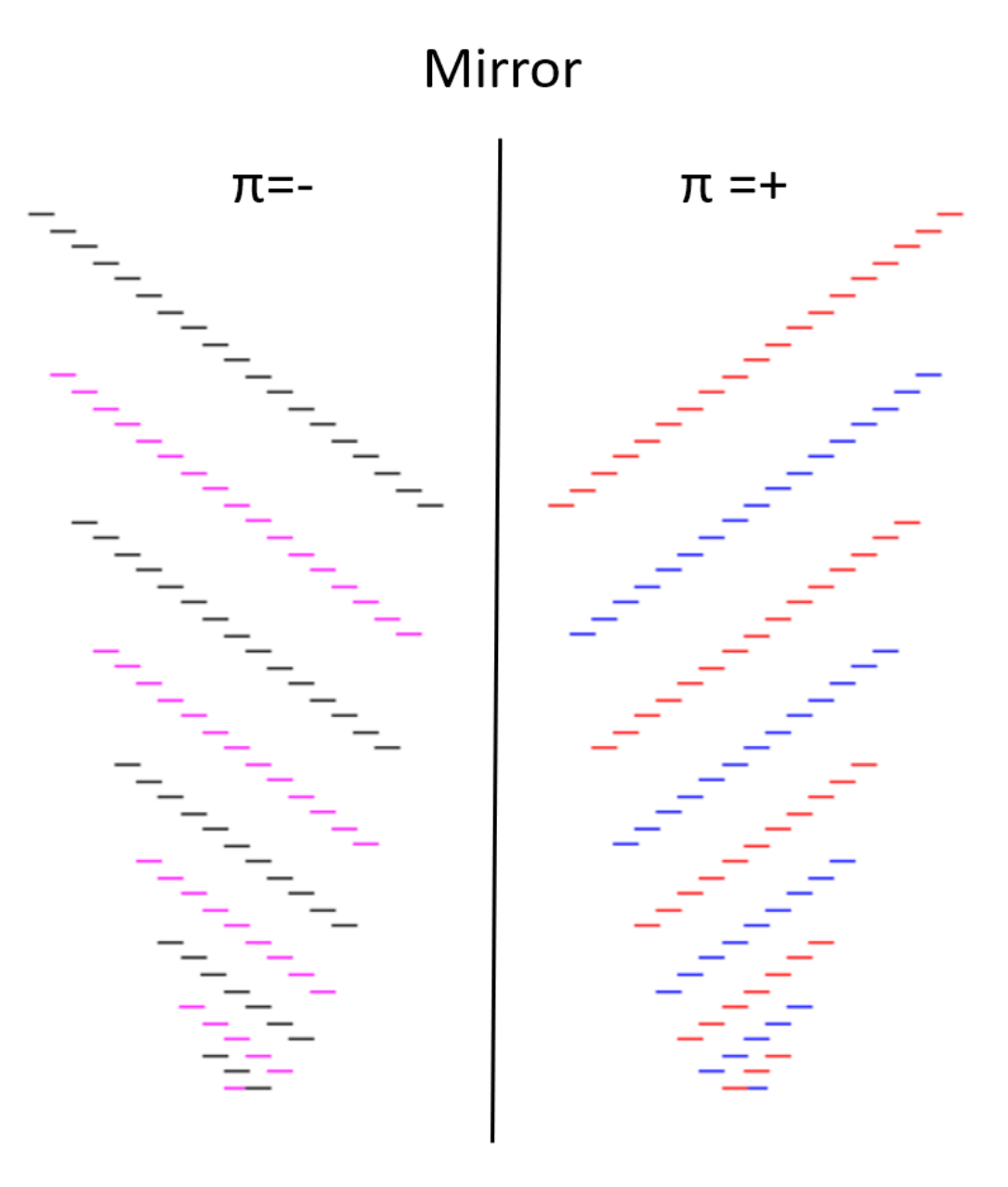}	
\centering
\caption{Illustration of the parity concept for the generalized
Bohr--Mottelson ideal-rotor levels through mirror-reflection symmetry.
By convention, the parity is positive when the energies of the
stair-like levels increase to the right (right part of the figure) and
negative when they increase to the left (left part). The same concept
applies to the derived helicoidal structures. 
Reprinted from N. Nica, At. Data Nucl. Data Tables 160, (2024), 101682, with permission from Elsevier.}
\label{Parity}
\end{figure}

\begin{figure}[h]
\includegraphics[scale=0.43]{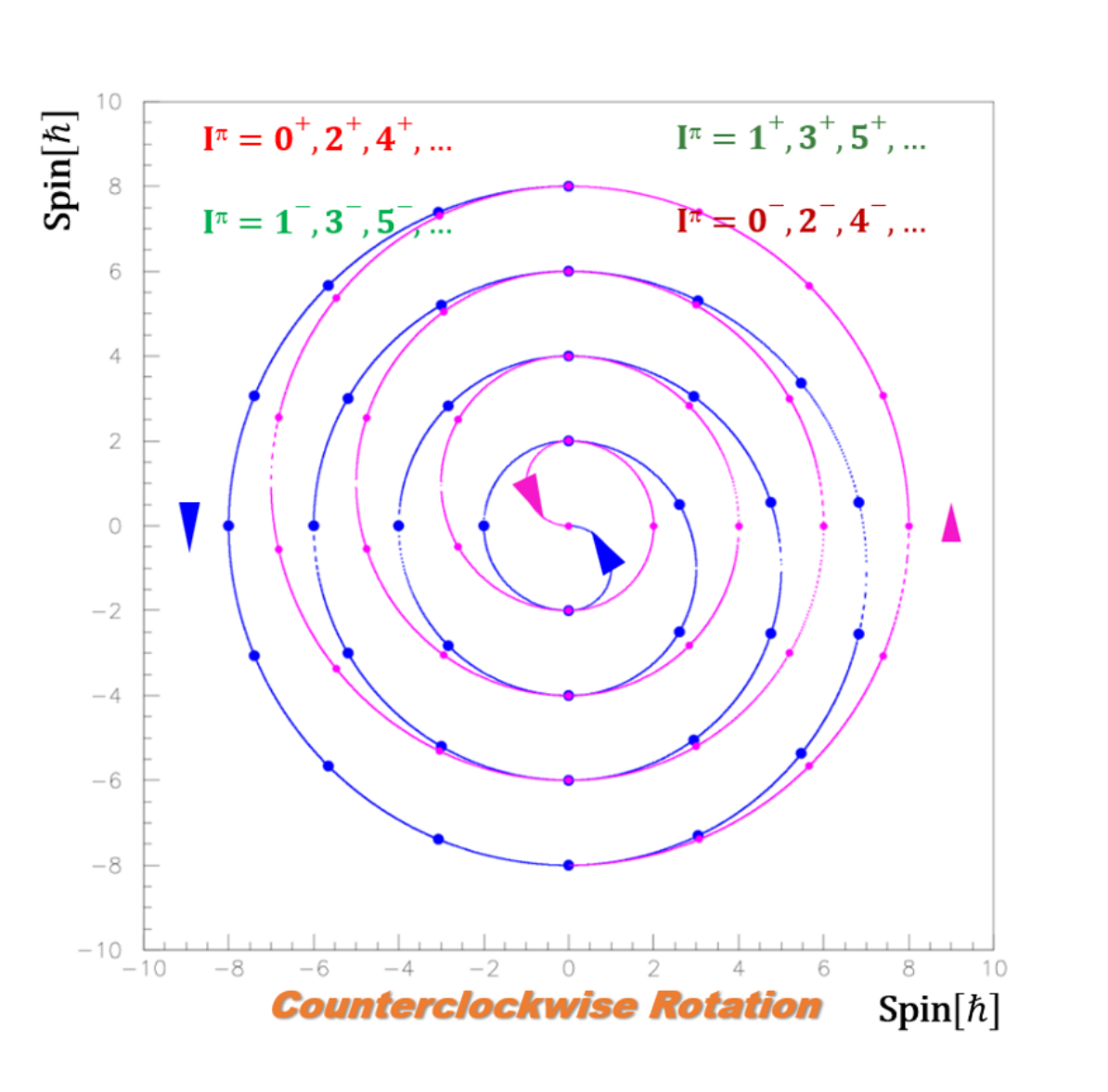}	
\centering
\caption {Double Helix of counterclockwise rotation for integer spins (even-$A$ nuclei). Levels with the spin-parity combinations from the upper left part of the figure are represented on the blue helicoid, while those with the spin-parity combinations from the upper right part of the figure are represented on the magenta helicoid, as seen in Figure \ref{Complete description of double helix for even A}.
Reprinted from N. Nica, At. Data Nucl. Data Tables 160, (2024), 101682, with permission from Elsevier.}
\label{Set of 2 helixes for integer spins}
\end{figure}

\begin{figure}[h]
\includegraphics[scale=0.43]{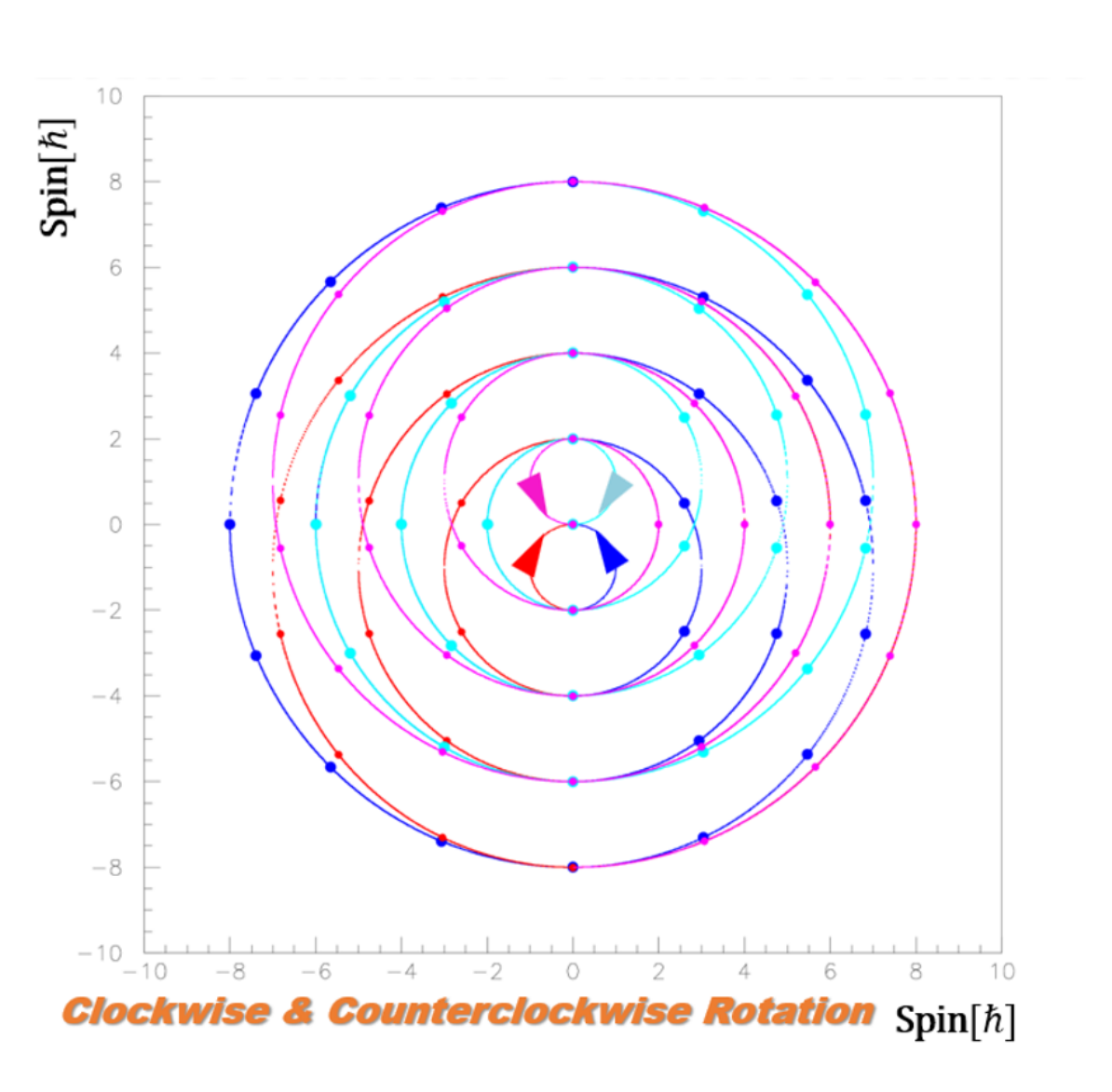}	
\centering
\caption {Complete set of four helices for integer spins (even-$A$ nuclei) with two rotating clockwise and two counterclockwise. The two subsets can be obtained from each other by reflection with respect to the horizontal diameter of the figure, which corresponds to the plane formed by this diameter and the $(0,0,0)$ point for the $3D$ structure.
Reprinted from N. Nica, At. Data Nucl. Data Tables 160, (2024), 101682, with permission from Elsevier.}
\label{Complete set of 4 helixes for integer spins}
\end{figure}

When the angular-momentum, signature, and parity properties of these states
are included, this regular ensemble generates the Double Helix geometry as 
presented in Figures~6--10 of Ref.~\cite{Nica2024_1}.
Since this article presents the reference DH construction for the even-A case, 
we briefly illustrate the specific steps with the corresponding figures reproduced here. 
Thus, Figure \ref{Opened generalized ideal rotor} shows together the two
scales: that of the \emph{quadratic} $I(I+1)$ ideal rotor plus the \emph{linear} one of the equidistant
$2c$ organization introduced by Repeatability. The double scale contains the organizing principle of the DH.
Figure \ref{Double helicoid} shows the $3D$ Double Helicoid structure 
resulting from ``closing'' (by bending) the structure from the preceding one, together with its $2D$ projection
(view from above). Figure \ref{Parity} illustrates the definition of parity
on the DH (see also \cite{Nica2024_1}). Figure \ref{Set of 2 helixes for integer spins} presents the conventional
counterclockwise-rotating DH with the signature-parity types of bands that can be
superimposed on each of them, with Figure \ref{Complete set of 4 helixes for integer spins} 
showing the complete set of four possible helices with one DH rotating clockwise and the
other one counterclockwise. As previously discussed for $^{171}$Yb in Ref.~\cite{Nica2024_1}, the
experimental data do not distinguish between the two possible senses of
rotation. We therefore adopt the counterclockwise representation here as a
convention.

\begin{figure*}[h]
\includegraphics[width=\textwidth]{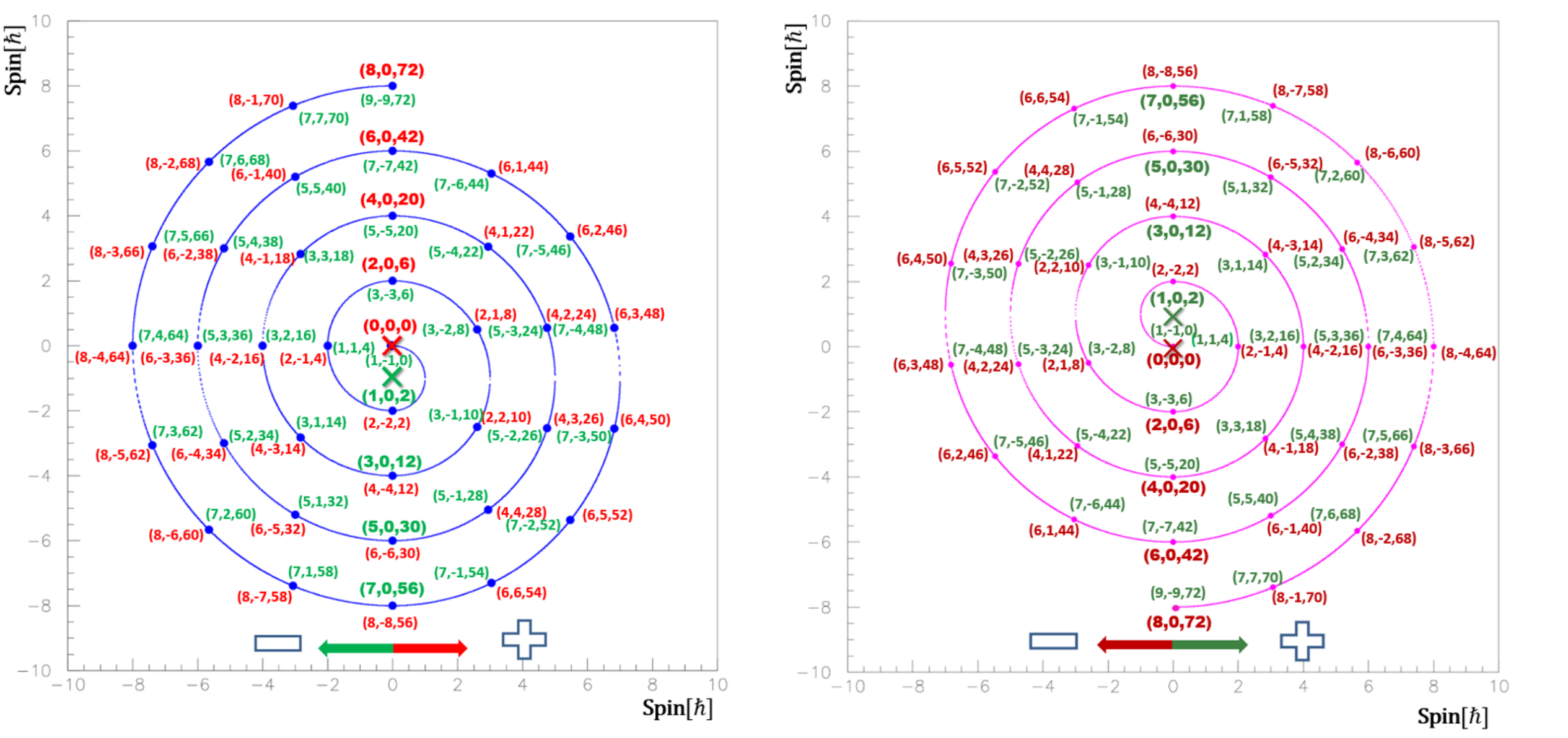}
\centering
\caption {Complete description of the Double Helix for even-$A$ nuclei. Left panel: blue helix for $0^{+}, 2^{+}, 4^{+}, ...$ levels (red labels) and $1^{-}, 3^{-}, 5^{-}, ...$ levels (green labels). Right panel:  magenta helix for $0^{-}, 2^{-}, 4^{-}, ...$ (dark red labels) and for $1^{+}, 3^{+}, 5^{+}, ...$ (dark green labels) complementary levels. At the bottom of each panel the corresponding $+$ or $-$ parity is indicated by arrows of the same color as the labels.
Reprinted from N. Nica, At. Data Nucl. Data Tables 160, (2024), 101682, with permission from Elsevier.}
\label{Complete description of double helix for even A}
\end{figure*}

\begin{figure*}[h]
\includegraphics[width=\textwidth]{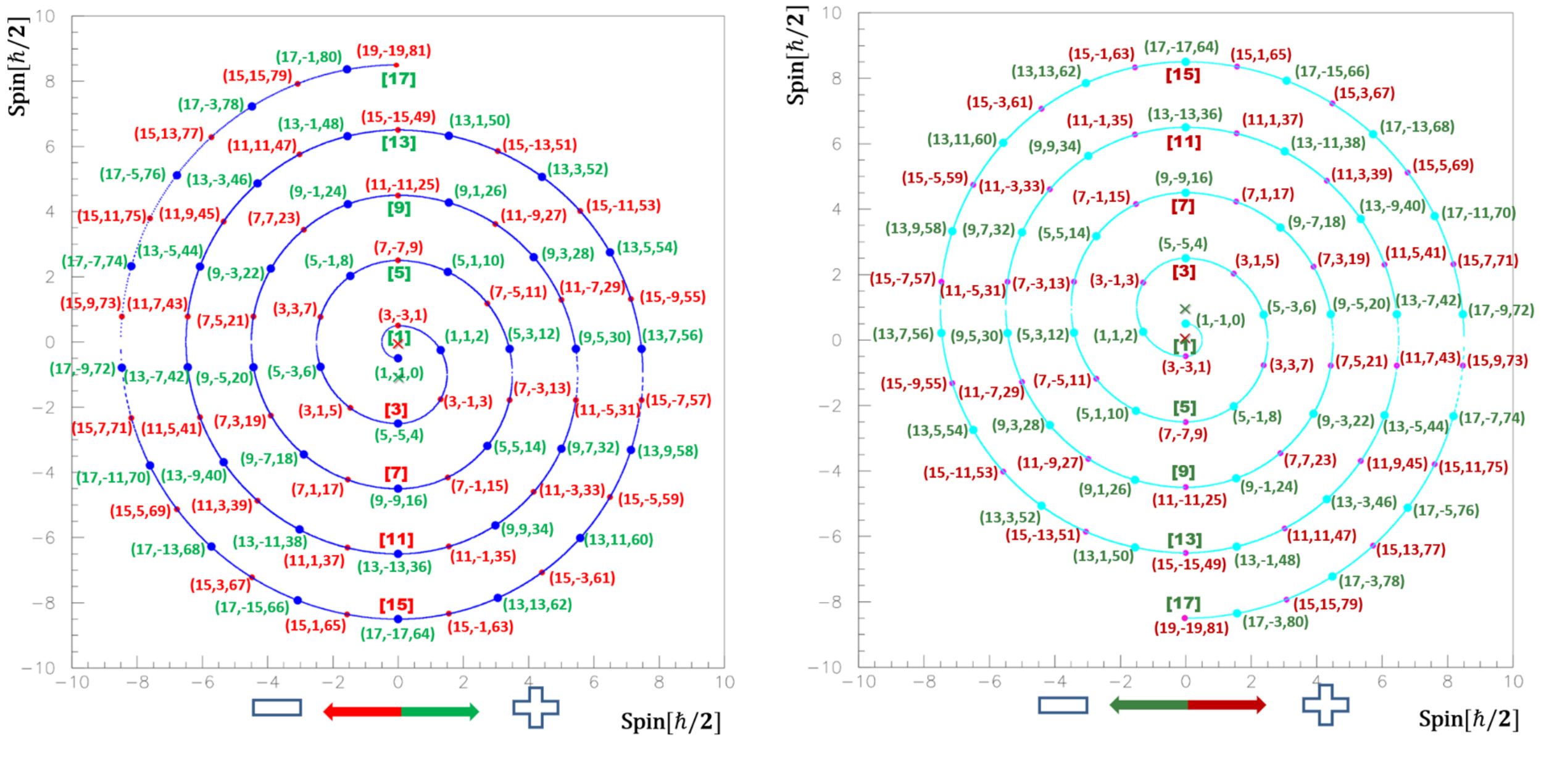}
\centering
\caption {Complete description of the Double Helix for odd-$A$ nuclei. Left panel: blue helix for $1/2^{+}, 5/2^{+}, 9/2^{+}, ...$ levels (green labels) and $3/2^{-}, 7/2^{-}, 11/2^{-}, ...$ levels (red labels). Right panel:  magenta helix for $1/2^{-}, 5/2^{-}, 9/2^{-}, ...$ (dark green labels) and for $3/2^{+}, 7/2^{+}, 11/2^{+}, ...$ (dark red labels) complementary levels. Due to the fact that the unit for the $I$ and $m$ figures is $\hbar/2$, the one-half fraction no longer appears in the $(I,m,E)$ triplet label. At the bottom of each panel the corresponding $+$ or $-$ parity is indicated by arrows of the same color as the labels.
Reprinted from N. Nica, At. Data Nucl. Data Tables 160, (2024), 101682, with permission from Elsevier.}
\label{Complete description of double helix for odd A}
\end{figure*}

A striking feature of this construction is that the quantum labels used to
organize the rotational states, $(I,m,E)$---energy, spin, and its projection
on the $z$ axis---map naturally onto the discrete geometrical coordinates of
the Double Helix, as seen in Figure~13 of Ref.~\cite{Nica2024_1}, reproduced
here as Figure~\ref{Complete description of double helix for even A}.
Each helix accommodates two complementary $(sig,\pi)$ combinations:
$(0,+)$ and $(1,-)$ on the left-side helix, and $(0,-)$ and $(1,+)$ on
the right-side helix.
For completeness and comparison, in Figure \ref{Complete description of double helix for odd A}
we also reproduce the same type of description for the odd-A nuclei 
(from Figure~18 of Ref.~\cite{Nica2024_1}). 
We also reproduce here Eqs. (1,2) of  Ref. \cite{Nica2024_1} with the complete algebraic
description of the $(I,m,E)$ quantum numbers for the even-A nuclei:
\begin{equation}
\begin{aligned}
I[\hbar]&=0,1,2,3,...  \\
m[\hbar]&=0,\pm1,\pm2,...,\pm I  \\
E[c]&=0,2,4,6,8,...   \\
c&=\frac{\hbar^2}{2\Im_{eff}^{(2)}} \\
\theta(I[\hbar],m[\hbar])&=\left(I+\frac{m}{I}\right)\pi, \: \text{for} \: m\leq 0 \\
\theta(I[\hbar],m[\hbar])&=\left(I+\frac{m}{I+1}\right)\pi, \: \text{for} \: m>0 
\label{Helix quantum numbers for even A}
\end{aligned}
\end{equation}
and for the odd-A nuclei: 
\begin{equation}
\begin{aligned}
I[\hbar/2]&=1,3,5,... \\
m[\hbar/2]&=\pm1,\pm3,\pm5,...,\pm I \\
E[c]&=0,1,2,3,4,... \\
c&=\frac{\hbar^2}{2\Im_{eff}^{(2)}} \\
\theta(I[\hbar],m[\hbar])&=\left(I+\frac{1}{2}+\frac{m}{I}\right)\pi, \: \text{for} \: m< 0 \\
\theta(I[\hbar],m[\hbar])&=\left(I+\frac{1}{2}+\frac{m}{I+1}\right)\pi, \: \text{for} \: m>0 
\label{Helix quantum numbers for odd A}
\end{aligned}
\end{equation}
Notable in Eqs. (\ref{Helix quantum numbers for even A},\ref{Helix quantum numbers for odd A})\footnote{The 
definitions of $\theta(I,m)$ in Eqs. (1,2) in Ref. [1] are corrected in the present work.} 
is the definition of the angular quantity $\theta(I,m)$, which associates a unique phase
angle with each value of the $(I,m)$ quantum numbers and connects
the $k$-generalized Bohr--Mottelson 
bands and the precession of the experimental bands on the Double Helix.

Moreover, the $k=0$ bands corresponding to the conventional
Bohr--Mottelson rotor occupy reference positions on the
$y$ axis and provide the origins from which the $k\neq0$ generalized
bands are subsequently located. Denoting the positive and negative
directions of the $y$ axis as $N$ and $S$, respectively, and those
of the $x$ axis as $E$ and $W$, the assignments are as follows.
On the left-side helix of Figure \ref{Complete description of double helix for even A},
the $k=0$ $(sig=0,\pi=+)$ band lies along
the $N$ direction, while the $k=0$ $(sig=1,\pi=-)$ band lies along
the $S$ direction. On the right-side helix, the complementary
configurations are arranged with the $k=0$ $(sig=0,\pi=-)$ band
along $S$ and the $k=0$ $(sig=1,\pi=+)$ band along $N$.
Thus, the reference for parity $(\pi=+)$ stays on the $N$ and 
for parity $(\pi=-)$ on the $S$ for both types of helices.

These four $k=0$ positions therefore define the reference
orientations for the complete generalized-band construction. As
shown in the following subsection, the corresponding $k\neq0$
bands are located from these origins through successive
$|\Delta\theta_k|=\pi/2$ rotations, thereby extending the
initial $N$--$S$ orientation to the complete
$N$--$S$/$E$--$W$ structure. Moreover, the clockwise and 
counterclockwise rotations that appear in
Figure \ref{Complete set of 4 helixes for integer spins} may 
carry more than graphical significance: they provide an additional
geometrical characterization of the nuclear rotational organization 
such that the direction of rotation can become relevant; this possible
physical content can be tested as the DHLS systematics are extended.

\begin{figure*}[h]
\includegraphics[scale=0.3]{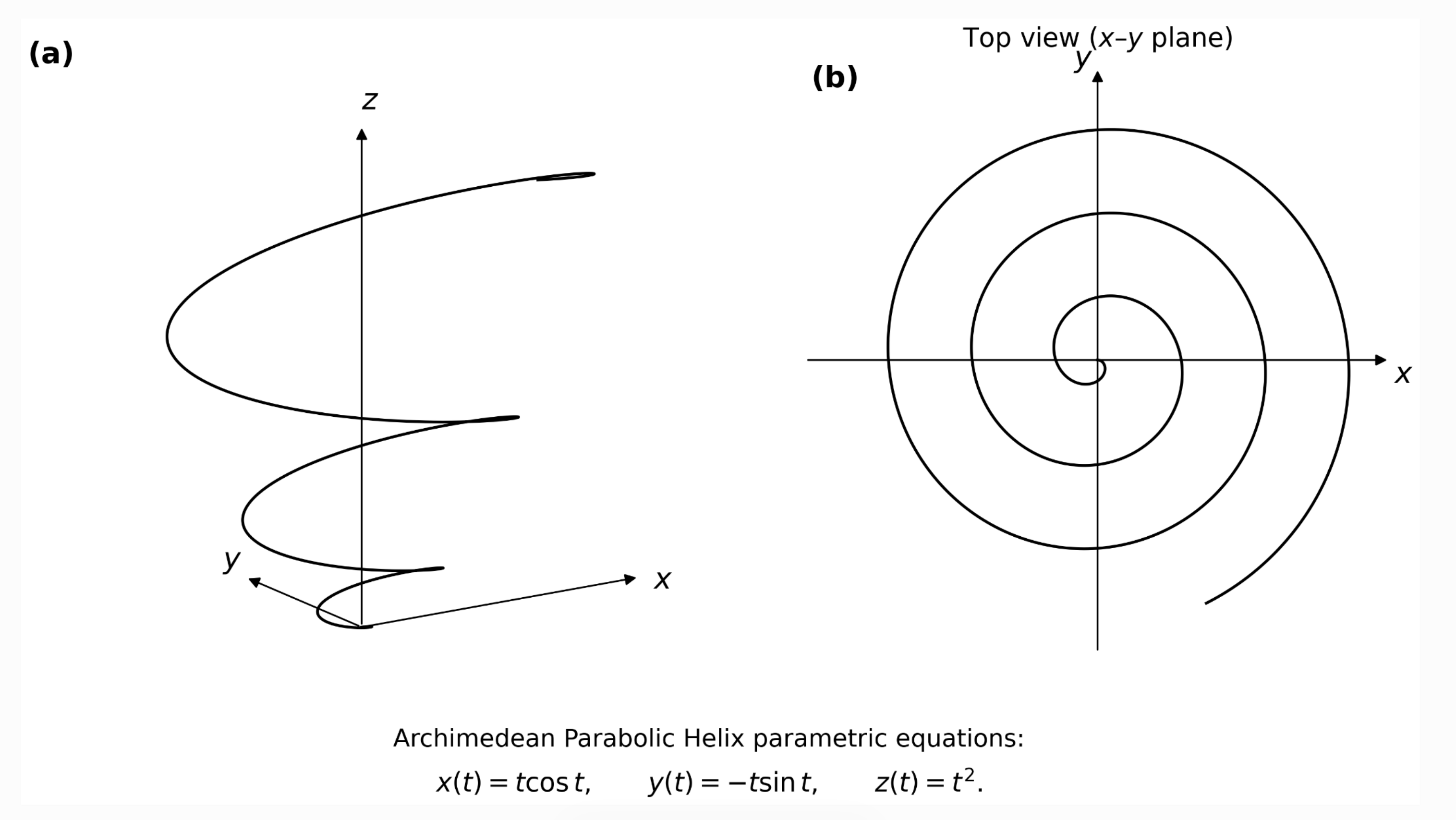}	
\centering
\caption{Archimedean parabolic helix, as an example of classical
rotational motion with gradual reduction of energy and angular momentum.}
\label{Archimedean_Parabolic_Helix}
\end{figure*}

\begin{figure}[h]
\includegraphics[scale=0.45]{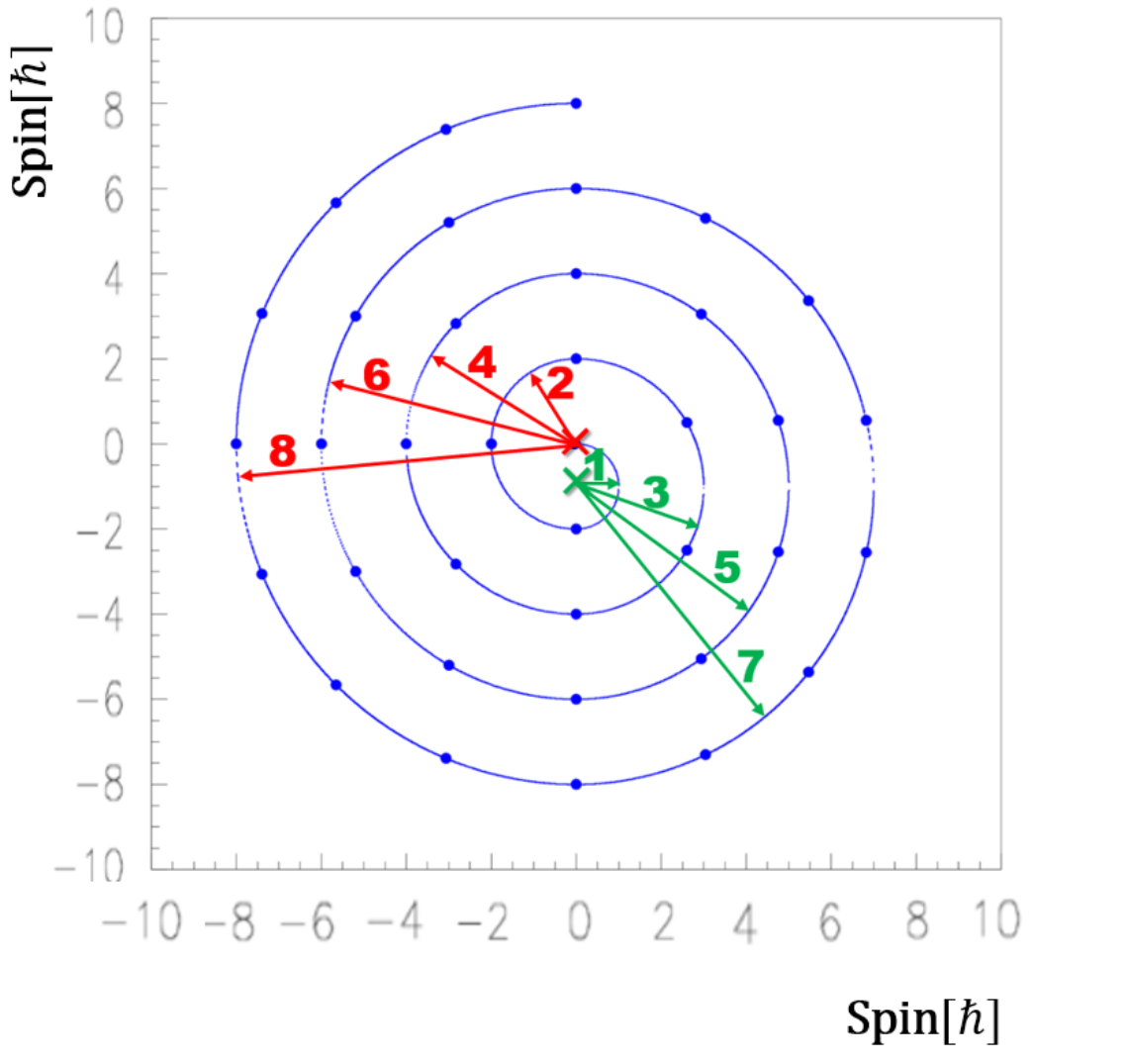}	
\centering
\caption {Two-center semicircular cylindrical coordinate system and the construction of the helices that can accommodate the generalized Bohr-Mottelson ideal rotor levels.
Reprinted from N. Nica, At. Data Nucl. Data Tables 160, (2024), 101682, with permission from Elsevier.}
\label{Double helix cylindrical system of reference}
\end{figure}

The analogy with the classical trajectory is also suggestive. The
Archimedean parabolic helix used in
Figure~\ref{Archimedean_Parabolic_Helix} represents a continuous rotational
motion with simultaneous decrease of energy and angular momentum. 
Its counterclockwise orientation is chosen here to correspond to the convention adopted for the quantum Double Helix representation. Imposing
the quantum restrictions replaces this continuous path by discrete states
$(I,m,E)$, as shown in
Figure~\ref{Double helix cylindrical system of reference}
(Figure~12 of Ref.~\cite{Nica2024_1}): successive allowed spin-$I$ values
determine discrete radii, the projection quantum number $m$ organizes the
allowed positions around the axis, and the rotor energy retains its
quadratic dependence on spin in the three-dimensional DH representation.
Moreover, the single classical continuous helix splits into two discrete quantum 
helices, each built from two different centers separated by $c$ on the $y$ axis with
the coordinates $(0,0)$ and $(0,-1)$ for the blue helix,
and $(0,0)$ and $(0,1)$ for the magenta helix, respectively, as can be seen
in Figure \ref{Complete description of double helix for even A}. 

Within the generalized construction, the empirical $2c$ scale introduced
through $k$ adds a further equidistant organization of these states. The
result is not simply the classical helix sampled at discrete points, but the pair
of correlated discrete quantum helices in which the energy, angular-momentum,
and projection coordinates are intrinsically connected. It is remarkable that this construction rather naturally unites transitions between states of discrete quantum numbers with a more intuitive picture of decaying trajectories. It then suggests a number of intriguing questions: why does the quantum rotational case require two helices, while the classical case is adequately described by a single helix? 
Why does the quantum concept of \emph{signature} manifest via a DH organization? Why is \emph{parity} naturally incorporated in such a scheme? 
And, finally, why can each helix accommodate two complementary signature–parity 
combinations? \emph{It is unlikely that the consistency of this construction is merely accidental.}

Provided that the $2c$ Repeatability is confirmed as a general feature of rotational
spectra, the fourfold orientation that it generates on the Double Helix may
represent a genuine mesoscopic feature of collective nuclear rotation that
is not explicit in the conventional band-by-band description. This possibility
does not signal a failure of the established rotor or microscopic pictures:
their familiar implications remain present, while the DHLS introduces an
additional layer of structure between them.

The Double Helix therefore becomes the geometrical locus of the average
idealized rotational states obtained from the experimentally observed
Repeatability and the generalized Bohr--Mottelson parametrization. 
It defines an ideal \emph{metatrajectory} for the average rotational
organization of the nucleus. It is not a trajectory for individual nucleons.
Rather, it represents the collective average structure on which the real
experimental rotational decay paths can be superimposed. The
DHLS consequently provides not only an alternative visualization of an
ensemble of rotational bands but also a candidate mesoscopic level of
description between macroscopic collective rotation and microscopic
intrinsic structure.

When expressed in units of $2c$, the average energy structure acquires a 
discretized pattern correlated with the \emph{complete set} of $(I,m)$ coordinates.
The Double Helix may therefore be viewed as the average correlated
metatrajectory of rotational energy and angular momentum: 
\emph{DH encompasses all the allowed average $(I,m,E)$ states available 
for the rotation of the bulk nuclear matter}.

\subsection{Relation between the $2c$ Repeatability, the $k$ index,
and the helical phase}

We discuss another property of the rotational parameterization.
According to Eq. (\ref{eq:DH_average})
two neighboring generalized bands differing by one unit of the integer
parameter $k$ are displaced in transition energy by
\begin{equation}
\Delta k=1
\qquad\Longrightarrow\qquad
\Delta E_\gamma=2c .
\label{Dk->DEg}
\end{equation}
Thus, the experimentally observed $2c$ Repeatability is represented in the
generalized parametrization by the elementary change $k\rightarrow k+1$.

\begin{figure*}[h]
\includegraphics[scale=0.6]{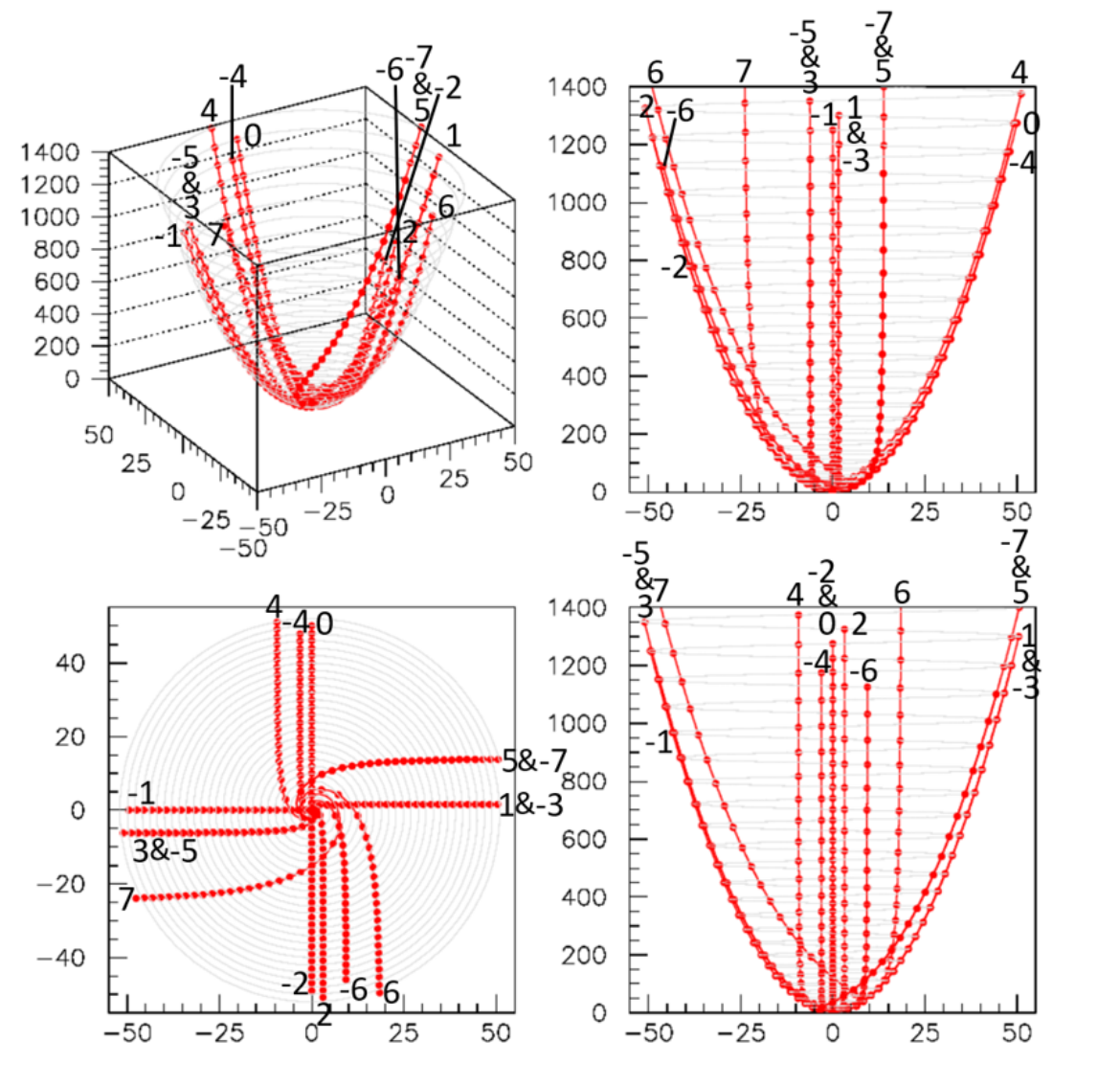}	
\centering
\caption{Generalized $(2I+k-1)$ bands on the helix for even-$A$
nuclei. $3D$ view in the upper-left panel, and its $2D$ projections:
from above (lower left), from the front face (lower right), and from
the right lateral face (upper right). Bands with consecutive positive
values $k=0,1,2,3,4,5,6,7,\ldots$ align successively along the
positive-$y$, positive-$x$, negative-$y$, negative-$x$,$\ldots$
directions. Bands with consecutive negative values
$k=0,-1,-2,-3,-4,-5,-6,-7,\ldots$ align successively along the
positive-$y$, negative-$x$, negative-$y$, positive-$x$,$\ldots$
directions. Reprinted from N. Nica, At. Data Nucl. Data Tables 160
(2024) 101682, with permission from Elsevier.}
\label{Generalized (2I+k-1) bands on helix for even A}
\end{figure*}

The same elementary change acquires a geometrical interpretation when the
generalized bands are represented on the Double Helix, as shown in
Figure~\ref{Generalized (2I+k-1) bands on helix for even A}. The family
shown in this figure corresponds to the $(sig=0,\pi=+)$ configuration on
the left-side helix from Figure \ref{Complete description of double helix for even A}, 
with the conventional $k=0$ Bohr--Mottelson band
defining the $N$ reference orientation. Successive integer values of
$k\neq0$ preserve the common rotational progression of the idealized bands
but displace their azimuthal orientations around the helix axis in successive
steps of $90^\circ$.

Using the phase-angle coordinate $\theta$ introduced for the
Double Helix representation in Eq.~(\ref{Helix quantum numbers for even A}), we define the 
interband mesoscopic phase displacement
\begin{equation}
\Delta\theta_k
\equiv
\theta_{k+1}-\theta_k .
\label{Dthetak}
\end{equation}
For neighboring generalized bands,
\begin{equation}
\Delta k=1
\qquad\Longleftrightarrow\qquad
\Delta E_\gamma=2c
\qquad\Longleftrightarrow\qquad
|\Delta\theta_k|=\frac{\pi}{2}.
\label{eq:2c_k_theta}
\end{equation}
The sign of $\Delta\theta_k$ specifies the direction of the azimuthal
displacement and depends on the sign of $k$ and on the adopted orientation
of the Double Helix.

Four consecutive unit changes of $k$ restore the same azimuthal orientation,
\begin{equation}
\Delta k=4
\qquad\Longrightarrow\qquad
|\Delta\theta_k|=2\pi ,
\label{Dk-Dthetak}
\end{equation}
while the corresponding accumulated displacement in transition energy is
\begin{equation}
\Delta E_\gamma=4(2c)=8c .
\label{DEg}
\end{equation}
Consequently, the conventional $8c$ granularity of the ideal $\Delta I=2$
rotor and the experimentally observed $2c$ Repeatability are related in the
Double Helix representation through a four-step geometrical cycle,
\begin{equation}
2c
\;\longleftrightarrow\;
\frac{\pi}{2},
\qquad
4c
\;\longleftrightarrow\;
\pi,
\qquad
8c
\;\longleftrightarrow\;
2\pi .
\label{eq:energy_theta_correspondence}
\end{equation}

It is important to distinguish the interband quantity $\Delta\theta_k$
introduced here from the intraband phase shift $\Delta\theta(I)$ defined 
for the evolution of a decay path along the Double Helix, Eq.~(\ref{Delta theta}). 
The former compares the azimuthal orientations of neighboring \emph{average}
generalized bands, whereas the latter compares successive states within a
given rotational decay sequence after subtraction of the complete $2\pi$
ideal-rotor loop. For an ideal generalized $(2I+k-1)$ band, $k$ is fixed
and the intraband phase shift is $\Delta\theta(I)=0$, while neighboring
average bands are separated by $|\Delta\theta_k|=\pi/2$.

The other three $(sig,\pi)$ classes from Figure 
\ref{Complete description of double helix for even A} generate corresponding patterns.
For each class, the appropriate $k=0$ Bohr--Mottelson band along either the
$N$ or $S$ direction defines the reference orientation on the respective helix, from which
successive positive or negative integer values of $k$ generate clockwise
or counterclockwise phase displacements in steps of
$|\Delta\theta_k|=\pi/2$. Thus, all four $(sig,\pi)$ classes acquire
definite positions on the Double Helix. As shown in Section \ref{Building up the Double Helix} 
the $k=0$ bands define the
$N$--$S$ reference directions, while the generalized $k\neq0$ bands extend
the organization over the $N$--$S$ and $E$--$W$ directions.

A particularly striking consequence of this construction is how far the
single-band ideal-rotor prototype of the Bohr--Mottelson picture is extended once
the $2c$ organization is introduced. Instead of a single ideal rotational
sequence, the generalized parametrization generates an ordered ensemble of
$k$-indexed ideal identical bands whose quantum labels acquire definite positions on the
Double Helix. The resulting geometry therefore brings the discrete quantum
structure and the semiclassical rotational picture into a common
representation.

In this sense, the \emph{Double Helix acts as a semiclassical ``generator'' of
the quantum rotational structure}: its geometrical shape represents the
average collective motion, while the discrete quantum states are embedded through 
$(I,m,E)$ and $(sig,\pi)$ structure. This coexistence
of collective and discrete quantum phenomenology in a unified geometrical framework
is precisely what motivates the interpretation of the DH as a mesoscopic
structure, intermediate between the macroscopic collective rotor and the
microscopic intrinsic degrees of freedom.

\section{Real-bands paths on the Double Helix}

\subsection{Generalized parametrization of the real bands}
\label{Generalized parametrization of the real bands}

The linear fits for the $\gamma$ energies lack the full complexity of the real
experimental bands. As shown in Ref.~\cite{Nica2024_1}, deviations
from average trajectories can be written as:
\begin{equation}
 \frac{E_\gamma}{2c}-(2I+k-1)=k'+fn ,
 \label{eq:deviation}
\end{equation}
where $E_{\gamma}$ are the real-band experimental values, $k'$ is 
an integer and $fn$ is the remaining fractional part.
$k'$ is the nearest-integer value of the difference
$E_\gamma/2c-(2I+k-1)$, and
\begin{equation}
 fn=\frac{E_\gamma}{2c}-(2I+k-1)-k' .
\end{equation}

This decomposition preserves an important property already present in the
average parametrization of Eq.~(\ref{eq:DH_average}), namely that
the integer-valued angular-momentum organization can be
separated from the real-valued inertial contribution. For the average bands,
$(2I+k-1)$ is entirely integer valued, whereas $2c$ is the real-valued
inertial scale. For real bands, Eq.~(\ref{eq:deviation}) extends
the same separation: the integer part $k'$ is incorporated into the
generalized angular-momentum coordinate, while the remaining real fractional
part $fn$ is incorporated into the inertial parameter. The experimental
energy can therefore be written as
\begin{equation}
 E_\gamma(I)=2c_{band}(2I+k+k'-1),
 \label{eq:DH_general}
\end{equation}
where the renormalized inertial parameter $c_{band}$ becomes
\begin{equation}
 c_{band}
 =c\left[1+\frac{fn}{2I+k+k'-1}\right].
 \label{c_band}
\end{equation}

Thus, $2c$ Repeatability provides the natural energy unit in which the real transition
energies can be resolved into an \emph{integer-valued angular-momentum
part}, $(2I+k+k'-1)$, and a \emph{real-valued inertial response},
represented by $c_{band}$. $k$ and $k'$ 
belong to the same integer angular-momentum framework: $k$ locates the
average rotational band within the $2c$ ensemble, whereas $k'$ specifies the
integer-valued departure of the real band from its average behavior. The
remaining noninteger deviation is carried by $fn$ and consequently absorbed
into $c_{band}$. 

\begin{figure*}[h]
\includegraphics[scale=0.5]{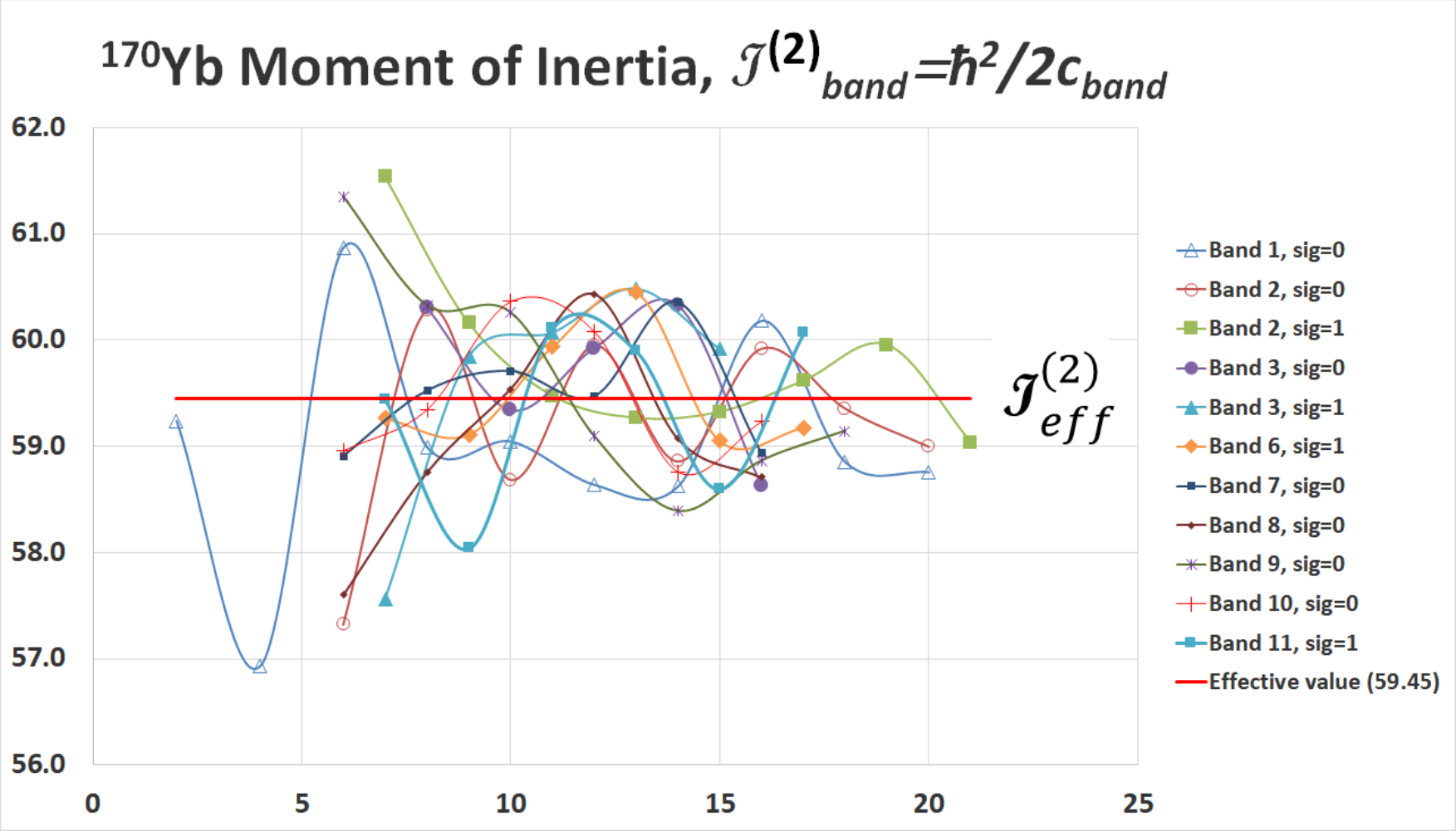}	
\centering
\caption {Band second moments of inertia, $\Im_{band}^{(2)}$, for the rotational bands of $^{170}$Yb.}
\label{Band (2) moments of inertia}
\end{figure*}

Unlike the constant $c$ in Eq.~(\ref{eq:DH_average}), which defines the
constant average effective second moment of inertia $\Im_{eff}^{(2)}$,
$c_{band}$ varies from transition to transition. Consequently, the
corresponding band second moment of inertia,
\begin{equation}
 \Im_{band}^{(2)}=\frac{\hbar^2}{2c_{band}},
 \label{Im_band}
\end{equation}
also varies along the experimental bands. In
Figure~\ref{Band (2) moments of inertia} we present the values of
$\Im_{band}^{(2)}$ extracted for $^{170}$Yb. For comparison, the constant
$\Im_{eff}^{(2)}$ value resulting from the average fitted slope is also
indicated. It determines the average rotation of the whole nucleus,
whereas the particular $\Im_{band}^{(2)}$ values oscillate around it.
A similar dependence was obtained for $^{171}$Yb in Figure~23 of
Ref.~\cite{Nica2024_1}. From the definition in Eq.~(\ref{c_band}), these
oscillations are expected to remain relatively small.

It is important to stress that taking $k'$ as an integer is not an
ad hoc assumption. It reflects the separation between the
integer-valued angular-momentum framework and the real-valued inertial
contribution that allowed for introducing the integer $k$ in the average parametrization.
Both the average $k$ values and the deviating $k'$ values are ultimately
consequences of the $2c$ Repeatability. The progression from the average to
the real bands therefore preserves the same basic organization: the integer
quantities describe where the rotational states are located relative to the
$2c$ structure, while the remaining real-number contribution describes the
variation of the inertial response.

Equation~(\ref{eq:DH_general}) consequently suggests the phenomenological
decomposition
\begin{equation}
 \underbrace{2I}_{\mathrm{macroscopic}}
 +
 \underbrace{k}_{\mathrm{mesoscopic}}
 +
 \underbrace{k'}_{\mathrm{microscopic}}
 -1 ,
 \label{eq:macro_meso_micro}
\end{equation}
in which all three terms remain part of the integer-valued angular-momentum
organization, while the experimentally varying real-valued inertial
contribution is carried separately by $c_{band}$. The $2I$ term retains the
regular collective angular-momentum progression of the ideal rotor and is
therefore associated with the macroscopic scale. The $k$ term organizes the
ensemble of average bands and generates the Double Helix structure, and is
therefore associated with the intermediate mesoscopic scale. Finally, $k'$
describes the integer departures of the real experimental bands from their
average trajectories and is associated phenomenologically with the
microscopic intrinsic scale.

The microscopic interpretation of $k'$ need not be imposed a priori.
Changes in $k'$ may certainly be matched with 
intrinsic phenomena such as pair breaking, quasiparticle alignments, band
crossings, and backbending. More generally, $k'$ together with
the experimental band moment of inertia $\Im_{band}^{(2)}$, may be viewed
as describing complementary aspects of the cumulative effect of the
microscopic interactions contained in the experimental data, as resolved
within the organization imposed by the $2c$ Repeatability. In this sense,
while the notation and physical analogy with the conventional concepts of
$\Im_{eff}^{(2)}$ and $\Im_{band}^{(2)}$ are retained, their precise
definitions and interpretation need not be identical to those used in
conventional treatments, which are not constrained by the same $2c$
granularity. Neither $k'$ nor $\Im_{band}^{(2)}$ should therefore be
restricted a priori to a one-to-one correspondence with a particular
microscopic mechanism or with a specific previously defined measure of band
dynamics. Their significance may instead lie in extending the observational
basis on which such microscopic interpretations are made.

In this way, the real experimental decay paths superimposed on the ideal
Double Helix provide a direct means of testing, and potentially refining,
the relationship between the mesoscopic and the
microscopic structural changes occurring along the rotational bands. If
systematic correlations between $k'$, $\Im_{band}^{(2)}$, and known
microscopic phenomena emerge across different nuclei, the Double Helix
representation may provide an additional experimental framework in which
the conventional microscopic interpretations can be compared and possibly
reorganized.

The complete construction can therefore be summarized schematically as

\begin{equation}
\begin{aligned}
 &\boxed{\mathrm{experimental\ rotational\ data}}\\[3pt]
 &\rightarrow \boxed{2c\ \mathrm{Repeatability}}
 \rightarrow \boxed{k\ \mathrm{average\ bands}}\\[3pt]
 &\rightarrow \boxed{\mathrm{Double\ Helix}}
 \rightarrow \boxed{k'\ \mathrm{real\ band\ deviations}} .
\end{aligned}
\label{eq:DH_sequence}
\end{equation}

%
%
%
%

The Double Helix thus emerges empirically as the intermediate structure
between the ideal macroscopic rotor and the microscopic complexity restored
by the experimental deviations. In the semiclassical interpretation explored
in this work, it represents the average mesoscopic metatrajectory of the
collective rotational motion of bulk nuclear matter.

\subsection{Linking transitions}

The representation of the yrast ground-state band on the DH is
straightforward. As in a conventional level scheme, we start from the
ground state and successively add the experimental $E_\gamma$ energies to
obtain the excitation energies of the upper levels. For the DH
representation, however, we introduce in parallel a second, generalized
angular-momentum scale by adding the individual $(2I+k+k'-1)$ contributions
associated with the successive transitions.

In Table~\ref{Table 1}, the data for the yrast ground-state band are
summarized, with the quantities associated with its individual transitions
given in columns 1--5 and the corresponding quantities for the levels in
columns 6 and 7. The latter are obtained by cumulative summation of the
transition quantities from columns 3 and 4, respectively. Thus, starting
from the ground state, both the experimental excitation energy and the
generalized angular-momentum position of each successive yrast-band level
are built up directly from the preceding transitions.

On the generalized angular-momentum scale, the values in column 7 determine
the discrete positions of the yrast-band levels on the DH stairs. On the
real-number energy scale, the corresponding experimental excitation
energies from column 6 are represented by the parabolic-arc method
introduced in Figures~21-22 of Ref.~\cite{Nica2024_1} and applied
specifically as described here in Figures 
\ref{Helix_surface_generator_for_even_A}-\ref{Helix arc and parabolic arc generator crossing} 
for $^{170}$Yb. Thus, for the yrast band,
the construction preserves simultaneously the discrete generalized
angular-momentum organization of the DH and the real experimental energies
of the levels.

For the excited bands the representation is less straightforward because
their absolute positions on the DH depend on the linking transitions,
which connect low-lying levels of the yrast band with the bandheads of the
excited bands. As discussed in Ref.~\cite{Nica2024_1}, the linking
transitions differ substantially from the regular rotational transitions
within the bands, namely the $\Delta I=2$, $E2$ in-band transitions and the
$\Delta I=1$, $M1$ crossover transitions between signature-partner bands.
For the latter $\Delta I=1$ transitions, the parametrization follows
directly by analogy with Eqs.~(\ref{eq:DH_general})--(\ref{c_band}),
\begin{equation}
 E_\gamma(I)=2c_{band}(I+k+k'),
 \label{eq:DH_general1}
\end{equation}
with
\begin{equation}
 c_{band}
 =c\left[1+\frac{fn}{I+k+k'}\right].
 \label{c_band1}
\end{equation}

The linking transitions have a distinctly different character. Their
energies are generally much larger than those of the regular in-band and
crossover transitions. Moreover, because they connect states belonging to
different microscopic configurations of the excited and yrast bands, they
may contain a substantially stronger intrinsic-structure component than
the regular collective transitions within a rotational band. In this
sense, their parametrization necessarily approaches more closely the
microscopic side of the macro--meso--micro description developed above.

A related difficulty was already encountered for $^{171}$Yb in
Ref.~\cite{Nica2024_1}, where we identified the so-called
\emph{overscale} effect. If the linking transitions are treated with the
same parametrization used for the regular band transitions, their much
larger energies generate correspondingly large $(k+k')$ values. The
bandheads of the excited bands are then displaced toward generalized
angular-momentum domains substantially higher than those expected from
their physical spin ranges, and with them all their levels.

The treatment of the linking transitions is therefore a particularly
challenging part of the DHLS construction. Ultimately, their
parametrization should incorporate the microscopic character of the
interconfiguration coupling consistently with the overall DH geometry and
its mesoscopic organization. Such a microscopic treatment is not yet
available. We therefore readopt here the phenomenological renormalization
procedure introduced in Ref.~\cite{Nica2024_1}, in which the measured
transition energy is preserved while its representation is redistributed
between the generalized angular-momentum and inertial factors.

For the present $^{170}$Yb analysis the rescaling transformation is written
as
\begin{equation}
\begin{split}
 E_{\gamma,\mathrm{linking}}
 &=2c_{band}(-2I+k+k')  \\
 &=2c_{band}
   \left[1+\frac{k}{-2I+k'}\right](-2I+k') \\
 &=2c_{\mathrm{linking}}(-2I+k'),
\end{split}
\label{rescaling}
\end{equation}
where
\begin{equation}
 c_{\mathrm{linking}}
 =c_{band}\left[1+\frac{k}{-2I+k'}\right].
 \label{c_linking}
\end{equation}
The transformation leaves the experimental linking-transition energy
unchanged. What is modified is its decomposition between the integer
generalized-angular-momentum contribution and the real-valued inertial
factor. In this procedure, $k$ therefore acts as a common
\emph{trade-off} parameter between the angular and inertial components of
the representation.

A qualitative motivation for such a common contribution can already be
seen from the experimental $E_\gamma$ versus spin-$I$ dependences 
from Figure \ref{170Yb_Rotational_Bands}. The
yrast band has a strikingly different dependence from the excited bands,
whereas the latter form a comparatively more homogeneous group. This
behavior is consistent with different effective rotational regimes for the
yrast and excited-band structures. In this phenomenological sense, the
common $k$ value provides an ``inertial adaptation'' of the ensemble of
excited bands to the yrast-band DH reference scale. It should therefore
not be interpreted as an additional angular momentum physically carried
by an individual linking transition, but rather as an average, uniform
contribution common to the linking-transition ensemble.

To determine this common contribution the least-squares condition is written as
\begin{equation}
 \sum_{i}^{Ensemble}
 \left[
 \frac{E_{\gamma,\mathrm{linking}}(I_i)}{2c}
 -
 (-2I_i+k)
 \right]^2
 =\mathrm{min}.
 \label{k_rescaling}
\end{equation}
The value $2c=16.82$~keV determined above is applied uniformly to all
linking-transition energies listed in
Tables~\ref{Table 12}--\ref{Table 21}. The optimization of the common
trade-off contribution gives
\begin{equation}
 k=76 .
 \label{eq:k_linking}
\end{equation}
The fitted common $k$ value enters the initial decomposition of each
linking-transition energy and thereby the determination of $k'$; under
the rescaling of Eq.~(\ref{rescaling}), the $k$ contribution is subsequently
transferred to $c_{\mathrm{linking}}$, leaving $(-2I+k')$ as the generalized
angular-momentum contribution used to locate the linked bandhead on the DH.

\begin{figure*}[h]
\includegraphics[scale=0.5]{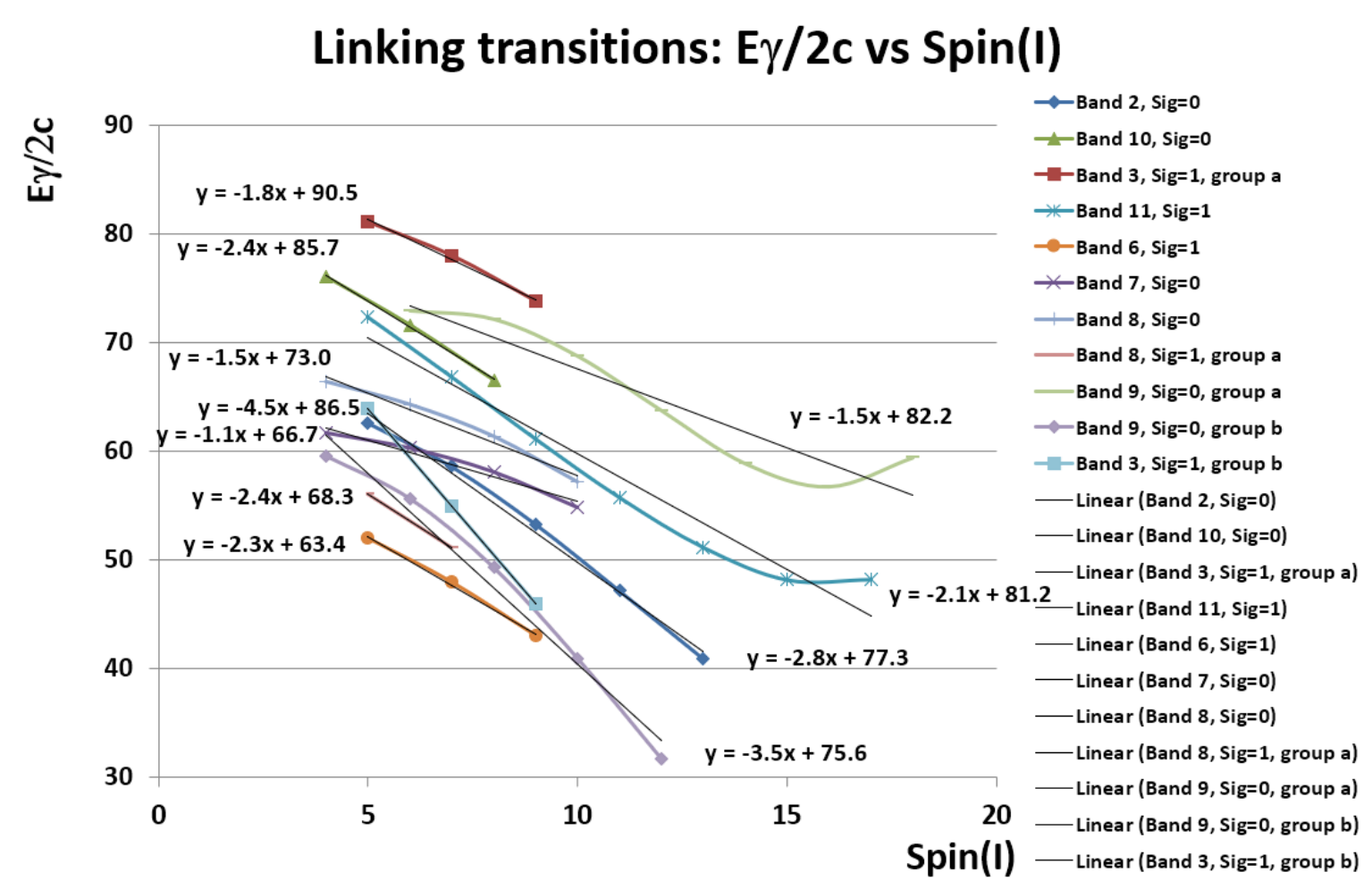}	
\centering
\caption{$E_{\gamma}$ versus spin $I$ for the experimental linking-transition energies, together with their linear regressions.}

\label{linking_regressions}
\end{figure*}

\begin{figure}[h]
\includegraphics[scale=0.35]{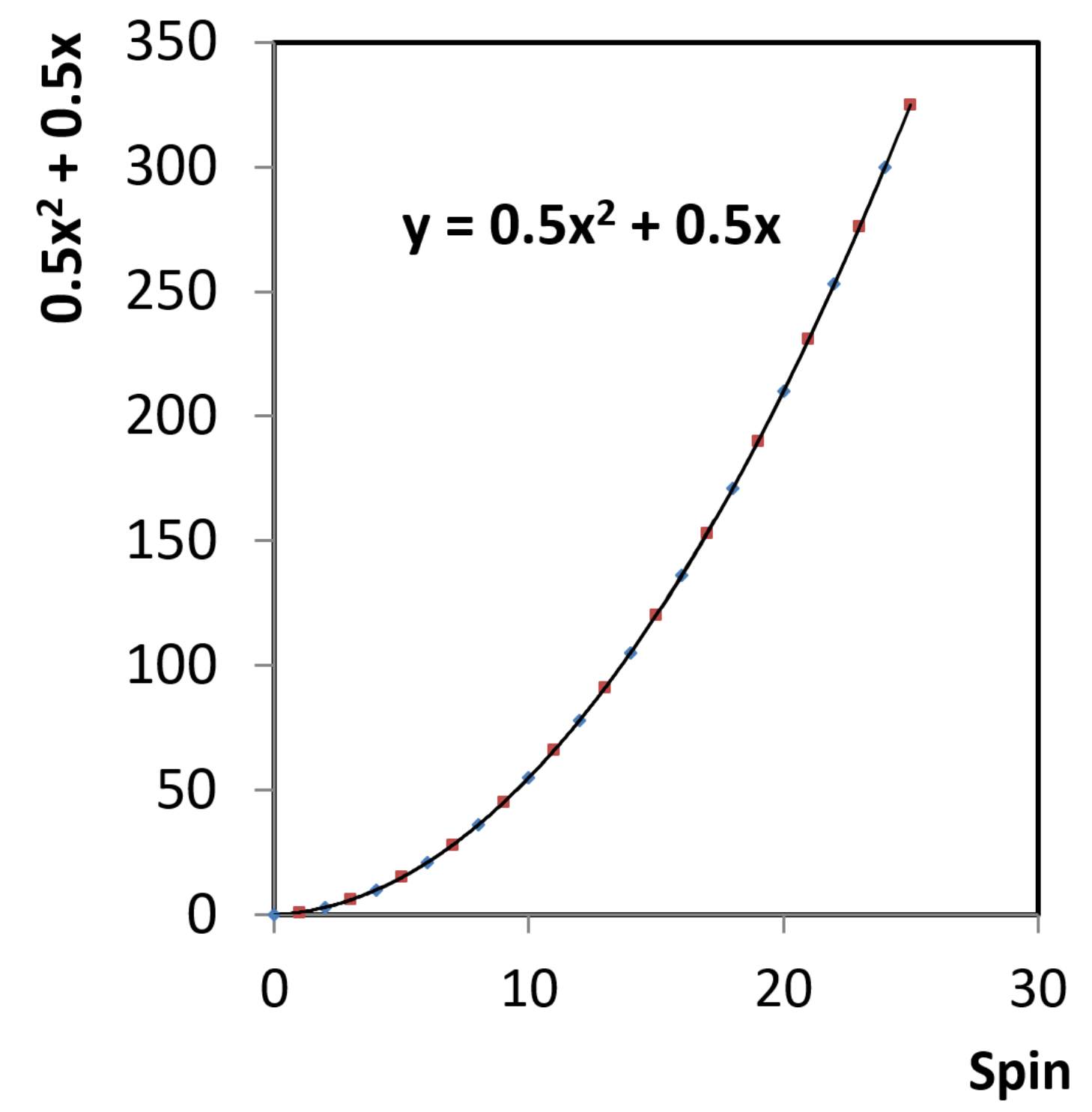}	
\centering
\caption{Helix-surface generator: the parabolic arc that, when rotated
about the vertical coordinate axis, generates the paraboloid surface
for an even-$A$ helix. Blue diamonds correspond to the $sig=0$
even-spin sequence and red squares to the $sig=1$ odd-spin sequence
on the $x$ axis; the corresponding $y$ values are the integers
$0.5I(I+1)$. The parabola $y=0.5x^2+0.5x$ is the continuous
real-valued curve passing through these discrete points and is used to
represent the real-valued experimental energies, as illustrated in
Figure~\ref{Helix arc and parabolic arc generator crossing}.}
\label{Helix_surface_generator_for_even_A}
\end{figure}

\begin{figure}[h]
\includegraphics[scale=0.5]{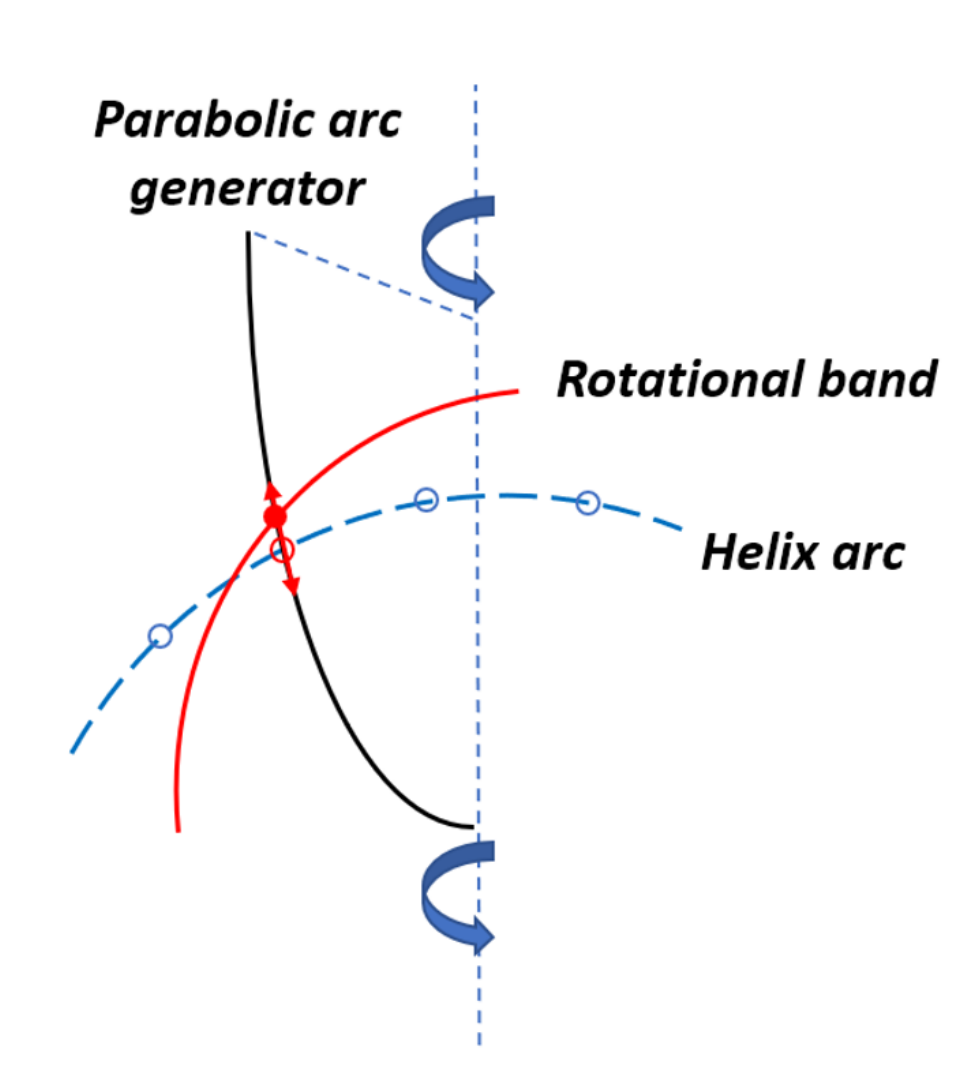}	
\centering
\caption {Illustration of how to place real-number energy levels in the Double Helix Level Scheme using the parabolic arc method. The level is placed initially at its position on the helix arc according to its generalized angular momentum coordinate, $\sum_{levels}^{} (2I+k+k'-1)$ from column 7 of Tables \ref{Table 1}-\ref{Table 11}, with the parabolic arc generator rotated to pass through it. Next, its position is adjusted by moving it up or down the parabolic arc generator 
to its final position given by
the $\sum_{levels}^{} (E_\gamma(I)/2c)$ value in column 6 of the same tables.
Reprinted from N. Nica, At. Data Nucl. Data Tables 160, (2024), 101682, with permission from Elsevier.}
\label{Helix arc and parabolic arc generator crossing}
\end{figure}

The choice of the $-2I$ dependence in Eq.~(\ref{rescaling}) is itself based
on the experimental behavior of the linking transitions. We performed a
separate study of their $E_\gamma$ versus spin-$I$ dependences, shown in
Figure~\ref{linking_regressions}. The slopes of the corresponding linear
regressions vary approximately between $-1.1$ and $-4.5$, with an average
value of about $-2.4$. All of these dependences decrease with increasing
spin. We therefore adopted the simple integer $-2I$ dependence for the
angular part of the linking-transition parametrization. The resulting
$(-2I+k')$ generalized angular-momentum values determine the DH positions
of the excited-band bandheads, from which their experimental decay paths
can be constructed on the DHLS.

It is useful to compare this result with the $^{171}$Yb treatment of
Ref.~\cite{Nica2024_1}. In the present even-even nucleus the $-2I$
dependence can be used uniformly for the linking-transition ensemble,
whereas for $^{171}$Yb a combination of different $I$ dependences and
signs was required: $I$, $-I$ and $2I$. 
In the present $^{170}$Yb case all the regression
lines in Figure~\ref{linking_regressions} decrease with increasing spin,
which naturally determines the negative sign. In $^{171}$Yb, by contrast,
some of the corresponding dependences increased with spin while others
decreased, requiring both signs.

This difference appears naturally related to the different signature
organization of the even- and odd-$A$ double helices. The distinction can
be seen qualitatively by comparing 
Figures~\ref{Complete description of double helix for even A}-\ref{Complete description of double helix for odd A} (reproduced
after Figures 13 and 18 of Ref.~\cite{Nica2024_1}), which give detailed representations of the DH
levels for even- and odd-$A$ nuclei, respectively. For the odd-$A$ case, the two signature series are interspersed on each
helix. Consequently, the DH contains a denser sequence of levels separated
by $c$, while levels belonging to the same signature remain separated by
$2c$. The associated generalized energy coordinates $E$ (in units of $2c$) 
from the $(I,m,E)$ triplets therefore differ
by half-integer steps of $2c$ for different signatures, 
but by integer steps of $2c$ for identical signatures. Therefore for the 
odd-A case, the particular signature structure restricts the possible values for
linking-transition parametrization to either $I$ for bands of opposite signatures, 
or $2I$ for bands of identical signatures, respectively.

For the even-$A$ case the situation is simpler. The two signature series
coincide at the corresponding positions on the helices, so that consecutive
available DH levels are separated directly by $2c$. The generalized energy
coordinates are consequently integer valued and the additional half-step
structure characteristic of the odd-$A$ case is absent. This permits the
simpler uniform $2I$ dependence adopted here; the experimental regressions
of Figure~\ref{linking_regressions} further select its negative sign.
Thus, the $-2I$ form used for $^{170}$Yb is not transferred directly from
the previous odd-$A$ analysis, but is selected empirically within the
simpler signature organization of the even-even DH\footnote{There is
a mismatch between the listed fitting expression (written only with the $2I$ dependence) and 
the expression of linking-transition energy (written only with the $I$ dependence) in
Ref.~\cite{Nica2024_1}. Despite this, the numerical treatment reported
there used the appropriate linking-transition dependences.}.

The present treatment of the linking transitions should not be regarded
as final, and a more complete description of the inertial redistribution
will require a theoretical treatment of the microscopic interconfiguration
dynamics integrated with the full geometry and physics of the Double Helix.
Until such a treatment is available, the present renormalization provides
a simple and effective phenomenological procedure for placing the
excited-band structures consistently on the DH while preserving the
measured transition energies.

\subsection{Construction of the $^{170}$Yb Double Helix Level Scheme}

Tables \ref{Table 1}--\ref{Table 11} show the rotational-band data and 
Tables \ref{Table 12}--\ref{Table 21} the linking-transition data. For the band tables,
the first line, shown in bold, gives the data of the bandhead.
We observe a single anomalous negative value of $-2$ for the bandhead of
Band 2, $sig=0$ in Table \ref{Table 2}. While the values of the helix stairs are positive, 
a negative value can still be represented, but on the clockwise-rotating DH
rather than on the conventional counterclockwise one. As this is the only such situation,
it is not clear at this stage whether the value is physical or a consequence of the
phenomenological treatment of the linking transitions. If physical, such a value
would indicate that after the band reaches the bottom of the counterclockwise
helix, the rotation can continue onto the clockwise one, thereby inverting
the direction of rotation. In the present paper we did not represent this particular
value on the new DHLS. 

When a level can be reached on different routes on the level scheme, its value 
should be the same irrespective of the route, which happens for most levels.
However, for the cases underlined in columns 4 of the tables, the calculated 
values can differ by one unit for different routes, due to rounding-off inconsistencies.
We explained this situation in Ref. \cite{Nica2024_1} for $^{171}$Yb; here we review it 
briefly. For a generic example, a $k'+fn=2.45$ deviation can be decomposed as either $k'=2, fn=0.45$ with $0<|fn|<0.5$, or $k'=3, fn=-0.55$, with $0.5<|fn|<1.0$. 
To solve the inconsistencies for the cases underlined in columns 4 of the tables,
we accepted the second decomposition. For fewer cases---actually just one for $^{170}$Yb
additionally marked with an asterisk, namely $\underline{2}^*$ in Table \ref{Table 15}---rebalancing the level
required taking $1.0<|fn|<1.5$. We used multiple loop routes containing linking transitions 
or crossover transitions and obtained all the levels uniquely defined irrespective of route.

Once we obtained the bandheads of the excited bands by adding the low levels of the
yrast band and the corresponding linking transitions, the representation of the excited bands
on the helices is made using level energies and the angular momenta from columns 6 and 7
of Tables \ref{Table 1}-\ref{Table 11}. The procedure described in detail in \cite{Nica2024_1} is reviewed here briefly for the case of even-A nuclei. Finding the positions of the generalized angular 
momenta of the levels simply involves counting the number of steps from column 7 on the 
respective helix. 
To represent the final real-number level energies, we use the parabolic arc generator method given
in Figures 21 and 22 in \cite{Nica2024_1}, replacing the first one here with Figure 
\ref{Helix_surface_generator_for_even_A} for even-A nuclei and reprinting the second
as Figure \ref {Helix arc and parabolic arc generator crossing}.

Solving the equation for the $y$ values from column 6 of the band tables
\begin{equation}
0.5x^2+0.5x-y=0
 \label{x-y eq for even A}
\end{equation}
gives the only positive solution
\begin{equation}
x=\frac{(\sqrt{1+8y}-1)}{2}
 \label{x position even A}
\end{equation}
Once we found the $(x,y)$ real-number coordinates of the level energies on the helix, 
we represent them
on the parabola generator passing through the helix stairs from column 7. Thus, 
the generalized angular momentum integer numbers from column 7 are represented
on the discrete helical structure, while the real-valued quantities of the level energies 
from column 6 are represented
on the continuous parabola generator ``meridian'' perpendicular to the discrete
DH. Finally, only the energy value is marked, at the position strictly ``vetted'' by 
its generalized angular momentum value.

\begin{figure}[h]
\includegraphics[scale=0.45]{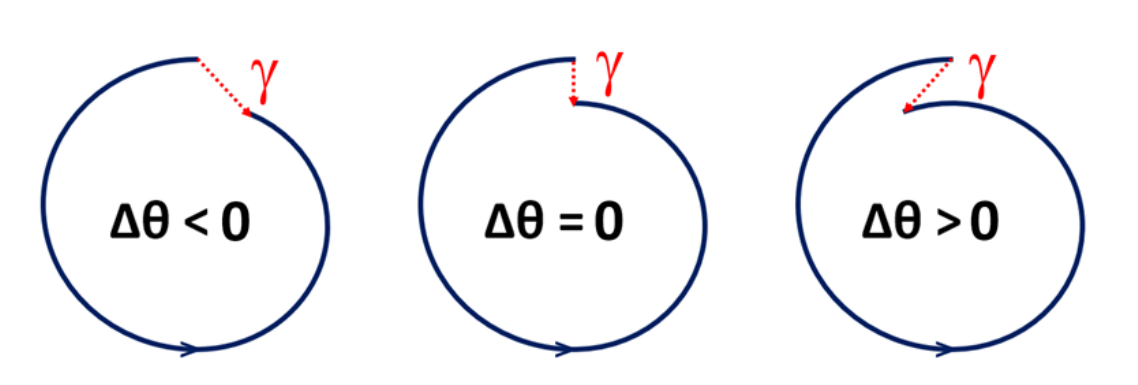}	
\centering
\caption {Elementary $\Delta \theta$ phase shifts of the $E2$, $\Delta I=2$ $\gamma$ transitions shown as red arrows between the open extremities of elementary helix loops. 
$\Delta \theta=0$ phase shifts correspond to the $2\pi$ helix rotation characteristic of the $(2I+k-1)$ bands. With constant $k$ and $\Im_{eff}^{(2)}$, these bands depend only on the pure $2I$ macroscopic nuclear rotation with characteristic $\gamma$-ray decay paths directed along $x$ or $y$ axes, as shown here (middle) and in Figure \ref{Generalized (2I+k-1) bands on helix for even A}. 
For $\Delta \theta\neq 0$ phase shifts the difference is made by the cumulative $(k+k')$ effects coming from 
the interference of the intrinsic (single-particle) motion with the $2I$ macroscopic motion
in the $(2I+k+k'-1)$ bands, producing apparent rotations of the decay paths on the double helix (precessions), as seen here (left-right) and in Figure \ref{170Yb_DHLS}. For $\Delta \theta(I) < 0$ ($\Delta \theta(I) > 0$) the microscopic rotation itself is clockwise (counterclockwise), giving the corresponding clockwise (counterclockwise) precessions of the $\gamma$-ray decay paths on the double helix.
Reprinted from N. Nica, At. Data Nucl. Data Tables 160, (2024), 101682, with permission from Elsevier.}
\label{k' apparent band rotation on the helicoid}
\end{figure}

When represented on the Double Helix, the experimental rotational bands exhibit
the phenomenon of apparent rotations, or precessions. This characteristic behavior
is due to the $k'$ term in the generalized decomposition in Eqs. (\ref{eq:DH_general},\ref{c_band}).
Thus, using the phase angles $\theta(I)$ from Eq. (\ref{Helix quantum numbers for even A}), which defines the angular position of each stair on the Double Helix, the difference between consecutive 
band levels
\begin{equation}
\Delta \theta(I)=\theta(I)-\theta(I-2)-2\pi
\label{Delta theta}
\end{equation}
describes the precession of the rotational bands on the Double Helix. 
As shown in Figure 25 of Ref. \cite{Nica2024_1}, reproduced here 
in Figure \ref{k' apparent band rotation on the helicoid}, there are three typical
situations: $\Delta \theta(I)<0$ for clockwise precessions, $\Delta \theta(I)>0$ 
for counterclockwise precessions, and $\Delta \theta(I)\approx 0$ for 
the borderline transitions that correspond to full $2\pi$ rotations on the helix.

\section{Double Helix cartography of rotational motion in $^{170}$Yb}


\subsection{Double Helix Level Scheme of $^{170}$Yb}

The complete DHLS of the experimental rotational bands of $^{170}$Yb,
including the full $3D$ representation and its three $2D$ projections, is
presented in Figure \ref{170Yb_DHLS}. As for $^{171}$Yb, because of the
complexity of the figure, we represent only the in-band $E2$ transitions,
omitting the linking transitions in the lower part of the figure and the
$M1$ crossover transitions between the signature partners of Bands 2 and 3.
The subset of Bands 1, 6, 7, and 8 is presented separately in Figure
\ref{170Yb_DHLS_group11}, that of Band 2 (both signatures), Bands 9 and 11 in
Figure \ref{170Yb_DHLS_group12}, and that of Band 3 (both signatures), Bands
10 and 11 in Figure \ref{170Yb_DHLS_group2}. These subsets are shown
separately for comparison and for the more detailed discussion below.

To examine the overall DHLS, let us first consider the $x-z$ and $y-z$
projections (lateral views) on the right-hand side of Figure
\ref{170Yb_DHLS}. Three regions can be distinguished:\\
(a) The region from the ground state up to about 100 generalized units is
occupied uniquely by Band 1 with $sig=0$, the yrast band. The absence of the
excited bands from this lower region is consistent with the pairing gap
characteristic of even-even nuclei;\\
(b) At about 100 units, the band trajectories appear to stall and organize
themselves into nearly parallel and approximately equal circular paths;\\
(c) Over most of the region from about 100 to 300 units, a large variety of
rapidly evolving rotational paths is observed.

These general features can also be followed in the $x-y$ projection in the
lower-left panel of Figure \ref{170Yb_DHLS}. The most striking pattern is that
of Bands 1, 6, 7, and 8, shown in Figure \ref{170Yb_DHLS_group11}. They group
together in the $S$ direction, forming a quartet of consistently aligned,
strongly backbending bands. Among them, Bands 6, 7, and 8 nearly overlap over
most of their paths, while the yrast Band 1 follows the same general pattern
at some distance. These features can be seen in all four panels of Figure
\ref{170Yb_DHLS_group11}. Another remarkable common feature is the change in
the apparent direction of rotation: all four bands evolve clockwise at higher
excitation and change to counterclockwise after the backbending.

A second characteristic group is shown in Figure \ref{170Yb_DHLS_group12}.
In contrast to the strongly backbending bands of Figure
\ref{170Yb_DHLS_group11}, these trajectories are only weakly perturbed and
are oriented approximately along the four principal DH directions: $N$ for
Band 9, $S$ for Band 2 with $sig=0$, $E$ for Band 2 with $sig=1$, and $W$ for
Band 11. Their lower paths converge toward the same ``storage ring'' as Bands
6, 7, and 8 of the preceding group, so that seven band trajectories appear to
stall in this region. Small departures from this otherwise regular behavior
are also visible. Most notably, Band 11 exhibits a small terminal backbending
at its lowest excitation, while Band 9 and Band 2 with $sig=1$ show small
upbendings, involving approximately three and two aligned states,
respectively. The bands of this group evolve predominantly counterclockwise
along their paths, except for the small clockwise change of Band 11 in its
lowest part.

The third group, shown in Figure \ref{170Yb_DHLS_group2}, contains Band 3
(both signatures), Band 10, and Band 11. Band 11, already included in the
second group, is also shown here because, together with Band 10, they exhibit
a behavior opposite to the strong backbending pattern of the first group:
the corresponding paths evolve counterclockwise at higher excitation and
clockwise toward lower excitation. 

Band 3 and Band 10, on the other hand, are almost completely or partially
aligned with the $N$ and $E$ directions, respectively. The states along these
aligned segments are of the generalized ideal-rotor type illustrated in
Figure \ref{Generalized (2I+k-1) bands on helix for even A}, corresponding to
$k'=0$. It is therefore interesting to check whether their orientations agree
with those expected from their $k$ values. From Figure
\ref{Figs_Gamma_and_fits}, the two signatures of Band 3 have $\pi=-$ and
$k=2$. Taking the $S$ direction as the reference orientation on their
respective helices, $k=2$ gives the $N$ direction, as observed in Figure
\ref{170Yb_DHLS_group2}. Band 10 has $\pi=-$, $sig=0$, and $k=3$; again
starting from the $S$ reference direction, its expected orientation is $E$,
in agreement with Figure \ref{170Yb_DHLS_group2}. The other bands with
$k'\neq0$ are more difficult to examine in this way because their paths are
generally too short to establish a clear asymptotic orientation.

It is also interesting that Band 10 displays all three types of rotational
behavior introduced in Figure \ref{k' apparent band rotation on the helicoid}.
Its three highest states, aligned along the $E$ direction, correspond to
$\Delta\theta(I)\simeq0$; they are followed successively by a counterclockwise
segment with $\Delta\theta(I)>0$ and a clockwise segment with
$\Delta\theta(I)<0$. These changes of direction motivate the more quantitative
phase-shift analysis presented in the following subsection.

Finally, it is unclear why the counterclockwise-to-clockwise
backbending occurs. In both
$^{171}$Yb and $^{170}$Yb, backbending from clockwise to counterclockwise
strongly dominates, suggesting that the counterclockwise-to-clockwise
behavior of Bands 10 and 11 is abnormal. Technically, if both clockwise 
and counterclockwise groups of DHs were simultaneously active as 
shown in Figure~\ref{Complete set of 4 helixes for integer spins},
and if Bands 10 and 11 pertained to the clockwise-rotating group, their
backbending would ``normalize'' from clockwise to counterclockwise.

This can be seen directly in the $x-y$ projection (view from above) of the figure, because in this
case the actual bands would transform into their symmetrical counterparts
relative to the horizontal diameter; the ``abnormal'' Bands 10 and 11
would then align their backbendings with the ``canonical'' type. However,
resolving the initial ``abnormality'' of the inverse-precessing backbending
would lead to an even more fundamental question: \emph{could the nuclear
matter semiclassically follow opposite directions of rotation within the
same nucleus?} Even if this discussion is strongly hypothetical, it exposes
exactly the kind of question made possible by the DH setup, where the
direction of rotation naturally appears as a consequence of the
Repeatability of the experimental data.

\subsection{Phase shift analysis}

Using Eq. (\ref{Delta theta}) for the initial and final levels of an $E2$ $\gamma$ transition
gives the amount by which its angular path is shorter or longer than $2\pi$, as illustrated
in Figure \ref{k' apparent band rotation on the helicoid}. If a series of shorter paths with 
$\Delta \theta(I)<0$ accumulates, the band will precess clockwise, or counterclockwise
if the opposite, $\Delta \theta(I)>0$, occurs. $\Delta \theta(I)\approx0$ means
the transitions correspond to full $2\pi$ macroscopic rotations with no 
$k'$ contribution from the microscopic effects (or with $k'$ constant over several transitions, like $k$). 
Therefore $\Delta \theta$ phase shifts provide a measure of the microscopic effects
as specifically defined by the general parametrization of the Double Helix, Eqs. (\ref{eq:DH_general},\ref{c_band}).

The whole picture of $\Delta \theta$ phase shifts for $^{170}$Yb is shown in Figure \ref{170Yb_phase_shifts_all}
followed by Figures \ref{170Yb_phase_shifts_group110}-\ref{170Yb_phase_shifts_group20} for subgroup analysis.
The analysis of these figures is to be correlated with the analysis of the DH rotational bands in 
Figures \ref{170Yb_DHLS}-\ref{170Yb_DHLS_group2}. Figure \ref{170Yb_phase_shifts_all} shows
the main characteristics of $^{170}$Yb rotational bands:\\
(a) Bands 1, 6, 7 and 8 start in the negative clockwise domain of $\Delta \theta$ and sharply cross
the borderline $\Delta \theta=0$ to the positive counterclockwise domain.
Each crossing of the borderline gives a backbending on the DHLS representations
of the bands, from clockwise to counterclockwise in this case, as seen in Figure \ref{170Yb_DHLS_group11};\\
(b) Bands 2 (both signatures) and 9 stay entirely in the positive domain which means they have
no backbending, precessing continually counterclockwise, as seen in Figure \ref{170Yb_DHLS_group12};\\
(c) Bands 3 of both signatures stay mostly on the borderline with no crossing, with just one state
that "escapes" in the negative domain. This correlates with Figure \ref{170Yb_DHLS_group2}
where the bands stay firmly on the $N$ side of the $y$ axis due to their type as discussed above,
making an "upbending" appearance. Each has just one level slipping into the negative domain: highest excited
for Band 3 $sig=0$ giving a short clockwise precession; and lowest excited for Band 3 $sig=1$ 
giving a short clockwise precession too, corresponding to their negative domain;\\
(d) Finally, Bands 10 and 11 cross the borderline from positive domain at higher excitations  
to the negative domain, which gives the inverse backbending compared with the first group
in Figures \ref{170Yb_DHLS_group11}, from counterclockwise to clockwise, as seen in 
Figure \ref{170Yb_DHLS_group2}. As discussed before, Band 10 experiences all $\Delta \theta$
possibilities, starting with three aligned points on the borderline axis, shifting to the positive domain,
and finally crossing to the negative domain, which in Figure \ref{170Yb_DHLS_group2} translates to $E$ direction, 
counterclockwise, and clockwise, respectively.

In the next three figures we will make some more detailed observations that may prove instrumental
for the future development of the DH physics especially when systematic "cartography" 
is developed. With that in mind, consider Figure \ref{170Yb_phase_shifts_group110} showing the reduced set of six bands and observe the following:\\
(e) There are roughly two dominant directions of the band paths as marked in the figure by the 
crossed dashed lines 1 and 2:\\
\indent
(1) Band 1 starts on direction 2 and changes to direction 1 in its lower path, as seen in the insert;\\
\indent
(2) Both signatures of Bands 2 also change direction, but complementary to Band 1,
from direction 1 to 2, as made clear by the insert;\\
\indent
(3) Bands 6, 7 and 8 follow direction 2 without deviation.\\
Moreover, a careful observation reveals that the upper part of Band 7 is superimposed on Band 1 
while its lower part is superimposed on the lower part of Band 2, $sig=1$, acting as a bridge between these band crossings. 
Similarly, the lower part of Band 6 is superimposed on the lower part of Band 2, $sig=0$, with Band 8 close by. 
Therefore, along the lower part of direction 2 these two groups 
are almost parallel like both Bands 2 after their ``band-crossing'' with Band 1:
the lower Band 2, $sig=1$, Band 7 (of $sig=0$) group, and the lower Band 2, $sig=0$, Band 6 (of $sig=1$) (note the opposite signatures associations), running lower at a spin distance of about $\Delta I \approx 3$. Band 8 stays closer to the latter group. 
This suggests that, when distinct bands align almost perfectly as discussed above, the microscopic contributions are very similar.

The band trajectories also indicate that Band 1 and Bands 2 may start
to interact, roughly exchanging their trajectories, with possibly substantial changes in their microscopic structures. 
At the same time Bands 6, 7 and 8 show no corresponding deviation within their paths. 
As $\Delta \theta$ phase shifts depend on the microscopic effects, our DH approach could indicate where microscopic interactions have a marked effect. 

Next, Figure \ref{170Yb_phase_shifts_group30} shows Band 9 that spans
two directions marked 2 and 3 in the figure. The angle between the two directions is larger, 
possibly reflecting a stronger shifting effect than seen in the previous figure. Interestingly, 
direction 2 in this figure coincides with direction 2 in Figure \ref{170Yb_phase_shifts_group110}, which 
suggests a possible correlation between these two groups.

Finally, Figure \ref{170Yb_phase_shifts_group20} shows the remaining Bands 3 (both signatures), 10 and 11.
For most of their paths, Bands 3 follow the vertical direction 4, together with the upper parts of Bands
10 and 11. Then Bands 10 and 11 turn to direction 1 from Figure \ref{170Yb_phase_shifts_group110}, also
followed by the upper part of Band 3, $sig=0$. The lower parts of Bands 10, 11 and 3, $sig=1$ finally bend on
direction 3 of Band 9 from Figure \ref{170Yb_phase_shifts_group30}, crossing the $\Delta\theta=0$ borderline
from the positive to the negative domain with the ``anomalous'' backbending in Figure \ref{170Yb_DHLS_group2}.

To conclude, in Figure \ref{170Yb_phase_shifts_all_directions} we collect all
the grouping directions, which illustrates the pattern emerging due to the cumulative microscopic effects, 
as brought out clearly by the DH approach. Figure \ref{170Yb_phase_shifts_5_directions}
shows a simplified version with the four directions of Figure \ref{170Yb_phase_shifts_all_directions}.  
To this we added direction 5 of mildest slope, branching off from direction 2 for the lowest part of Bands 2 (both signatures), 6, 7, 8 and 9, which stall in the ``storage ring'' from Figure \ref{170Yb_DHLS}. 
It looks like the directions 1 and 4, 2 and 5 make an angle of about $20^\circ$,
directions 1 and 2, 3 and 4 an angle of about $40^\circ$, and direction 3 and 5 a sharp angle
of about $60^\circ$, suggesting directions occurring at multiples of $20^\circ$, or $\pi/9$.

Overall, the phase-shift analysis appears capable of revealing how microscopic interactions affect the macroscopic rotational motion of the nucleus, thereby providing qualitative insight into the underlying microscopic dynamics in a manner specific to the DH framework. The fact that bands maintain relatively constant slopes along common grouping directions may indicate a similar and regular evolution of their microscopic contributions, suggesting that these bands exhibit closely related, or even nearly identical, microscopic behavior. Changes in these directions may, in turn, reveal band crossings and provide a map of changes in the underlying microscopic interactions.

Unlike traditional experimental or theoretical approaches that generally examine microscopic effects on a band-by-band basis, the DH phase-shift analysis provides an empirical view of the correlated microscopic behavior across the entire ensemble of rotational bands.

Although the evidence from a single nucleus is insufficient to draw firm conclusions, this interpretation is encouraged by the observation that a similar empirical ``directional'' phase-shift analysis also appears possible for $^{171}$Yb, as illustrated in Figure 26 of Ref.~\cite{Nica2024_1}.

\subsection{Generalized angular momentum analysis}

In this last subsection we attempt the separation of macroscopic, mesoscopic and microscopic
effects based on the DH methodology. Consider the last three columns in 
Tables \ref{Table 1}-\ref{Table 11} for the rotational bands of the $^{170}$Yb nucleus. Columns
7 and 8 contain the generalized angular momenta of the experimental and ideal levels of $^{170}$Yb,
respectively. Previously, we used 
the energies of the experimental levels in column 6 together with their generalized angular momentum in column 7
to draw the DHLS of $^{170}$Yb. This combined the real-valued energy scale used in the conventional 
level-scheme representations with the new integer-valued generalized angular-momentum scale resulting
from incorporating the newly observed property of $2c$ Repeatability. 

Column 8 for the generalized ideal-rotor levels, $\sum_{}^{} (2I+k-1)$, 
is generated cumulatively in the same way as column 7 was obtained from the
corresponding quantities in column 4. For this purpose, we use directly
the data from the fits in Figure \ref{Figs_Gamma_and_fits}; a separate
column analogous to column 4 is therefore not introduced.

Next, we still need to determine a suitable starting pedestal (i.e., an initial offset height) for each band.
For each band, we obtained the optimum pedestal by a least-squares fit of
the quantity:
\begin{equation}
\min_{pedestal} \sum_{I} \left[
\sum_{}^{} (2I+k+k'-1)
-
\sum_{pedestal}^{} (2I+k-1)
\right]^2
\label{fit offset}
\end{equation}
Geometrically, for each band this is equivalent to moving the whole
$\sum_{}^{} (2I+k-1)$ structure on the Double Helix until it reaches
the minimum overall squared distance from the reference, 
$\sum_{}^{} (2I+k+k'-1)$. The pedestal values determined by the fit are given in the first 
row of the tables on columns 8.

\begin{figure*}[h]
\includegraphics[scale=0.55]{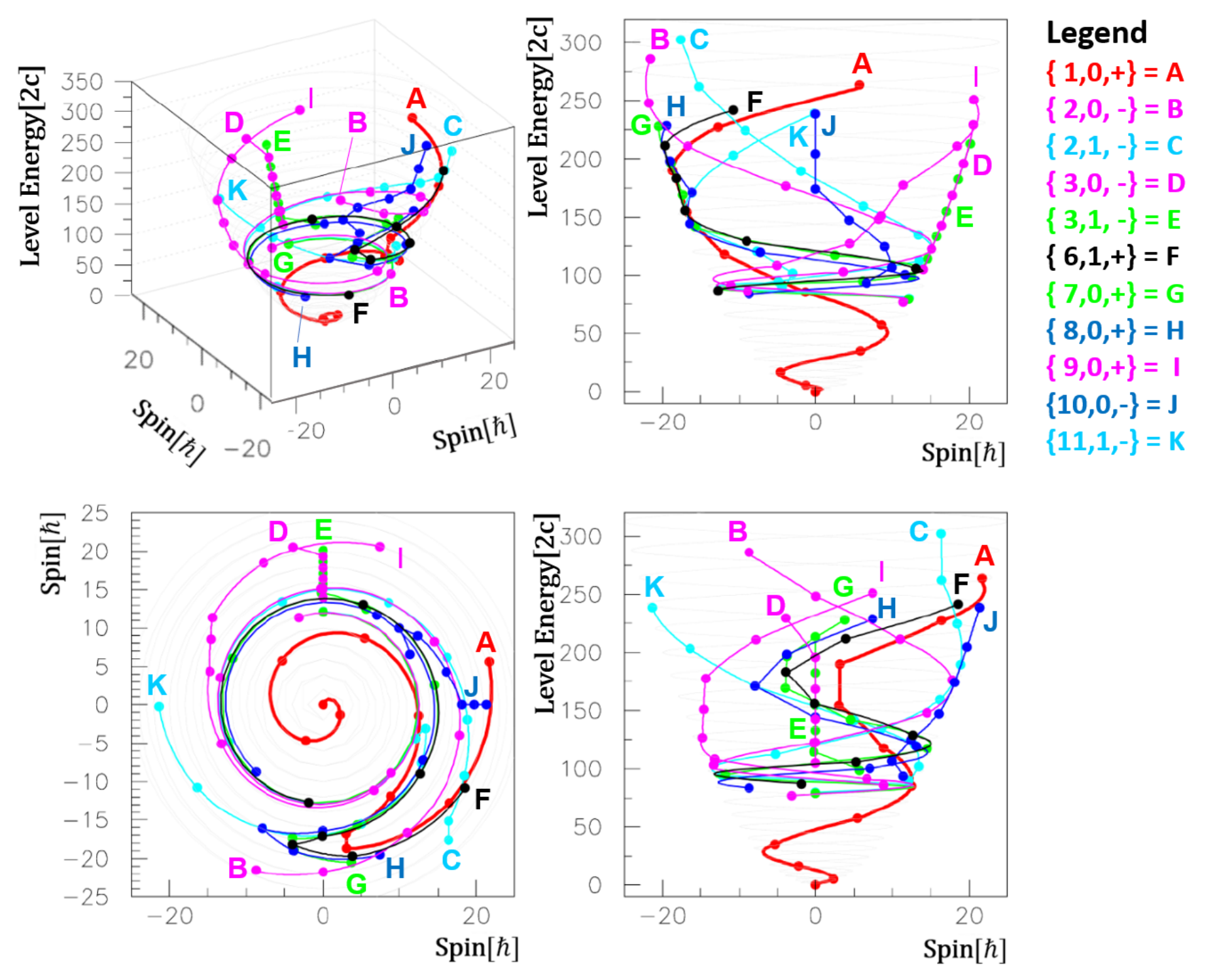}	
\centering
\caption{Double Helix Level Scheme of $^{170}$Yb. Upper left: $3D$
view. The remaining panels show the $2D$ projections: $x$--$y$ view
from above (lower left), $x$--$z$ view from the front (lower right),
and $y$--$z$ view from the side (upper right). In the legend, bands
are identified by Band number, signature, and parity, given in brackets.}
\label{170Yb_DHLS}
\end{figure*}

\begin{figure*}[h]
\includegraphics[scale=0.55]{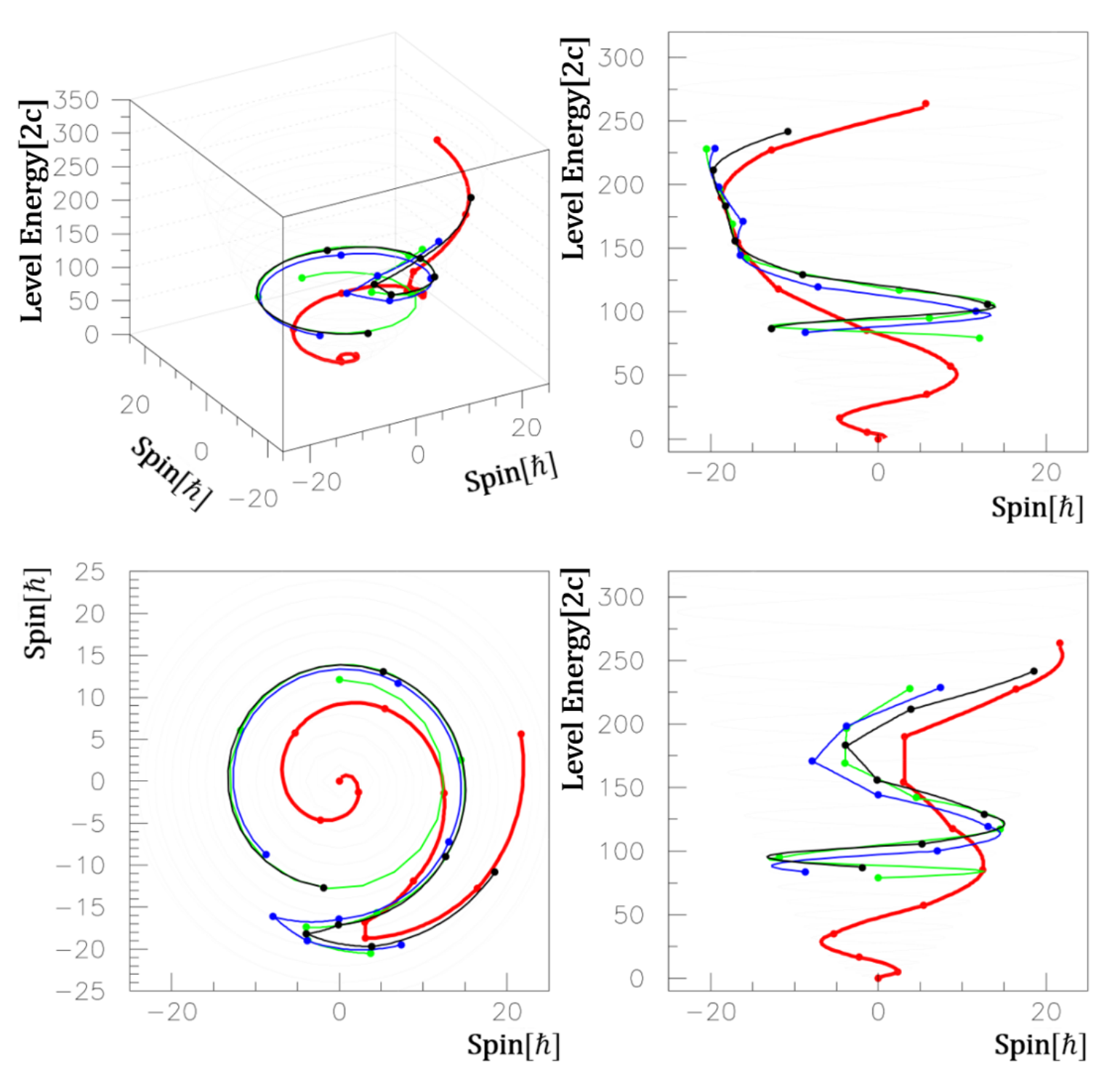}	
\centering
\caption {Same as Figure \ref{170Yb_DHLS}, for Bands 1, 6, 7, 8.}%
\label{170Yb_DHLS_group11}
\end{figure*}

\begin{figure*}[h]
\includegraphics[scale=0.55]{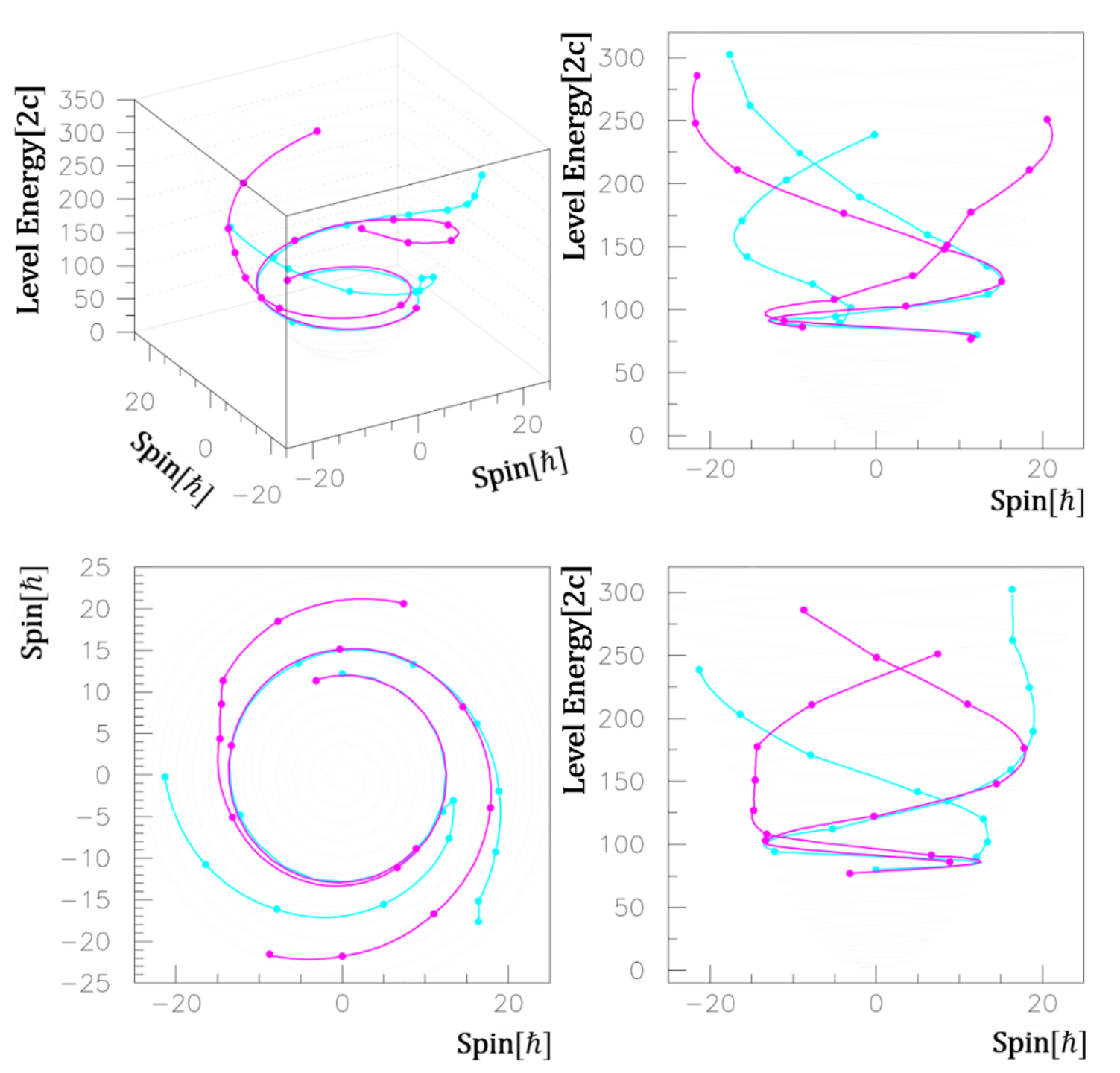}	
\centering
\caption {Same as Figure \ref{170Yb_DHLS}, for Bands 2 (both signatures), 9, 11.}%
\label{170Yb_DHLS_group12}
\end{figure*}

\begin{figure*}[h]
\includegraphics[scale=0.55]{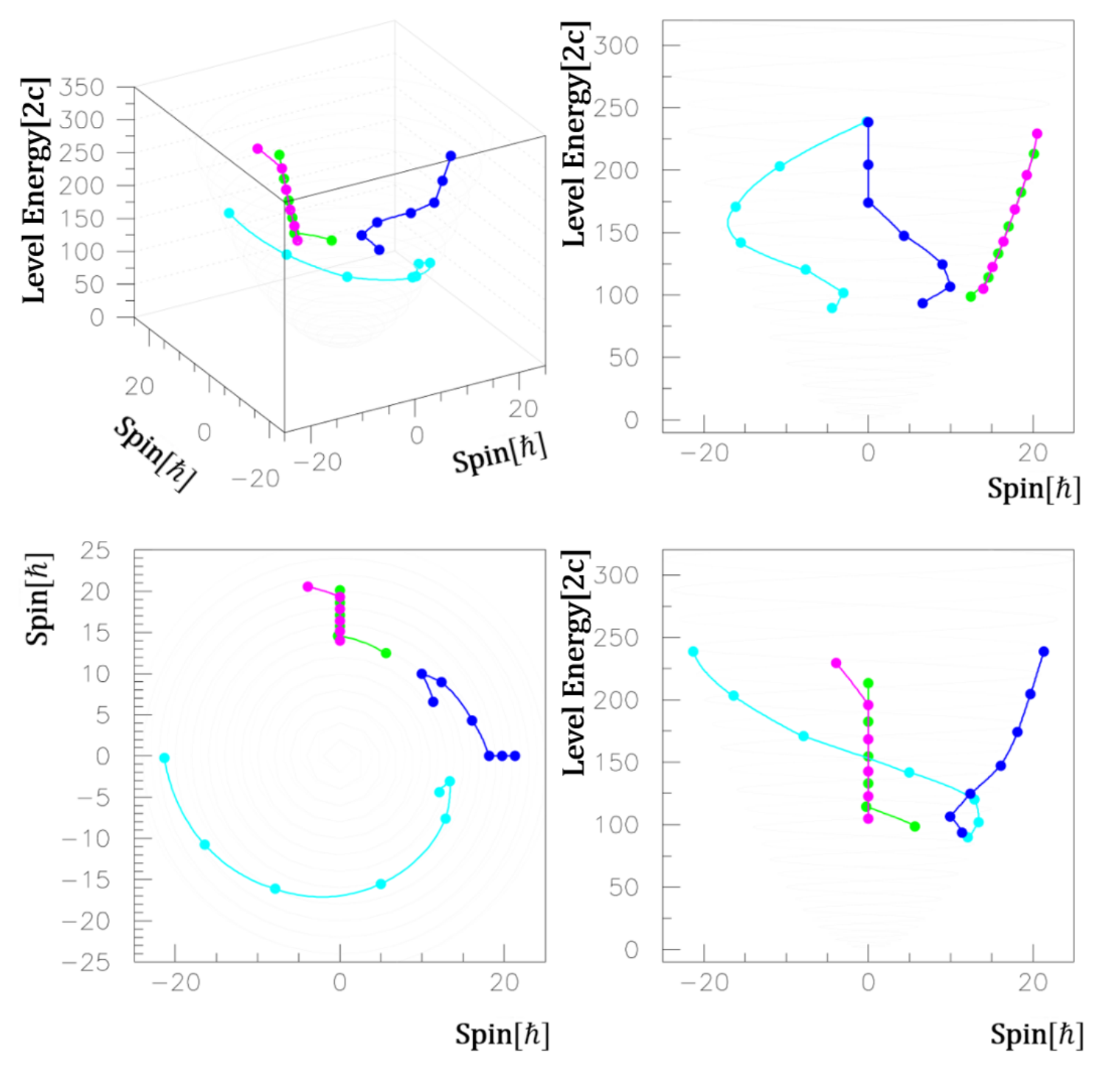}	
\centering
\caption {Same as Figure \ref{170Yb_DHLS}, for Bands 3 (both signatures), 10, and 11.}%
\label{170Yb_DHLS_group2}
\end{figure*}

Figures \ref{170Yb_DHLS_GAM_real} and \ref{170Yb_DHLS_GAM_ideal} show the corresponding
generalized angular-momentum DHLS representations. We can observe that for the experimental bands, 
Figure \ref{170Yb_DHLS_GAM_real} resembles the full experimental DHLS in Figure \ref{170Yb_DHLS}:
they have exactly the same angular momentum part, but differ by the energy part. Moreover,
there is no pairing gap acting on the generalized angular momentum. Indeed, there is no gap in 
Figure \ref{170Yb_DHLS_GAM_real}, when compared with Figure \ref{170Yb_DHLS}. Also, the 
``storage ring'' that collects all the lower excitations in the latter figure is no longer present in the 
former. For the ideal bands in Figure \ref{170Yb_DHLS_GAM_ideal} we see quite a
different picture because all the bands, but especially the backbending
bands, are smoothed out; the figure retains little of the structure of
its predecessors, Figures \ref{170Yb_DHLS} and
\ref{170Yb_DHLS_GAM_real}. Let us first check the orientations of
Bands 1 and 10 from Figure \ref{170Yb_DHLS_GAM_ideal}.
Thus, Band 1, which is referenced from $N$, with its fitted $k=5$ should point to $E$; also, Band 10
referenced from $S$ and with its fitted $k=3$, should also point toward $E$, which is the case for both.

Qualitatively, while the experimental generalized angular-momentum DHLS
preserves the whole complexity of the full experimental DHLS, the ideal
one is a completely smoothed version of it. It is quite illustrative of how much the contribution associated 
with the microscopic effects can change the overall appearance.
Figure \ref{170Yb_DHLS_GAM_ideal} closely resembles Figure \ref{Generalized (2I+k-1) bands on helix for even A}, 
with one notable difference: the former is tuned to the real experimental generalized angular-momentum DHLS 
in Figure \ref{170Yb_DHLS_GAM_real}, while the latter is generic (and much more extended to higher angular momenta).

Once we obtained both columns 7 and 8 and their corresponding DHLS representations in 
Figures \ref{170Yb_DHLS_GAM_real} and \ref{170Yb_DHLS_GAM_ideal}, we take the next step forward 
and subtract the values in column 8 from those in column 7, which gives column 9, $\Delta(k')$. This gives 
the empirical cumulative or integrated effects of the microscopic degrees of freedom in the DH representation.
A glance at column 9 shows that the bands with larger values (positive or negative) deviate more strongly
from their idealized patterns, while the bands dominated by values of 0 and 1 are closer to the ideal patterns.
This is also a measure of the microscopic effects, stronger for the first group and weaker for the second one.

In Figure \ref{170Yb_DHLS_GAM_diff} we present our most complete graphical representation
of the cumulative $k'$ contribution associated with microscopic effects, from the discrete 
points of column 9 connected by the $3D$ curve obtained from the difference
between the curves in Figures \ref{170Yb_DHLS_GAM_real} and \ref{170Yb_DHLS_GAM_ideal}. 
Next, Figure \ref{170Yb_DHLS_GAM_diff_magnified} is the same as Figure \ref{170Yb_DHLS_GAM_diff} 
magnified and with band 1 excluded for clarity. These figures contain the 
``extra curls'' associated specifically with the $k'$ contribution and therefore, with the microscopic degrees 
of freedom. When examined individually as illustrated in Figure \ref{Microspcopic_rotation}, the curves preserve 
the clockwise--counterclockwise changes in the direction of rotation, supporting the interpretation that the 
microscopic contribution may be at the origin of directional reversals.

We also note a clear difference between the yrast band and the group of excited bands in Figures \ref{170Yb_DHLS_GAM_diff}-\ref{170Yb_DHLS_GAM_diff_magnified}. The yrast band exhibits the most extended and complicated structure, whereas the paths of the excited bands appear more homogeneous and, to some extent, more similar to one another.
As already mentioned, Figure \ref{170Yb_DHLS_GAM_diff_magnified} illustrates the group of the excited bands
without the yrast band. The central point of coordinates $(0,0,0)$ collects all the cases
where the experimental and ideal points are identical. For all the other points, the correlations inherent to
the DH construction delimit a double conical space along both directions of the $z$ axis 
that contains all of the values. The double cone therefore contains
the complete geometrical representation of the cumulative microscopic effects described by $\Delta(k')$, 
while its boundary results from the intrinsic linear scale of the DH construction complementing the quadratic
one, as described in Section \ref{Building up the Double Helix}. Moreover, the distribution of the 
trajectories visible especially in the $x-y$ plane of Figure \ref{170Yb_DHLS_GAM_diff_magnified} seems
to indicate a global alignment along the $W$--$E$ or $SW$--$NE$ direction. 
The interpretation of this fact will be explored in a future study.

\begin{figure*}[h]
\includegraphics[scale=0.38]{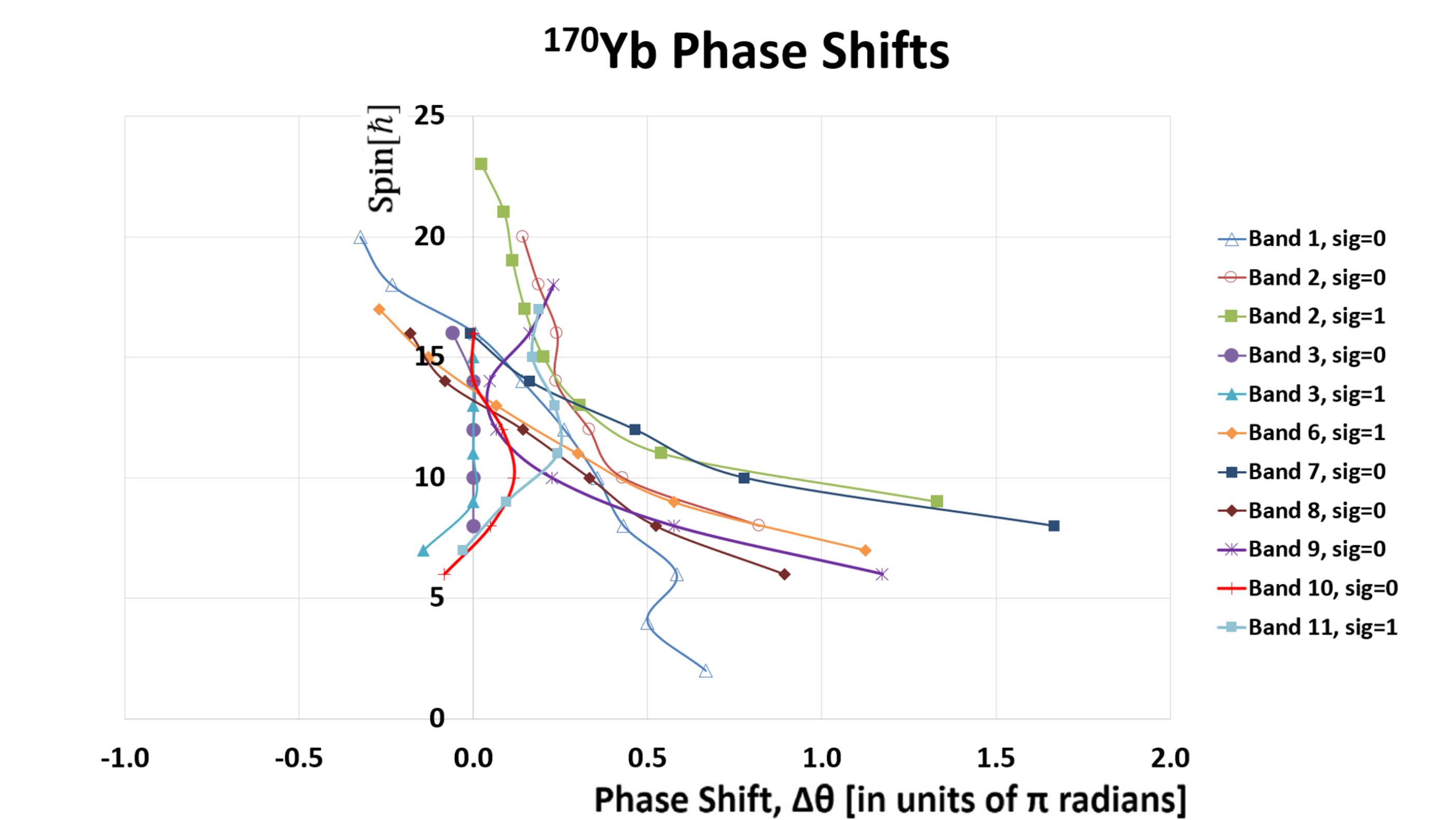}	
\centering
\caption{Phase shifts of the $\gamma$ transitions in $^{170}$Yb.}
\label{170Yb_phase_shifts_all}
\end{figure*}

\begin{figure*}[h]
\includegraphics[scale=0.38]{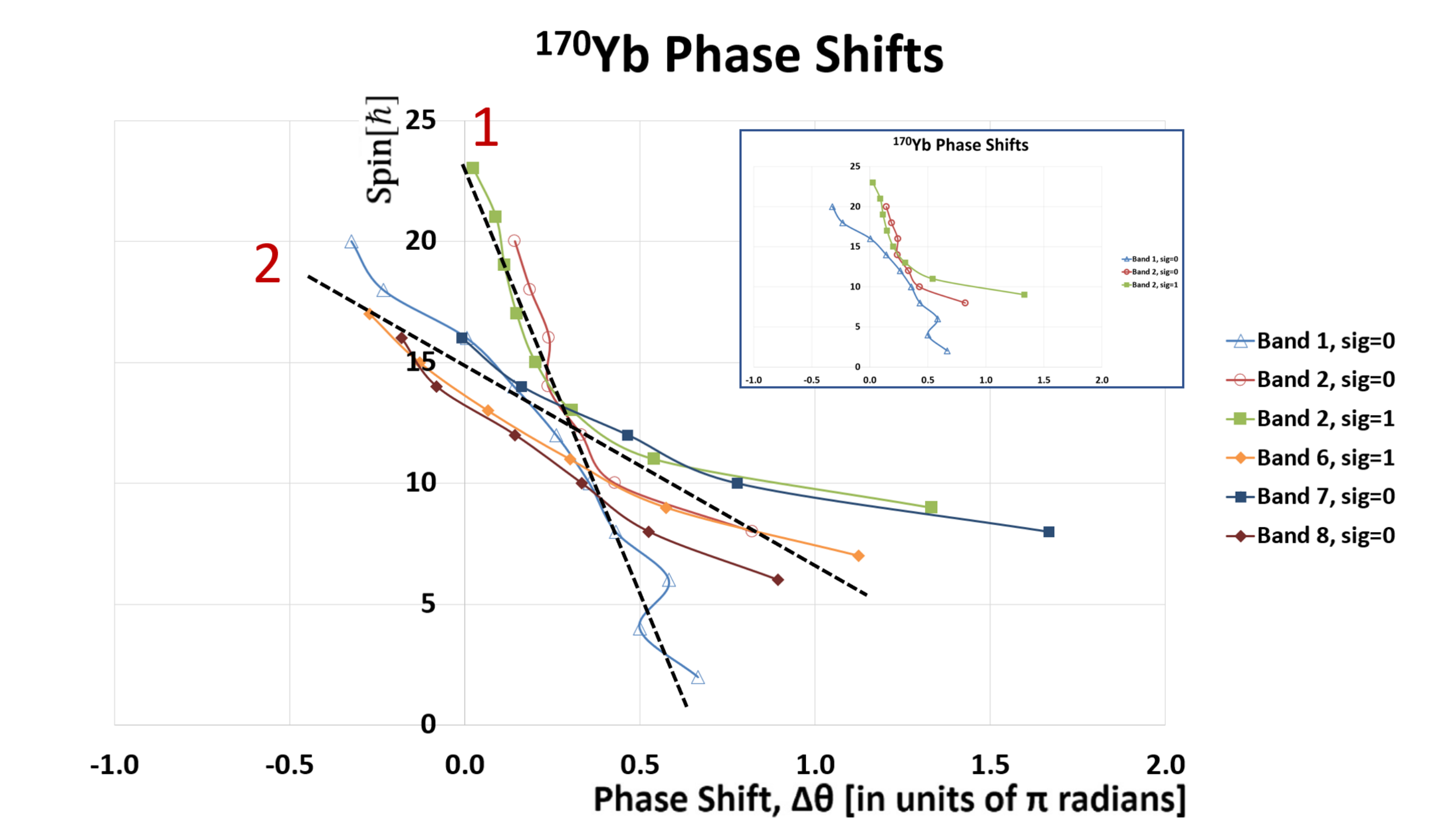}	
\centering
\caption{Phase shifts of the $\gamma$ transitions in $^{170}$Yb for
Bands 1, 2 (both signatures), 6, 7, 8, and 9. The dashed lines
indicate preferential directions, as described in the text.}
\label{170Yb_phase_shifts_group110}
\end{figure*}

\begin{figure*}[h]
\includegraphics[scale=0.38]{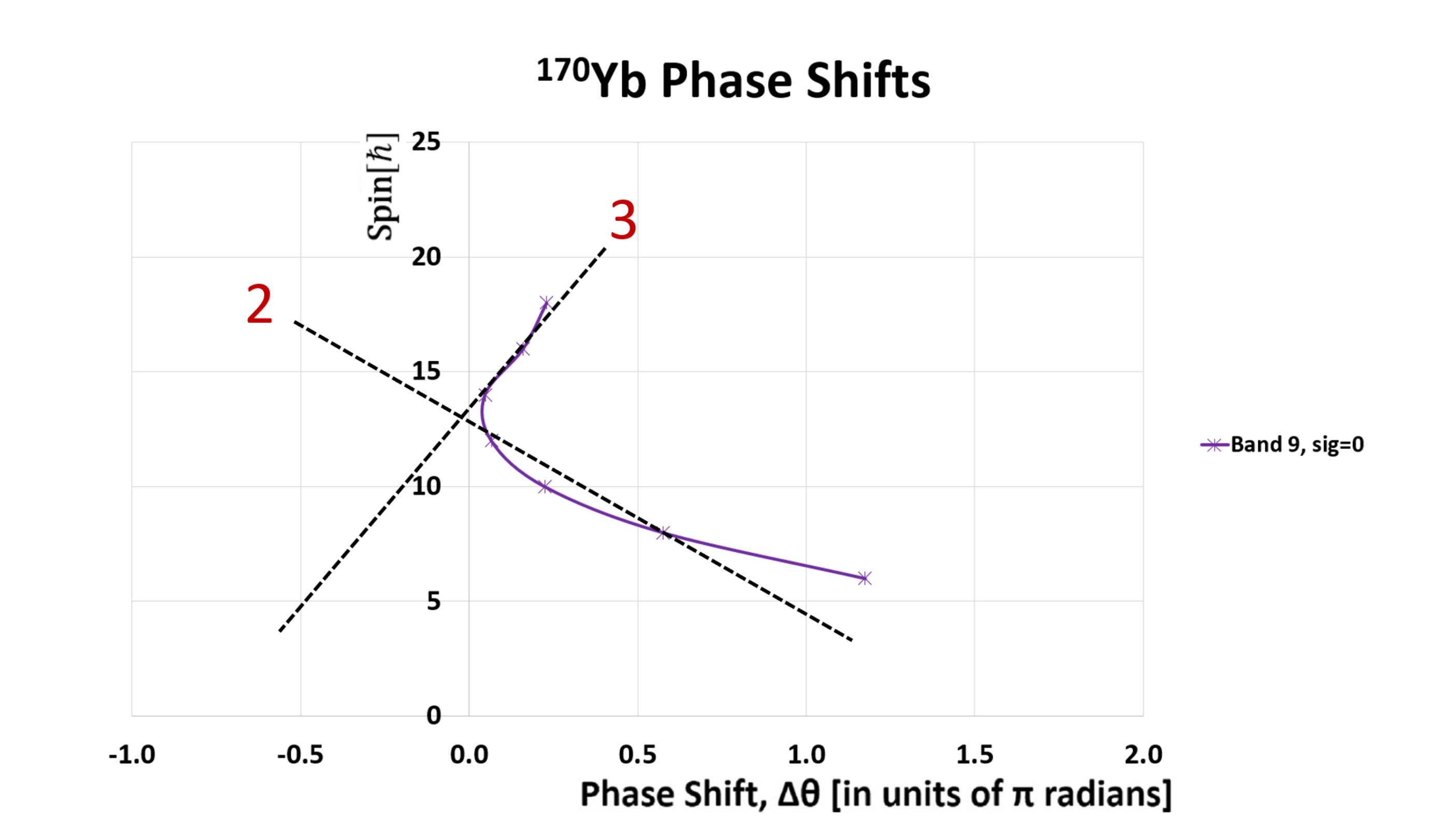}	
\centering
\caption{Phase shifts of the $\gamma$ transitions in $^{170}$Yb for
Band 9.}
\label{170Yb_phase_shifts_group30}
\end{figure*}

\begin{figure*}[h]
\includegraphics[scale=0.38]{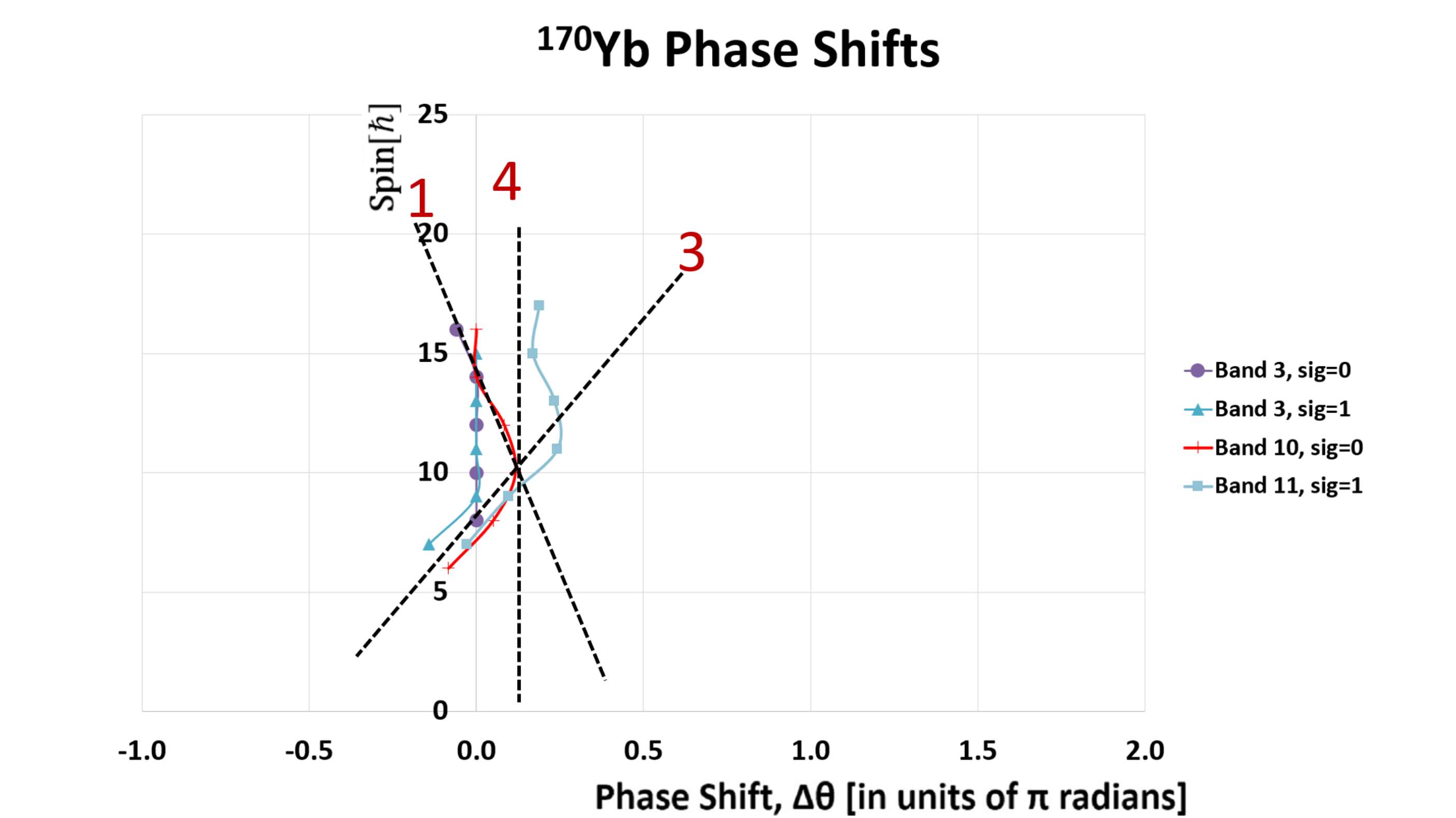}	
\centering
\caption {Phase shifts of the $\gamma$ transitions in $^{170}$Yb for Bands 3 (both signatures), 10, and 11.}
\label{170Yb_phase_shifts_group20}
\end{figure*}

\begin{figure*}[h]
\includegraphics[scale=0.38]{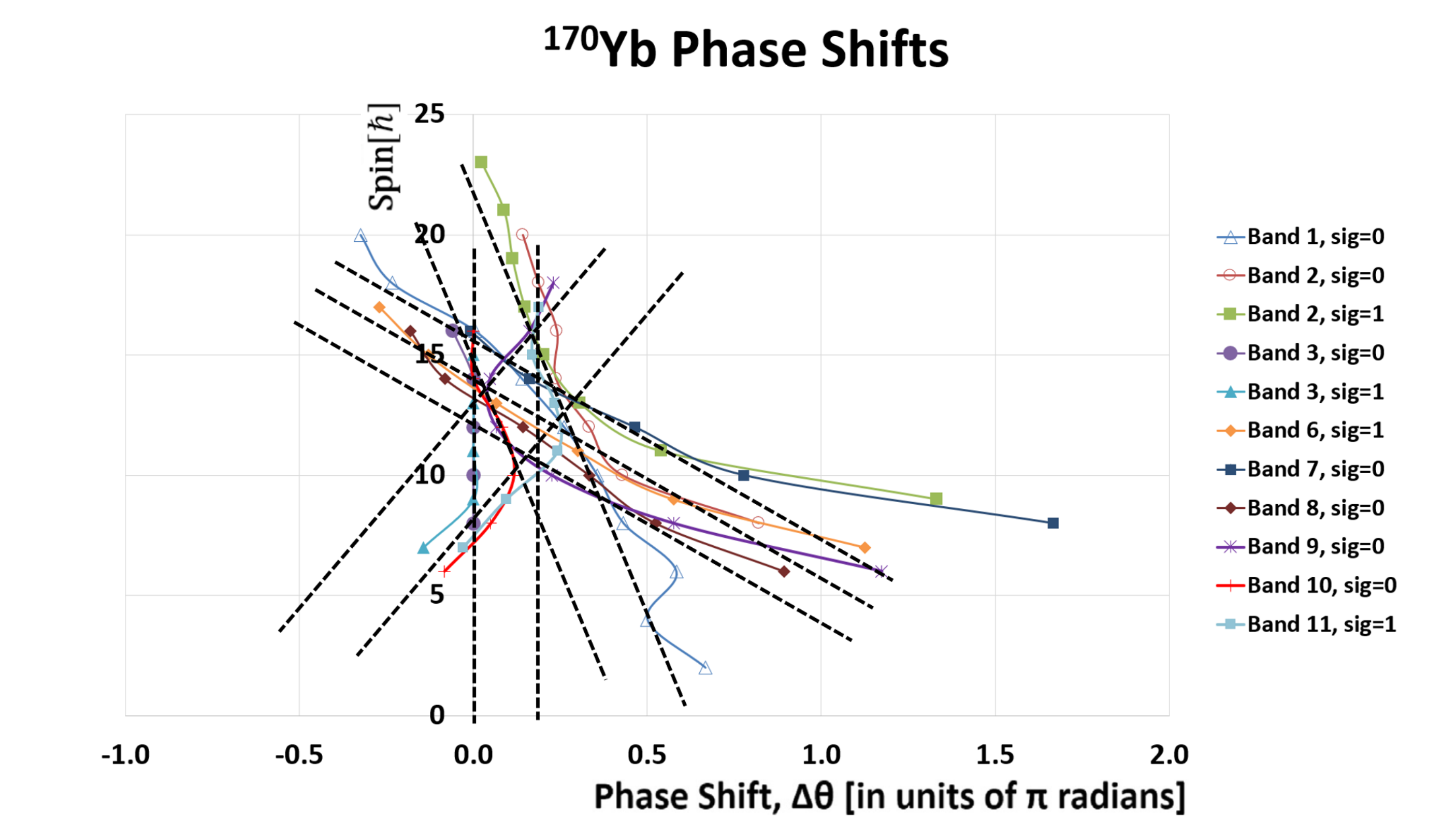}	
\centering
\caption{Same as Figure \ref{170Yb_phase_shifts_all} but collecting all grouping directions from
Figures \ref{170Yb_phase_shifts_group110}-\ref{170Yb_phase_shifts_group20}.}
\label{170Yb_phase_shifts_all_directions}
\end{figure*}

\begin{figure*}[h]
\includegraphics[scale=0.38]{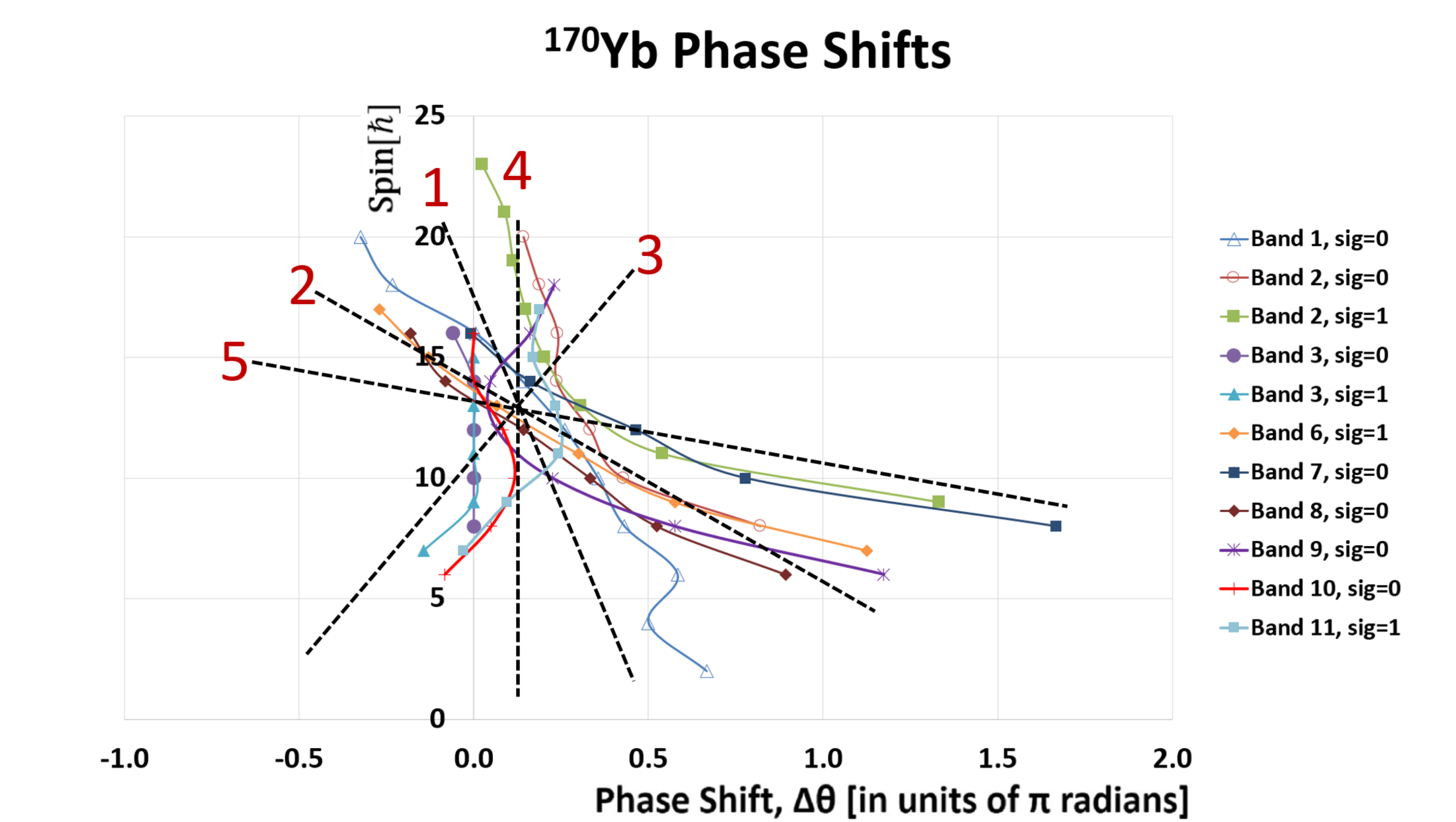}	
\centering
\caption{Same as Figure \ref{170Yb_phase_shifts_all_directions} but redrawing directions 1 to 4
in a simplified manner, and adding direction 5.}
\label{170Yb_phase_shifts_5_directions}
\end{figure*}

\begin{figure*}[h]
\includegraphics[scale=0.55]{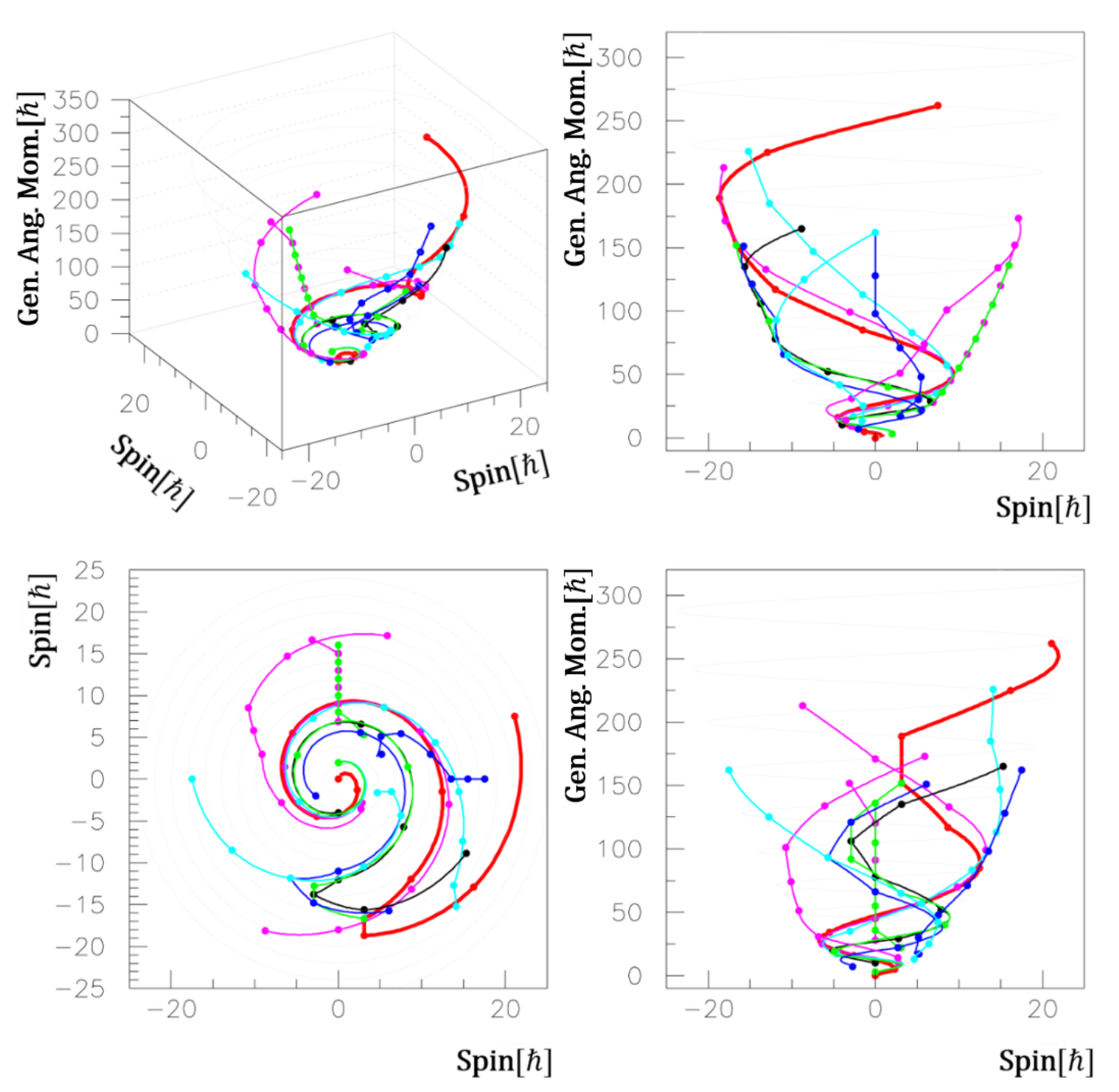}	
\centering
\caption{Double Helix Level Scheme of the generalized angular momentum
for the experimental bands of $^{170}$Yb (column 7 of
Tables~\ref{Table 1}--\ref{Table 11}).}
\label{170Yb_DHLS_GAM_real}
\end{figure*}

\begin{figure*}[h]
\includegraphics[scale=0.55]{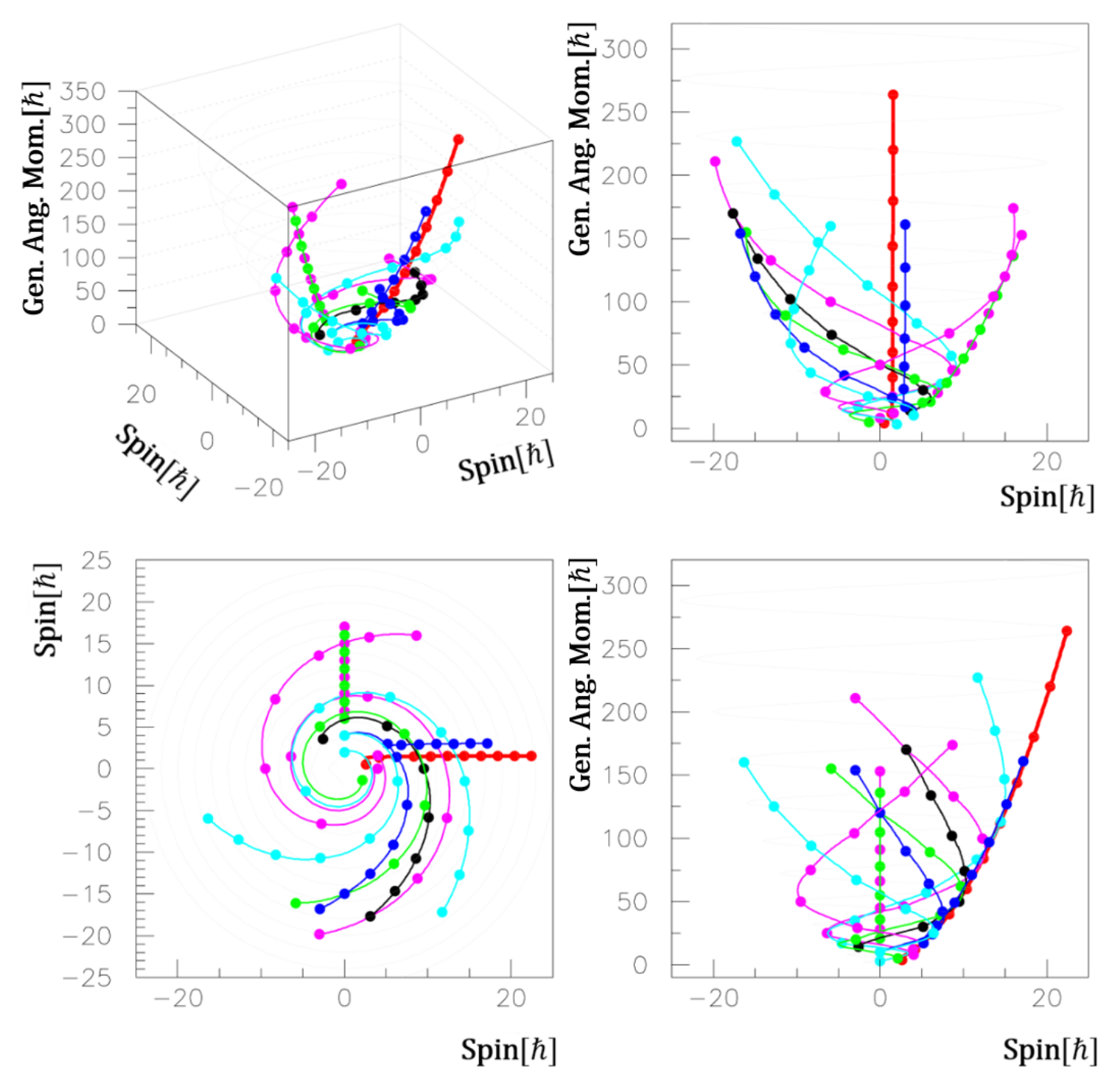}	
\centering
\caption{Double Helix Level Scheme of the generalized angular momentum for the ideal bands of $^{170}$Yb (column 8 of Tables~\ref{Table 1}--\ref{Table 11}).}

\label{170Yb_DHLS_GAM_ideal}
\end{figure*}

\begin{figure*}[h]
\includegraphics[scale=0.55]{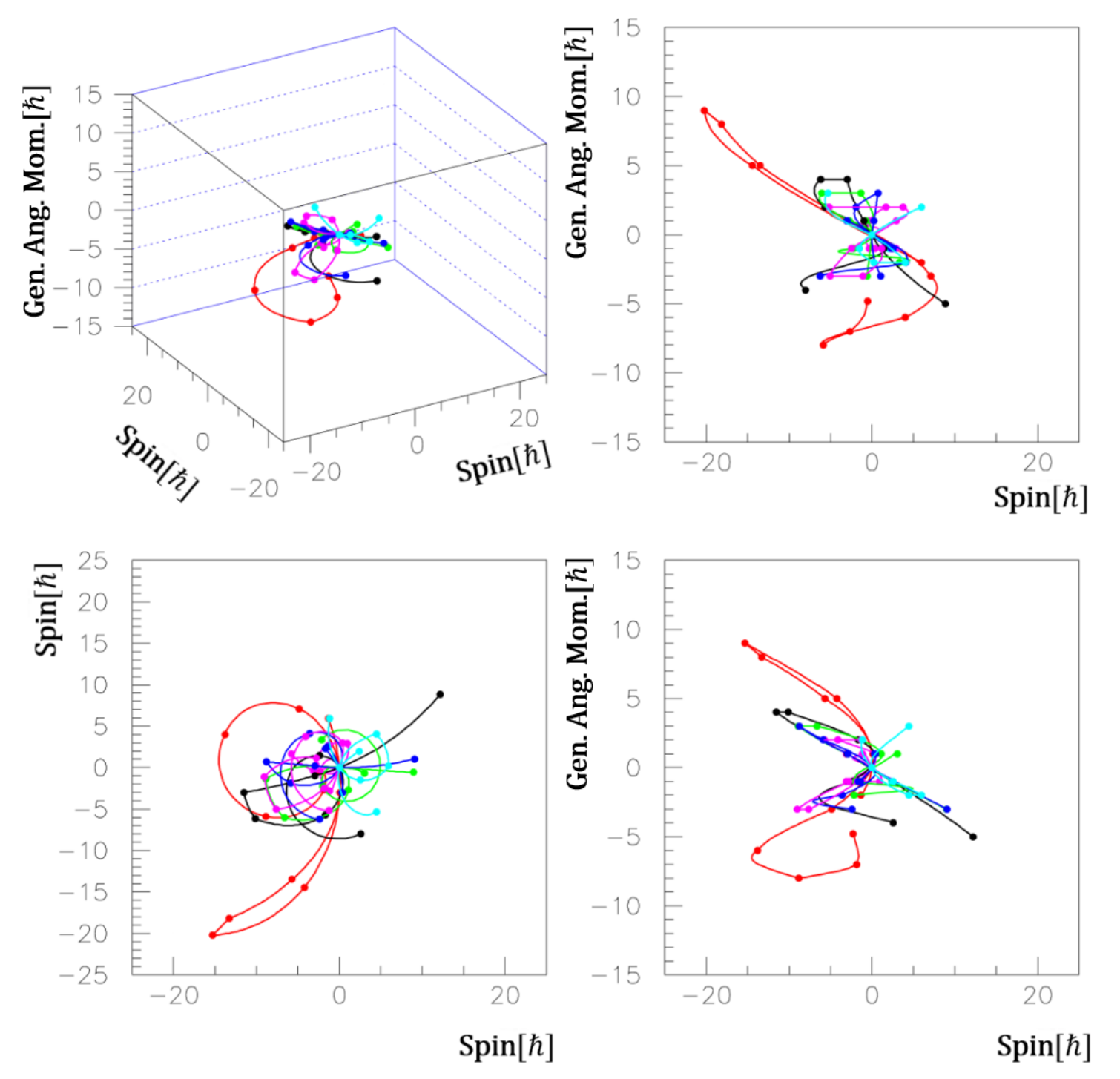}	
\centering
\caption{$\Delta(k')$ difference between the generalized angular
momenta of the experimental and ideal bands of $^{170}$Yb (column 9
of Tables~\ref{Table 1}--\ref{Table 11}, obtained as the difference
between columns 7 and 8). Within the Double Helix Level Scheme
description, $\Delta(k')$ represents the empirical cumulative
contribution associated with microscopic degrees of freedom.}

\label{170Yb_DHLS_GAM_diff}
\end{figure*}

\begin{figure*}[h]
\includegraphics[scale=0.55]{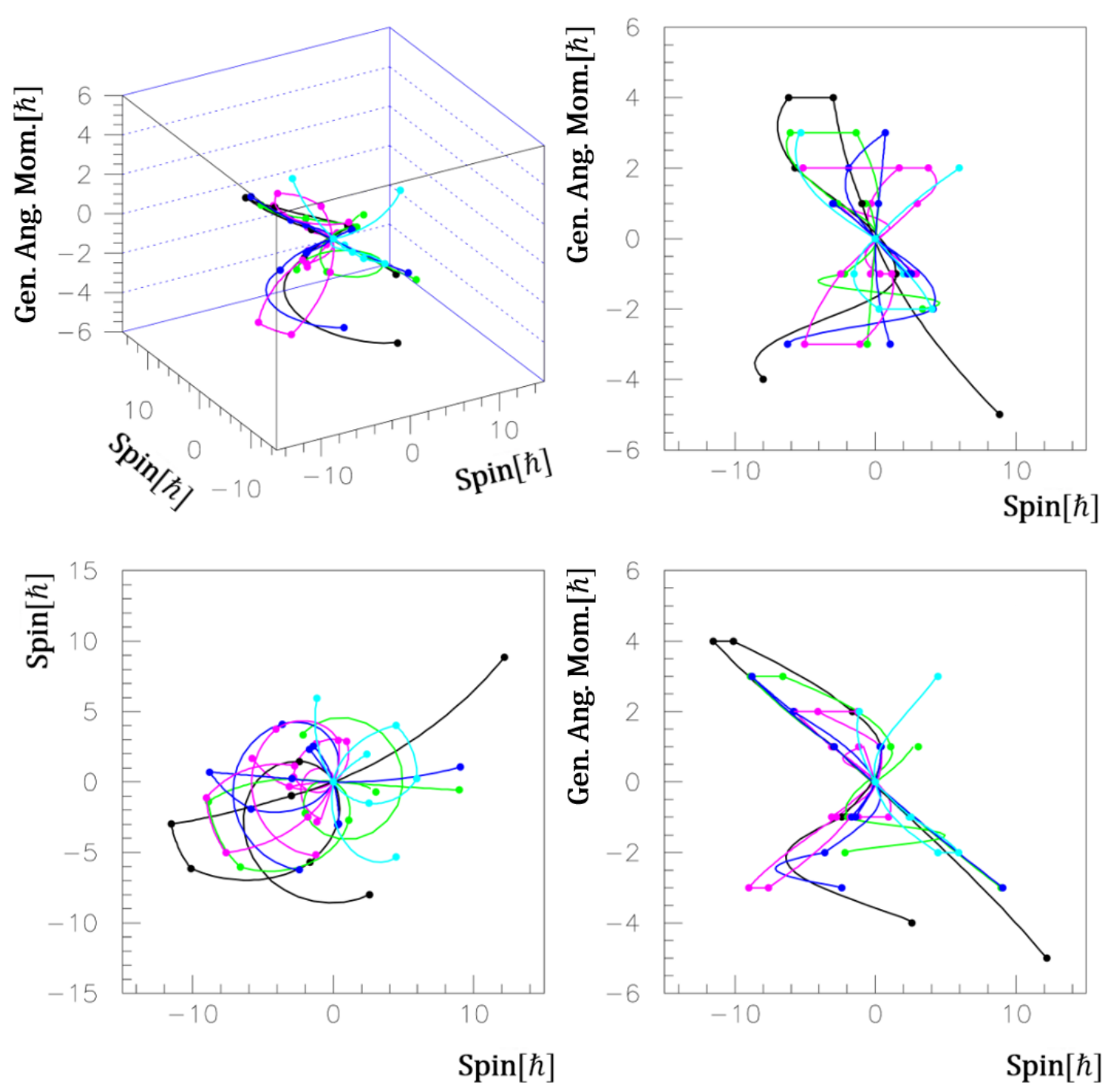}	
\centering
\caption{Same as Figure~\ref{170Yb_DHLS_GAM_diff}, but with the yrast
Band 1, $sig=0$, omitted to show the details of the excited bands more
clearly.}
\label{170Yb_DHLS_GAM_diff_magnified}
\end{figure*}

\begin{figure*}[h]
\includegraphics[scale=0.33]{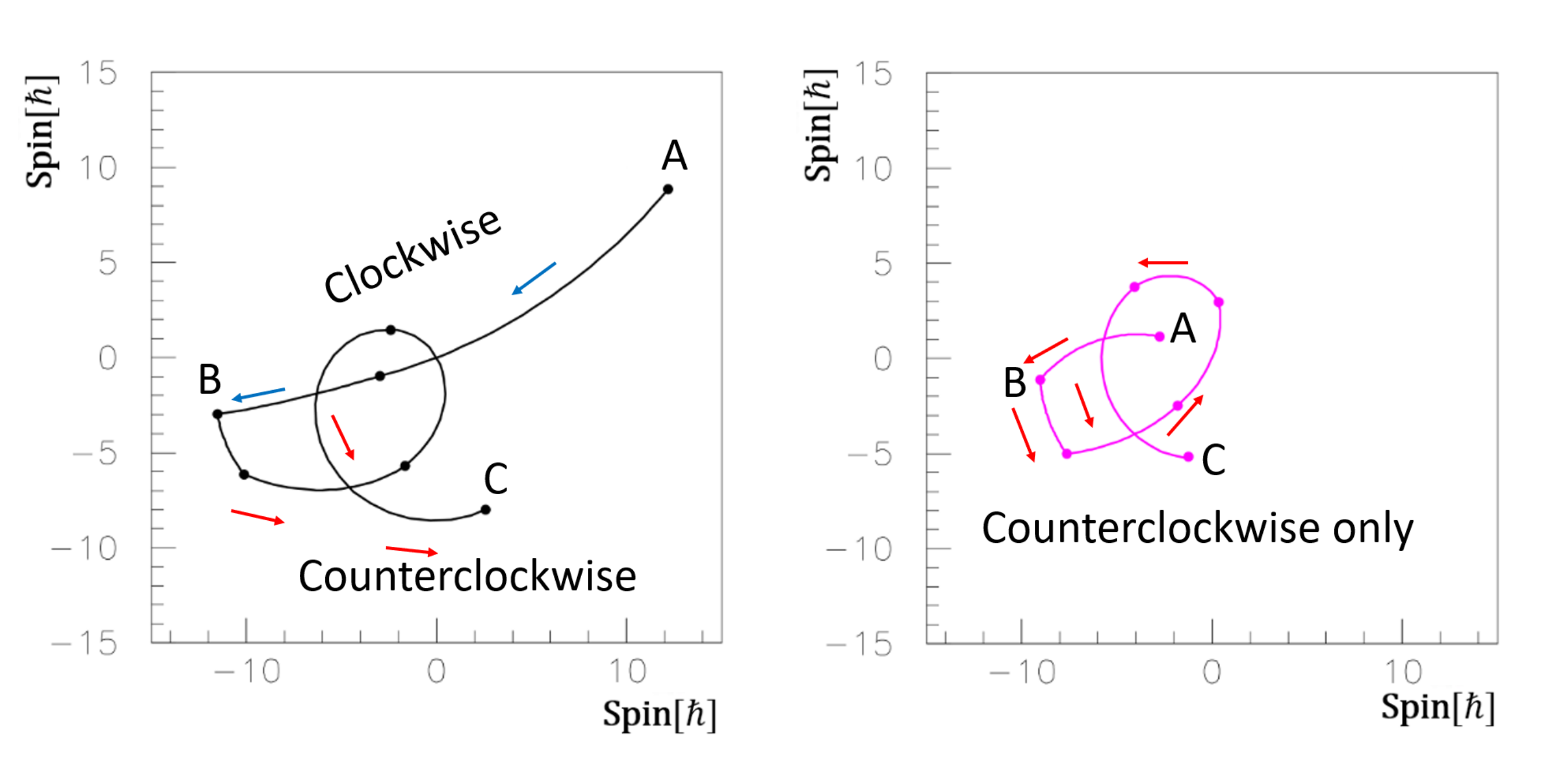}	
\centering
\caption{$\Delta(k')$ microscopic rotation for Band 6 (left) and
Band 9 (right). Higher excited states correspond to A and the lowest
states to C in both panels. Point B corresponds to the backbending of
Band 6 and the upbending of Band 9. For Band 6, the curvature from A
to B indicates clockwise rotation and that from B to C counterclockwise
rotation; for Band 9, the rotation is counterclockwise along the
entire path. The macroscopic Double Helix rotation is counterclockwise.}
\label{Microspcopic_rotation}
\end{figure*}

Finally, in Figure \ref{Microspcopic_rotation} we show, via the examples of the $\Delta(k')$ curves for Bands 6 and 9,
that within the DH representation the backbending is associated specifically with the microscopic contribution. The other bands behave similarly. Indeed, let us first 
observe these two bands on the DH. Band 6 starts clockwise at high excitations and shifts to counterclockwise 
at lower excitations through a sharp
backbending in Figure \ref{170Yb_DHLS} (also confirmed by crossing specifically the $\Delta \theta=0$ borderline in 
Figure \ref{170Yb_phase_shifts_all}). The backbending is also visible in its ``microscopic path'' in Figure \ref{Microspcopic_rotation}
by having an explicit clockwise rotation between points A and B, and counterclockwise between B and C, which correlates
perfectly with the trajectories shown in Figures \ref{170Yb_DHLS} and \ref{170Yb_phase_shifts_all}. On the other hand, Band 9 has no backbending in Figures \ref{170Yb_DHLS} and \ref{170Yb_phase_shifts_all}, and it maintains a counterclockwise rotation
over its entire microscopic path in Figure \ref{Microspcopic_rotation}. Overall, there is full agreement between the 
microscopic paths in Figure \ref{Microspcopic_rotation} and 
the clockwise versus counterclockwise paths in Figures \ref{170Yb_DHLS} and \ref{170Yb_phase_shifts_all}. 
This supports the interpretation that the backbending phenomenon is equivalent to a directional reversal 
associated specifically with the microscopic component of the nuclear rotation.

\section{Discussion}

\subsection{The Double Helix as a mesoscopic structure}

Our analysis suggests that the DH representation is not simply a different visualization of rotational
bands, but the identification of an intermediate level of structure
between the macroscopic collective rotor and the microscopic intrinsic
dynamics. The experimentally observed Repeatability provides the empirical
core for this construction. Within the generalized parametrization,
the $2I$, $k$, and $k'$ contributions provide, respectively, macroscopic,
mesoscopic, and microscopically sensitive components of the rotational
structure. The resulting DH is an experimentally
constrained mesoscopic geometrical framework rather than a microscopic
description of the nuclear motion.

The $^{170}$Yb case adds an important element to this general picture. The
individual rotational bands do not simply depart completely randomly from their
average DH trajectories. Their deviations are correlated in phase and direction 
of rotation as shown by the DHLS cartography, the phase-shift
analysis, and finally the residual $\Delta(k')$ trajectories. Particularly
significant is the change of direction of the microscopic contribution
associated with backbending. In the DH representation, the conventional
backbend can therefore be viewed geometrically as a transition between
differently directed regimes of the intrinsic contribution to the collective
trajectory. This observation does not replace the established microscopic
interpretations of backbending in terms of quasiparticle alignments and band
crossings, but provides a complementary mesoscopic geometrical manifestation
of the same underlying reorganization.

\subsection{Cyclotron analogy and a possible internally coupled system}

\begin{figure*}[h]
\includegraphics[scale=0.5]{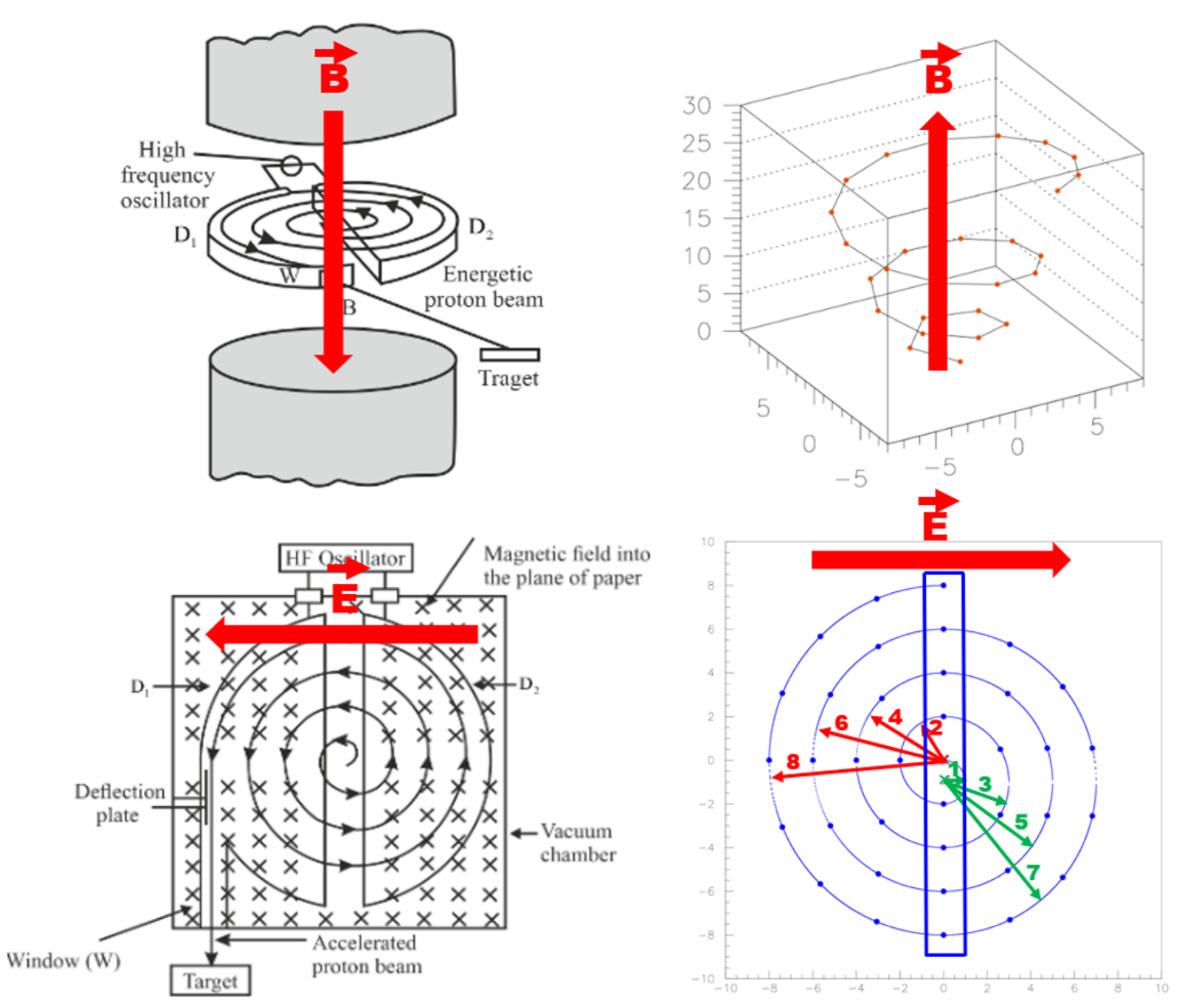}	
\centering
\caption{Schematic geometrical analogy between the accelerating motion
in a cyclotron and the ``decelerating'' rotational motion represented
by the Double Helix. In the cyclotron, the externally applied magnetic
and electric fields provide the guiding and accelerating actions,
respectively. In the DH representation, the corresponding axial and
transverse directions are indicated schematically. The possibility
that the two complementary helices may constitute a self-organized
coupled system playing mutually analogous roles is suggested only as a
qualitative physical analogy; no specific electromagnetic or
microscopic mechanism is implied.}
\label{cyclotron analogy}
\end{figure*}

The first analogy concerns primarily the average mesoscopic DH
organization described by the $2I+k$ contribution. The four N--S/E--W
directions generated by the $k$ organization also
suggest an interesting analogy with the geometry of a
``decelerating'' cyclotron, as can already be seen in Figure
\ref{Generalized (2I+k-1) bands on helix for even A}, especially in the
$x-y$ view from above. This is illustrated schematically in
Figure~\ref{cyclotron analogy}. In a conventional cyclotron, the magnetic
field is directed along the axis of the orbital motion, while the
accelerating electric field acts in the transverse plane. The DH geometry
exhibits a formally similar axial--transverse organization, although here
the rotational motion evolves toward lower energies through the emission
of electromagnetic $\gamma$ radiation. The analogy should not be
understood as implying that the nucleus constitutes a literal cyclotron.

There is a major difficulty in this analogy, namely that in the cyclotron an explicit \emph{external} action produces the effect, whereas no corresponding external action exists in the DH. However, a more intriguing possibility is that the two complementary helices represent mutually coupled components of a system, in which the collective motion associated with each helix influences the organization of the other. The two helices might thus play complementary roles analogous, at a geometrical level, to the guiding and accelerating actions represented in the cyclotron analogy. While in the cyclotron external fields act on the circulating charge, in the rotating nucleus the collective motions represented by the two helices could interact \emph{internally}, providing a possible counterpart to the external action. This strengthens the relevance of the cyclotron analogy and provides a natural connection to the following analogy.

The analogy is also suggestive from an energetic perspective: whereas acceleration in the cyclotron is supported by the absorption of electromagnetic energy, transitions toward lower-energy states represented on the DH are accompanied by the emission of electromagnetic $\gamma$ radiation. Whether such a mutually coupled structure can emerge from self-consistent nuclear currents and interactions remains an open theoretical question; no specific microscopic mechanism is implied by the present analogy. Interestingly, the DH representation itself gives rise to this question.

\subsection{Rikitake analogy and backbending}

\begin{figure*}[h]
\includegraphics[scale=0.4]{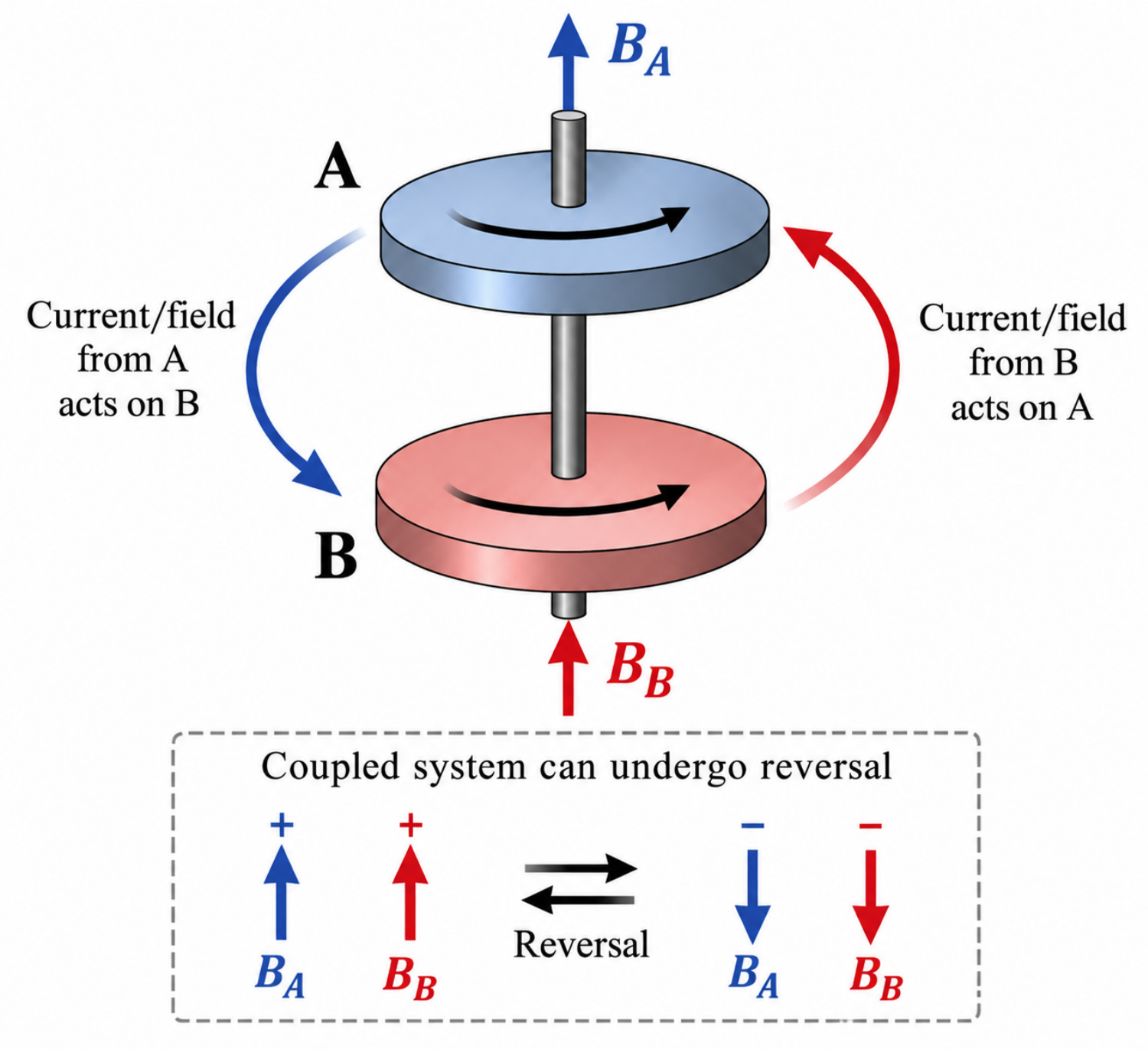}	
\centering
\caption{Schematic illustration of the Rikitake coupled-dynamo principle. Two rotating dynamo subsystems are reciprocally coupled, with the current generated by each acting on the other subsystem. The coupled dynamics can produce reversals of current and magnetic-field polarity. The schematic is included only to illustrate the structural analogy discussed in the text; no common physical mechanism with the Double Helix is implied.}
\label{Rikitake_coupled_dynamo_schematic_simplified}
\end{figure*}

The possibility that the two complementary helices represent a system of 
mutually coupled components opens the way to another interesting analogy.
At the next level of the DH description, the $k'$ contribution introduces
the microscopically sensitive deviations from this average organization,
including the directional changes associated above with backbending.
The potentially more suggestive analogy is provided by the Rikitake
two-disk dynamo system \cite{Rikitake1958}. The model consists of two
rotating disk dynamos coupled to one another, as shown schematically in 
Figure \ref{Rikitake_coupled_dynamo_schematic_simplified}. An essential property of
the coupled system is that reversals of electric current and magnetic-field
polarity can occur, in contrast with the corresponding single-disk dynamo
\cite{Rikitake1958}. In subsequent descriptions of coupled disk dynamos,
the reciprocal character of the coupling has been expressed particularly
clearly: the current generated by each dynamo feeds the coil associated
with the other \cite{BullardGubbins1971}. The collective behavior of the
system is therefore generated not by either rotating component separately,
but by their mutual coupling.

The resemblance to the DH should again be regarded as structural rather
than as evidence for a common physical mechanism. Nevertheless, it is
intriguing in the present context. The DH consists of two complementary
helices, while the analysis of the real rotational bands reveals changes
in the direction of their microscopically sensitive contribution. In
particular, the ordinary backbending behavior is associated with a change
from clockwise to counterclockwise evolution of this contribution. Thus,
both the Rikitake system and the DH representation contain two
complementary rotating structures together with a reversal emerging in
the evolution of the system. In Rikitake's model the reversal concerns
electric current and magnetic-field polarity, whereas in the DH it concerns
the geometrical direction associated with the intrinsic contribution to
the rotational trajectory. The two reversals are therefore physically
different, but their geometrical and dynamical correspondence is noteworthy.

This analogy suggests a heuristic interpretation of the DH backbending
phenomenon. If the two helices represent components of an internally
coupled mesoscopic structure, a change in their mutual dynamical regime
could appear geometrically as the observed reversal of the intrinsic
direction and experimentally as backbending. Such a picture would not
replace the microscopic description in terms of quasiparticle alignment
or configuration crossing. Rather, it would address whether these microscopic
processes could produce, at the mesoscopic level, a transition between
two differently directed collective regimes of an internally coupled
system. The Rikitake analogy is interesting precisely because reversal
arises there as a property of the coupled dynamics rather than of either
rotating component considered independently.

At present this possibility remains entirely hypothetical. No equations
of motion coupling the two helices have been derived, and no electromagnetic,
nuclear-current, or other microscopic interaction between them is proposed
here. The analogy instead points to a concrete theoretical question raised
by the empirical geometry: can the two complementary helices be derived as
mutually coupled components of a self-consistent nuclear rotational system,
and, if so, can a change in their coupled regime generate the directional
reversal associated here with backbending? Such a development would provide
a possible dynamical bridge between the experimentally determined
mesoscopic DH organization and its microscopic nuclear origin.

\section{Conclusions}

Following our first study of the odd-$A$ nucleus $^{171}$Yb, we have
successfully applied the Double Helix methodology to the even-even
nucleus $^{170}$Yb, thereby extending its demonstrated domain to both
even- and odd-mass nuclei. Our work
illustrates how a simple change in observational perspective---from the
conventional representation of the data to the recognition of a
previously unnoticed experimental regularity, the \emph{Repeatability}---
can lead to a substantially different picture of nuclear rotation.

Starting from this observation, the present work develops a broader
perspective. Nuclear rotation has traditionally been viewed through two
complementary descriptions. The microscopic picture resolves the
intrinsic nucleonic degrees of freedom, while the macroscopic picture
describes the collective rotation of the deformed nuclear body. Between
these two limits, the experimental data reveal an intermediate level of
organization.

We refer to this intermediate description as the \emph{Mesoscopic
Paradigm} of nuclear rotation. The experimental $2c$ Repeatability
identifies a finer regularity than that normally exposed by the
ideal-rotor description. Its organization through the integer $k$
produces an ensemble of average rotational states, whose geometrical
locus is the Double Helix.

The Mesoscopic Paradigm introduces a new \emph{structuring principle}
in between the microscopic $k'$ and macroscopic $2I$ descriptions, expressed
by the resulting macro--meso--micro hierarchy
\[
        2I \quad\longleftrightarrow\quad k
        \quad\longleftrightarrow\quad k'.
\]
The new $k$ index represents the mesoscopic organizing principle underlying
the construction of the Double Helix itself. The extended paradigm 
incorporates the traditional macroscopic and microscopic descriptions
while introducing the new mesoscopic layer bridging the two. This explains
the internally consistent character of the generalization: the traditional
partition is preserved, but becomes embedded in the extended 
picture. This does not imply that the conventional physics behind
the two traditional descriptions must remain unchanged in the new
perspective.

Indeed, if the Double Helix represents a missing piece of the nuclear
rotation ``puzzle'', it can promote a deeper reconsideration of this
traditional physics. Central to this perspective is the
\emph{metatrajectory} introduced by the DH, which structures the
\emph{average} nuclear rotational motion: the complete set of average
rotational states available to the rotating nuclear matter. Within the semiclassical
interpretation developed here, \emph{the average motion of the bulk nuclear
matter follows the Double Helix metatrajectory}. 
The DH can therefore provide a geometrical framework for the
macroscopic picture of the rotating liquid drop,
while fully preserving the known nuclear quantum numbers. 
The macroscopic and microscopic domains are no longer merely
juxtaposed in describing nuclear rotation. They meet at the intermediate
mesoscopic scale of the Double Helix, where a new geometrical structure
acts as their organizing principle.

In this context, the independent emergence of a
double-helix geometry in the analysis of nuclear
masses~\cite{Richardson2026} is particularly remarkable.
While the physical relationship between these two
manifestations remains to be investigated, their
occurrence in distinct domains of nuclear structure
physics suggests that the relevance of double-helix
geometries may extend beyond the specific properties
of nuclear rotational spectra investigated here.

The emergent mesoscopic structure explored in this work has yet to be incorporated into a well-defined microscopic model. This is not surprising, since the effects central to it have not previously been explored. Nuclear models have historically been preceded by the accumulation and recognition of decisive experimental facts, such as the discovery of magic numbers preceding the development of the nuclear shell model. DH modeling is no exception.

The immediate future of the Mesoscopic DH Paradigm therefore rests on a broad ``cartography'' of nuclear rotation. To ascertain its full potential, characteristic experimental landmarks must be identified and systematically examined across a sufficiently diverse set of nuclei. The present work develops this cartography within $^{170}$Yb to a significant extent, through the DHLS trajectories, their phase evolution, and the generalized angular-momentum representation.

Such a cartography can provide the empirical foundation from which a microscopic description specific to the Mesoscopic DH Paradigm may emerge. It can also provide new constraints and directions for existing microscopic descriptions of nuclear rotation.

Within this broader perspective, the nucleonic degrees of freedom at the microscopic scale are governed by intrinsically quantum-mechanical many-body dynamics. When these microscopic motions are considered
collectively, however, their detailed individual behavior becomes organized into 
experimentally observable rotational structures, which may admit a more 
classical geometrical representation as the present work shows.

Importantly, this collective organization does
not erase the distinction between the different scales of the rotational
motion: they remain separately identifiable in the generalized
parametrization through the overall macroscopic rotation $2I$, the
equidistant mesoscopic Double Helix organization $k$, and the more
irregular $k'$ contribution associated with the averaged effects of the
microscopic dynamics. The Double Helix thus makes visible, at the
mesoscopic scale, an organized collective motion that is not directly
accessible at the level of the individual quantum-mechanical motions.

The potential contribution of the Double Helix approach is therefore transformative. It follows directly from the experimentally observed Repeatability and from the implicit organization. These are \emph{prior} to more elaborate modeling. In this sense, the DH construction precedes theoretical developments: it first establishes an experimentally constrained organizing framework within which more detailed mesoscopic and microscopic descriptions can subsequently be sought.

\emph{The Double Helix reveals a previously unrecognized level of
organization of rotating nuclear matter, providing a new geometrical
paradigm between microscopic nuclear dynamics and the macroscopic
collective rotor, in which the collective motion of bulk nuclear matter
follows the experimentally determined Double Helix Mesoscopic Metatrajectory.
The Double Helix then becomes more than a new
representation of rotational data: it gives physical reality to the geometrical organizing
principle linking the macroscopic collective motion to its microscopic
origin.}

\section*{CRediT authorship contribution statement}

N. Nica: Conceptualization, Methodology, Formal analysis,
Investigation, Resources, Software, Validation, Visualization,
Writing -- original draft, Writing -- review \& editing,
Project administration.

E.M. Nica: Conceptualization, Methodology,
Investigation, Formal analysis,
Writing -- review \& editing.

\section*{Declaration of competing interest}

The authors declare that they have no known competing
financial interests or personal relationships that could
have appeared to influence the work reported in this paper.

\section*{Data availability}

Experimental data are available in the cited literature. The results of the analysis are presented in the tables and figures of this article.

\section*{Acknowledgments}

One of the authors (NN) is grateful to Aldo Bonasera for
drawing his attention to the possible analogy between
the Double Helix representation and the Rikitake
coupled-dynamo system.

The work was supported by the U.S. Department of Energy,
Office of Science, Office of Nuclear Physics,
under Award No. DE-FG02-93ER40773.

\section*{Declaration of generative AI and AI-assisted
technologies in the manuscript preparation process}

During the preparation of this work, ChatGPT (OpenAI)
was used to assist with manuscript organization,
literature exploration, discussion of physical analogies,
and improvements in clarity and readability.
The authors critically reviewed and edited the
AI-assisted material as needed and take full
responsibility for the scientific content and
conclusions of the publication.

\clearpage


\clearpage

\clearpage

\clearpage

\clearpage

\clearpage

\clearpage

\clearpage

\clearpage

\clearpage

\clearpage

\clearpage

\clearpage

\clearpage

\begin{table*}[ht]
\caption{$^{170}$Yb data for the Band 1 $sig=0$ (ground state band)             } 
\centering
\setlength{\tabcolsep}{4pt}
\begin{tabular}{ccccccccc} 
\hline
\hline
 I &$E_\gamma$&$E_\gamma/2c$& $(2I+k+k'-1)$ & $\Im_{band}^{(2)}$ & $\sum_{}^{} (E_\gamma(I)/2c)$ & $\sum_{}^{} (2I+k+k'-1)$ 
& $\sum_{}^{} (2I+k-1)$	&	$\Delta(k')$ \\[1pt]
\hline
$(\hbar)$	& $(keV)$ & & & ($\hbar^2/MeV) $  &   &   &  &\\  
  \textbf{0$^+$} 	&	   	&	 	&	 	&	 	&	\textbf{0.0}	  &	\textbf{0}	&	\textbf{4}	&	\textbf{-4}	 	 \\[3pt] 
 2$^+$ 	&	84.4	&	5.02	&	5	&	59.2	&	5.0  	&5	 	&12&   -7    \\[3pt]
 4$^+$	&	193.2	&	11.49	&	11	&	56.9	&	16.5    &	16	 	&24	&	-8	\\[3pt]
 6$^+$	&	295.7	&	17.58	&	18	&	60.9	&	34.1    &	34	 	&40	&	-6	\\[3pt]
 8$^+$	&	389.9	&	23.18	&	23	&	59.0	&	57.3    &	57	 	&60	&	-3	\\[3pt]
10$^+$	&	474.2	&	28.19	&	28	&	59.0	&	85.5    &	85	 	&84	&	1	\\[3pt]
12$^+$	&	545.7	&	32.44	&	32	&	58.6	&	117.9   &117    	&112&	5	\\[3pt]
14$^+$	&	597.0	&	35.49	&	35	&	58.6	&	153.4   &152    	&144&	8	\\[3pt]
16$^+$	&	614.8	&	36.55	&	37	&	60.2	&	189.9   &189    	&180&	9	\\[3pt]
18$^+$	&	611.7	&	36.37	&	36	&	58.9	&	226.3   &225    	&220&	5	\\[3pt]
20$^+$	&	629.7	&	37.44	&	37	&	58.8	&	263.8   &262    	&264&	-2	\\[3pt]
\hline
\hline
\end{tabular}
\label{Table 1}
\end{table*}

\begin{table*}[ht]
\caption{$^{170}$Yb data for the Band 2 $sig=0$            } 
\centering
\setlength{\tabcolsep}{4pt}
\begin{tabular}{ccccccccc} 
\hline
\hline
 I &$E_\gamma$&$E_\gamma/2c$& $(2I+k+k'-1)$ & $\Im_{band}^{(2)}$ & $\sum_{}^{} (E_\gamma(I)/2c)$ & $\sum_{}^{} (2I+k+k'-1)$ 
& $\sum_{}^{} (2I+k-1)$	&	$\Delta(k')$ \\[1pt]
$(\hbar)$	& $(keV)$ & & & ($\hbar^2/MeV) $  &   &   &  &\\  
 \hline
  \textbf{4$^-$} 	&	   	&	 	&	 	&	 	&	\textbf{74.8}	  &	\textbf{-2}	&	\textbf{-5}	& 	\textbf{3} \\[3pt] 
 6$^-$ 	&	191.9	&	11.41	&	11	&	57.3	&	86.2	&	9	 	&	8	& 	1	\\[3pt]
 8$^-$	&	265.4	&	15.78	&	16	&	60.3	&	102.0   &	25	 	&	25	& 	0	\\[3pt]
10$^-$	&	340.8	&	20.26	&	20	&	58.7	&	122.3   &	45	 	&	46	& 	-1	\\[3pt]
12$^-$	&	417.0	&	24.79	&	25	&	60.0	&	147.1   &	70	 	&	71	& 	-1	\\[3pt]
14$^-$	&	492.7	&	29.29	&	29	&	58.9	&	176.4   &	99	 	&	100	& 	-1	\\[3pt]
16$^-$	&	567.4	&	33.73	&	34	&	59.9	&	210.1   &	133    	&	133	& 	0	\\[3pt]
18$^-$	&	640.2	&	38.06	&	38	&	59.4	&	248.2   &	171    	&	170	& 	1	\\[3pt]
20$^-$	&	711.9	&	42.32	&	42	&	59.0	&	290.5   &	213    	&	211	& 	2	\\[3pt]
\hline
\hline
\end{tabular}
\label{Table 2}
\end{table*}

\begin{table*}[ht]
\caption{$^{170}$Yb data for the Band 2 $sig=1$             } 
\centering
\setlength{\tabcolsep}{4pt}
\begin{tabular}{ccccccccc} 
\hline
\hline
 I &$E_\gamma$&$E_\gamma/2c$& $(2I+k+k'-1)$ & $\Im_{band}^{(2)}$ & $\sum_{}^{} (E_\gamma(I)/2c)$ & $\sum_{}^{} (2I+k+k'-1)$ 
& $\sum_{}^{} (2I+k-1)$	&	$\Delta(k')$ \\[1pt]
$(\hbar)$	& $(keV)$ & & & ($\hbar^2/MeV) $  &   &   &  &\\  
 \hline
  \textbf{5$^-$} 	&	   	&	 	&	 	&	 	&	\textbf{80.0}	  &	\textbf{3}	& 	\textbf{3}	&	\textbf{0}	\\[3pt] 
7 $^-$ 	&	227.5	&	13.53	&	14	&	61.5	&	93.5 	&	17	&	17	&	0	 \\[3pt]
9 $^-$	&	299.2	&	17.79	&	18	&	60.2	&	111.3  &	35	 	&	35	&	0	\\[3pt]
11$^-$	&	369.9	&	21.99	&	22	&	59.5	&	133.3  &	57	 	&	57	&	0	\\[3pt]
13$^-$	&	438.7	&	26.08	&	26	&	59.3	&	159.4  &	83	 	&	83	&	0	\\[3pt]
15$^-$	&	505.7	&	30.07	&	30	&	59.3	&	189.4  &	113	 	&	113	&	0	\\[3pt]
17$^-$	&	570.3	&	33.91	&	34	&	59.6	&	223.3  &	147  	&	147	&	0	\\[3pt]
19$^-$	&	633.8	&	37.68	&	38	&	60.0	&	261.0  &	185  	&	185	&	0	 \\[3pt]
21$^-$	&	694.5	&	41.29	&	41	&	59.0	&	302.3  &	226  	&	227	&	-1	\\[3pt]
\hline
\hline
\end{tabular}
\label{Table 3}
\end{table*}

\begin{table*}[ht]
\caption{$^{170}$Yb data for the Band 3 $sig=0$              } 
\centering
\setlength{\tabcolsep}{4pt}
\begin{tabular}{ccccccccc} 
\hline
\hline
 I &$E_\gamma$&$E_\gamma/2c$& $(2I+k+k'-1)$ & $\Im_{band}^{(2)}$ & $\sum_{}^{} (E_\gamma(I)/2c)$ & $\sum_{}^{} (2I+k+k'-1)$ 
& $\sum_{}^{} (2I+k-1)$	&	$\Delta(k')$ \\[1pt]
$(\hbar)$	& $(keV)$ & & & ($\hbar^2/MeV) $  &   &   &  &\\  
 \hline
  \textbf{6$^-$} 	&	   	&	 	&	 	&	 	&	\textbf{104.8}	  &	\textbf{28}	& 	\textbf{28}	&	\textbf{0}	\\[3pt]
 8$^-$	&	281.9	&	16.76	&	17	&	60.3	&	121.6   &	45	&	45	&	0	\\[3pt]
10$^-$	&	353.9	&	21.04	&	21	&	59.3	&	142.6   &	66	&	66	&	0	\\[3pt]
12$^-$	&	417.2	&	24.80	&	25	&	59.9	&	167.4   &	91	&	91	&	0	\\[3pt]
14$^-$	&	480.7	&	28.58	&	29	&	60.3	&	196.0   &	120	&	120	&	0	\\[3pt]
16$^-$	&	545.8	&	32.45	&	32	&	58.6	&	228.4   &	152 &	153	&	-1	\\[3pt]
\hline
\hline
\end{tabular}
\label{Table 4}
\end{table*}

\begin{table*}[ht]
\caption{$^{170}$Yb data for the Band 3 $sig=1$             } 
\centering
\setlength{\tabcolsep}{4pt}
\begin{tabular}{ccccccccc} 
\hline
\hline
 I &$E_\gamma$&$E_\gamma/2c$& $(2I+k+k'-1)$ & $\Im_{band}^{(2)}$ & $\sum_{}^{} (E_\gamma(I)/2c)$ & $\sum_{}^{} (2I+k+k'-1)$ 
& $\sum_{}^{} (2I+k-1)$	&	$\Delta(k')$ \\[1pt]
$(\hbar)$	& $(keV)$ & & & ($\hbar^2/MeV) $  &   &   &  &\\  
 \hline
  \textbf{5$^-$} 	&	   	&	 	&	 	&	 	&	\textbf{98.7}	  &	\textbf{22}	& 	\textbf{21}	&	\textbf{1}	\\[3pt] 
 7$^-$	&	243.2	&	14.46	&	14	&	57.6	&	113.2   &	36	&	36	&	1	\\[3pt]
 9$^-$	&	317.5	&	18.88	&	19	&	59.8	&	132.1   &	55	&	55	&	0	\\[3pt]
11$^-$	&	382.9	&	22.76	&	23	&	60.1	&	154.8   &	78	&	78	&	0	\\[3pt]
13$^-$	&	446.4	&	26.54	&	27	&	60.5	&	181.4   &	105	&	105	&	0	\\[3pt]
15$^-$	&	517.4	&	30.76	&	31	&	59.9	&	212.1   &	136 &	136	&	0	\\[3pt]
\hline
\hline
\end{tabular}
\label{Table 5}
\end{table*}

\begin{table*}[ht]
\caption{$^{170}$Yb data for the Band 6 $sig=1$              } 
\centering
\setlength{\tabcolsep}{4pt}
\begin{tabular}{ccccccccc} 
\hline
\hline
 I &$E_\gamma$&$E_\gamma/2c$& $(2I+k+k'-1)$ & $\Im_{band}^{(2)}$ & $\sum_{}^{} (E_\gamma(I)/2c)$ & $\sum_{}^{} (2I+k+k'-1)$ 
& $\sum_{}^{} (2I+k-1)$	&	$\Delta(k')$ \\[1pt]
$(\hbar)$	& $(keV)$ & & & ($\hbar^2/MeV) $  &   &   &  &\\  
 \hline
  \textbf{5$^+$} 	&	   	&	 	&	 	&	 	&	\textbf{86.8}	  &	\textbf{10}	& 	\textbf{14}	&	\textbf{-4}	\\[3pt] 
7$^+$ 	&	320.6	&	19.06	&	19	&	59.3	&	105.9	&	29	&	30	&	-1	\\[3pt]
9$^+$	&	389.1	&	23.13	&	23	&	59.1	&	129.0   &	52	&	50	&	2	\\[3pt]
11$^+$	&	433.8	&	25.79	&	26	&	59.9	&	154.8   &	78	&	74	&	4	\\[3pt]
13$^+$	&	463.2	&	27.54	&	28	&	60.4	&	182.3   &	106	&	102	&	4	\\[3pt]
15$^+$	&	491.1	&	29.20	&	29	&	59.1	&	211.5   &	135	&	134	&	1	\\[3pt]
17$^+$	&	507.0	&	30.14	&	30	&	59.2	&	241.7   &	165 &	170	&	5	\\[3pt]
\hline
\end{tabular}
\label{Table 6}
\end{table*}

\begin{table*}[ht]
\caption{$^{170}$Yb data for the Band 7 $sig=0$             } 
\centering
\setlength{\tabcolsep}{4pt}
\begin{tabular}{ccccccccc} 
\hline
\hline
 I &$E_\gamma$&$E_\gamma/2c$& $(2I+k+k'-1)$ & $\Im_{band}^{(2)}$ & $\sum_{}^{} (E_\gamma(I)/2c)$ & $\sum_{}^{} (2I+k+k'-1)$  
& $\sum_{}^{} (2I+k-1)$	&	$\Delta(k')$ \\[1pt]
$(\hbar)$	& $(keV)$ & & & ($\hbar^2/MeV) $  &   & \\  
\hline
  \textbf{4$^+$} 	&	   	&	 	&	 	&	 	&	\textbf{79.0}	  &	\textbf{3}	& 	\textbf{5}	&	\textbf{-2}	\\[3pt] 
6$^+$ 	&	271.6	&	16.15	&	16	&	58.9	&	95.2	&	19	&	20	&	-1	\\[3pt]
8$^+$	&	352.8	&	20.98	&	21	&	59.5	&	116.2   &	40	&	39	&	1	\\[3pt]
10$^+$	&	418.7	&	24.89	&	25	&	59.7	&	141.1   &	65	&	62	&	3	\\[3pt]
12$^+$	&	454.0	&	26.99	&	27	&	59.5	&	168.0   &	92	&	89	&	3	\\[3pt]
14$^+$	&	480.5	&	28.57	&	29	&	60.4	&	196.6   &	121	&	120	&	1	\\[3pt]
16$^+$	&	526.0	&	31.27	&	31	&	58.9	&	227.9   &	152 &	155	&	-3	\\[3pt]
\hline
\hline
\end{tabular}
\label{Table 7}
\end{table*}

\begin{table*}[ht]
\caption{$^{170}$Yb data for the Band 8 $sig=0$              } 
\centering
\setlength{\tabcolsep}{4pt}
\begin{tabular}{ccccccccc} 
\hline
\hline
 I &$E_\gamma$&$E_\gamma/2c$& $(2I+k+k'-1)$ & $\Im_{band}^{(2)}$ & $\sum_{}^{} (E_\gamma(I)/2c)$ & $\sum_{}^{} (2I+k+k'-1)$  
& $\sum_{}^{} (2I+k-1)$	&	$\Delta(k')$ \\[1pt]
$(\hbar)$	& $(keV)$ & & & ($\hbar^2/MeV) $  &   & \\
\hline
  \textbf{4$^+$} 	&	   	&	 	&	 	&	 	&	\textbf{83.8}	  &	\textbf{7}	& 	\textbf{10}	&	\textbf{-3}	\\[3pt] 

 6$^+$ 	&	260.4	&	15.48	&	15	&	57.6	&	99.2	&	22	&	24	&	-2	\\[3pt]
 8$^+$	&	340.4	&	20.24	&	20	&	58.8	&	119.5   &	42	&	42	&	0	\\[3pt]
10$^+$	&	403.1	&	23.97	&	24	&	59.5	&	143.4   &	66	&	64	&	2	\\[3pt]
12$^+$	&	446.8	&	26.56	&	27	&	60.4	&	170.0   &	93	&	90	&	3	\\[3pt]
14$^+$	&	474.0	&	28.18	&	28	&	59.1	&	198.2   &	121	&	120	&	1	\\[3pt]
16$^+$	&	511.0	&	30.38	&	30	&	58.7	&	228.6   &	151	&	154	&	-3	\\[3pt]
\hline
\hline
\end{tabular}
\label{Table 8}
\end{table*}

\begin{table*}[ht]
\caption{$^{170}$Yb data for the Band 9 $sig=0$             } 
\centering
\setlength{\tabcolsep}{4pt}
\begin{tabular}{ccccccccc} 
\hline
\hline
 I &$E_\gamma$&$E_\gamma/2c$& $(2I+k+k'-1)$ & $\Im_{band}^{(2)}$ & $\sum_{}^{} (E_\gamma(I)/2c)$ & $\sum_{}^{} (2I+k+k'-1)$  
& $\sum_{}^{} (2I+k-1)$	&	$\Delta(k')$ \\[1pt]
$(\hbar)$	& $(keV)$ & & & ($\hbar^2/MeV) $  &   & \\
\hline
  \textbf{4$^+$} 	&	   	&	 	&	 	&	 	&	\textbf{76.8}	  &	\textbf{0}	& 	\textbf{-1}	&	\textbf{1}	\\[3pt] 
6$^+$ 	&	228.2	&	13.57	&	14	&	61.3	&	90.4	&	14	&	12	&	2	\\[3pt]
8$^+$	&	281.8	&	16.75	&	17	&	60.3	&	107.2   &	31	&	29	&	2	\\[3pt]
10$^+$	&	331.9	&	19.73	&	20	&	60.3	&	126.9   &	51	&	50	&	1	\\[3pt]
12$^+$	&	389.2	&	23.14	&	23	&	59.1	&	150.0   &	74	&	75	&	-1	\\[3pt]
14$^+$	&	462.4	&	27.49	&	27	&	58.4	&	177.5   &	101	&	104	&	-3	\\[3pt]
16$^+$	&	560.6	&	33.33	&	33	&	58.9	&	210.8   &	134 &	137	&	-3	\\[3pt]
18$^+$	&	659.4	&	39.20	&	39	&	59.1	&	250.0   &	173	&	174	&	-1	\\[3pt]
\hline
\hline
\end{tabular}
\label{Table 9}
\end{table*}

\begin{table*}[ht]
\caption{$^{170}$Yb data for the Band 10 $sig=0$              } 
\centering
\setlength{\tabcolsep}{4pt}
\begin{tabular}{ccccccccc} 
\hline
\hline
 I &$E_\gamma$&$E_\gamma/2c$& $(2I+k+k'-1)$ & $\Im_{band}^{(2)}$ & $\sum_{}^{} (E_\gamma(I)/2c)$ & $\sum_{}^{} (2I+k+k'-1)$  
& $\sum_{}^{} (2I+k-1)$	&	$\Delta(k')$ \\[1pt]
$(\hbar)$	& $(keV)$ & & & ($\hbar^2/MeV) $  &   & \\
\hline
  \textbf{4$^+$} 	&	   	&	 	&	 	&	 	&	\textbf{93.5}	  &	\textbf{17}	& 	\textbf{17}	&	\textbf{0}	\\[3pt] 

 6$^-$ 	&	220.5	&	13.11	&	13	&	59.0	&	106.6	&	30	&	31	&	-1	\\[3pt]
 8$^-$	&	303.3	&	18.03	&	18	&	59.3	&	124.7   &	48	&	49	&	-1	\\[3pt]
10$^-$	&	381.0	&	22.65	&	23	&	60.4	&	147.3   &	71	&	71	&	0	\\[3pt]
12$^-$	&	449.4	&	26.72	&	27	&	60.1	&	174.0   &	98	&	97	&	1	\\[3pt]
14$^-$	&	510.6	&	30.36	&	30	&	58.8	&	204.4   &	128	&	127	&	1	\\[3pt]
16$^-$	&	574.0	&	34.13	&	34	&	59.2	&	238.5   &	162	&	161	&	1	\\[3pt]
\hline
\hline
\end{tabular}
\label{Table 10}
\end{table*}

\begin{table*}[ht]
\caption{$^{170}$Yb data for the Band 11 $sig=1$              } 
\centering
\setlength{\tabcolsep}{4pt}
\begin{tabular}{ccccccccc} 
\hline
\hline
 I &$E_\gamma$&$E_\gamma/2c$& $(2I+k+k'-1)$ & $\Im_{band}^{(2)}$ & $\sum_{}^{} (E_\gamma(I)/2c)$ & $\sum_{}^{} (2I+k+k'-1)$  
& $\sum_{}^{} (2I+k-1)$	&	$\Delta(k')$ \\[1pt]
$(\hbar)$	& $(keV)$ & & & ($\hbar^2/MeV) $  &   & \\
\hline
  \textbf{5$^+$} 	&	   	&	 	&	 	&	 	&	\textbf{89.8}	  &	\textbf{13}	& 	\textbf{10}	&	\textbf{3}	\\[3pt] 
7$^-$ 	&	202.0?	&	12.01	&	12	&	59.4	&	101.8	&	25	&	25	&	0	\\[3pt]
9$^-$	&	292.9	&	17.41	&	17	&	58.0	&	119.2   &	42	&	44	&	-2	\\[3pt]
11$^-$	&	382.6	&	22.75	&	23	&	60.1	&	142.0   &	65	&	67	&	-2	\\[3pt]
13$^-$	&	467.5	&	27.79	&	28	&	59.9	&	169.8   &	93	&	94	&	-1	\\[3pt]
15$^-$	&	546.1	&	32.47	&	32	&	58.6	&	202.2   &	125	&	125	&	0	\\[3pt]
17$^-$	&	616.0	&	36.62	&	37	&	60.1	&	238.9   &	162	&	160	&	2	\\[3pt]
\hline
\hline
\end{tabular}
\label{Table 11}
\end{table*}

\begin{table}[h]
\caption{$^{170}$Yb linking transitions Band 2 $sig=0$ to Band 1 $sig=0$} 
\centering
\begin{tabular}{cccc} 
\hline
\hline
 I &$E_\gamma$&$E_\gamma/2c$& $(-2I+k')$  \\[1pt]
$(\hbar)$	& $(keV)$ & &  \\  
\hline
 4$^-$	&	981.0	&	58.32	&	-18			\\[3pt]
\hline
\hline
\end{tabular}
\label{Table 12}
\end{table}

\begin{table}[h]
\caption{$^{170}$Yb linking transitions Band 2 $sig=1$ to Band 1 $sig=0$} 
\centering
\begin{tabular}{cccc} 
\hline
\hline
 I &$E_\gamma$&$E_\gamma/2c$& $(-2I+k')$  \\[1pt]
$(\hbar)$	& $(keV)$ & &  \\  
\hline
5$^-$	&	1067.7	&	63.48	&	-13			\\[3pt]
7$^-$	&	999.3	&	59.41	&	-17			\\[3pt]
9$^-$	&	908.8	&	54.03	&	-22			\\[3pt]
11$^-$	&	804.3	&	47.82	&	-28			\\[3pt]
13$^-$	&	697.5	&	41.47	&	\underline{-34}		\\[3pt]                                                                          
5$^-$	&	771.8	&	45.89	&	\underline{-31}		\\[3pt]
7$^-$	&	609.2	&	36.22	&	-40			\\[3pt]
\hline						
\hline
\end{tabular}
\label{Table 13}
\end{table}

\begin{table}[h]
\caption{$^{170}$Yb crossover transitions Band 3 $sig=0$ to Band 3 $sig=1$} 
\centering
\begin{tabular}{cccc} 
\hline
\hline
 I &$E_\gamma$&$E_\gamma/2c$& $(I+k+k')$  \\[1pt]
$(\hbar)$	& $(keV)$ & &  \\  
\hline
 6$^-$	&	102.4	&	6.09	&	6			\\[3pt]
\hline
\hline
\end{tabular}
\label{Table 14}
\end{table}

\begin{table}[h]
\caption{$^{170}$Yb linking transitions Band 3 $sig=1$ to Band 1 $sig=0$} 
\centering
\begin{tabular}{cccc} 
\hline
\hline
 I &$E_\gamma$&$E_\gamma/2c$& $(-2I+k')$  \\[1pt]
$(\hbar)$	& $(keV)$ & &  \\  
\hline
 5$^-$	&	1382.9	&	82.22	&	6				\\[3pt]
 7$^-$	&	1329.8	&	79.06	&	\underline{2}$^*$		\\[3pt]
 9$^-$	&	1257.6	&	74.77	&	\underline{-2}			\\[3pt]
 5$^-$	&	1086.8	&	64.61	&	\underline{-12}			\\[3pt]
 7$^-$	&	939.6	&	55.86	&	\underline{-21}			\\[3pt]
 9$^-$	&	783.1	&	46.56	&	\underline{-30}			\\[3pt]
\hline
\hline
\end{tabular}
\label{Table 15}
\end{table}

\begin{table}[h]
\caption{$^{170}$Yb linking transitions Band 6 $sig=1$ to Band 1 $sig=0$} 
\centering
\begin{tabular}{cccc} 
\hline
\hline
 I &$E_\gamma$&$E_\gamma/2c$& $(-2I+k')$  \\[1pt]
$(\hbar)$	& $(keV)$ & &  \\  
\hline
 5$^+$	&	1182.2	&	70.29	&	-6 				\\[3pt]
 7$^+$	&	1207.0	&	71.76	&	 \underline{-5}			\\[3pt]
 5$^+$	&	886.5	&	52.71	&	 \underline{-24}		\\[3pt]
 7$^+$	&	817.1	&	48.58	&	 \underline{-27}		\\[3pt]
 9$^+$	&	732.9	&	43.57	&	 \underline{-33}		\\[3pt]
\hline
\hline
\end{tabular}
\label{Table 16}
\end{table}

\begin{table}[h]
\caption{$^{170}$Yb linking transitions Band 7 $sig=0$ to Band 1 $sig=0$} 
\centering
\begin{tabular}{cccc} 
\hline
\hline
 I &$E_\gamma$&$E_\gamma/2c$& $(-2I+k')$  \\[1pt]
$(\hbar)$	& $(keV)$ & &  \\  
\hline
 4$^+$	&	1051.8	&	62.53	&	-13		\\[3pt]
 6$^+$	&	1028.1	&	61.12	&	-15		\\[3pt]
 8$^+$	&	990.8	&	58.91	&	-17		\\[3pt]
10$^+$	&	935.3	&	55.61	&	-20		\\[3pt]
\hline
\hline
\end{tabular}
\label{Table 17}
\end{table}

\begin{table}[h]
\caption{$^{170}$Yb linking transitions Band 8 $sig=0$ to Band 1 $sig=0$} 
\centering
\begin{tabular}{cccc} 
\hline
\hline
 I &$E_\gamma$&$E_\gamma/2c$& $(-2I+k')$  \\[1pt]
$(\hbar)$	& $(keV)$ & &  \\  
\hline
 4$^+$	&	1131.3	&	67.26	&	-9		\\[3pt]
 6$^+$	&	1095.8	&	65.15	&	-11		\\[3pt]
 8$^+$	&	1046.0	&	62.19	&	-14		\\[3pt]
10$^+$	&	974.8	&	57.95	&	\underline{-19}	\\[3pt]
\hline
\hline
\end{tabular}
\label{Table 18}
\end{table}

\begin{table}[h]
\caption{$^{170}$Yb linking transitions Band 9 $sig=0$ to Band 1 $sig=0$} 
\centering
\begin{tabular}{cccc} 
\hline
\hline
 I &$E_\gamma$&$E_\gamma/2c$& $(-2I+k')$  \\[1pt]
$(\hbar)$	& $(keV)$ & &  \\  
\hline
 4$^+$	&	1014.7	&	60.33	&	-16		\\[3pt]
 6$^+$	&	948.0	&	56.36	&	-20		\\[3pt]
 8$^+$	&	840.1	&	49.95	&	-26		\\[3pt]
10$^+$	&	697.8	&	41.49	&	\underline{-23}	\\[3pt]
12$^+$	&	540.6	&	32.14	&	\underline{-43}	\\[3pt]
 6$^+$	&	1243.6	&	73.94	&	-2		\\[3pt]
 8$^+$	&	1230.3	&	73.15	&	-3		\\[3pt]
10$^+$	&	1172.3	&	69.70	&	-6		\\[3pt]
12$^+$	&	1086.8	&	64.61	&	-11		\\[3pt]
14$^+$	&	1003.3	&	59.65	&	-16		\\[3pt]
16$^+$	&	966.9	&	57.49	&	\underline{-18}	\\[3pt]
18$^+$	&	1012.4	&	60.19	&	-16		\\[3pt]
\hline
\hline
\end{tabular}
\label{Table 19}
\end{table}

\begin{table}[h]
\caption{$^{170}$Yb linking transitions Band 10 $sig=1$ to Band 1 $sig=0$} 
\centering
\begin{tabular}{cccc} 
\hline
\hline
 I &$E_\gamma$&$E_\gamma/2c$& $(-2I+k')$  \\[1pt]
$(\hbar)$	& $(keV)$ & &  \\  
\hline
4$^-$	&	1295.7	&	77.03	&	1				\\[3pt]
6$^-$	&	1220.2	&	72.54	&	\underline{-4}			\\[3pt]
8$^-$	&	1133.6	&	67.40	&	-9				\\[3pt]
\hline
\hline
\end{tabular}
\label{Table 20}
\end{table}

\begin{table}[h]
\caption{$^{170}$Yb linking transitions Band 11 $sig=1$ to Band 1 $sig=0$} 
\centering
\begin{tabular}{cccc} 
\hline
\hline
 I &$E_\gamma$&$E_\gamma/2c$& $(-2I+k')$  \\[1pt]
$(\hbar)$	& $(keV)$ & &  \\  
\hline
 5$^-$	&	1232.8	&	73.29	&	-3				\\[3pt]
 7$^-$	&	1139.1	&	67.72	&	\underline{-9}			\\[3pt]
 9$^-$	&	1042.1	&	61.96	&	-14				\\[3pt]
11$^-$	&	950.5	&	56.51	&	\underline{-20}			\\[3pt]
13$^-$	&	872.3	&	51.86	&	-24				\\[3pt]
15$^-$	&	821.4	&	48.83	&	-27				\\[3pt]
17$^-$	&	822	&	48.87	&	-27				\\[3pt]
\hline
\hline
\end{tabular}
\label{Table 21}
\end{table}


\begin{thebibliography}{999}

\bibitem{Nica2024_1}
N. Nica, At. Data Nucl. Data Tables 160 (2024) 101682.
https://doi.org/10.1016/j.adt.2024.101682

\bibitem{Nica2024_2}
N. Nica, EPJ Web Conf. 304 (2024) 04003.
https://doi.org/10.1051/epjconf/202430404003

\bibitem{Richardson2026}
K.A. Richardson, S. Trifinopoulos, M. Williams,
Commun. AI Comput. 1 (2026) 20.
https://doi.org/10.1038/s44488-026-00017-9


\bibitem{Bohr--Mottelson}
A. Bohr, B.R. Mottelson,
Nuclear Structure, vol. 2,
W.A. Benjamin, New York (1975).

\bibitem{1992HE05}
B. Herskind et al., Phys. Lett. B 276 (1992) 4--10.
https://doi.org/10.1016/0370-2693(92)90533-A

\bibitem{2002BR10}
A. Bracco, S. Leoni,
Rep. Prog. Phys. 65 (2002) 299--352.
https://doi.org/10.1088/0034-4885/65/2/204

\bibitem{1998AR08}
D.E. Archer et al., Phys. Rev. C 57 (1998) 2924.
https://doi.org/10.1103/PhysRevC.57.2924

\bibitem{1995BB19}
C. Baktash, B. Haas, W. Nazarewicz,
Annu. Rev. Nucl. Part. Sci. 45 (1995) 485--541.
https://doi.org/10.1146/annurev.ns.45.120195.002413

\bibitem{Rikitake1958}
T. Rikitake,
Proc. Cambridge Philos. Soc. 54 (1958) 89--105.
https://doi.org/10.1017/S0305004100033223

\bibitem{BullardGubbins1971}
E. Bullard, D. Gubbins, Nature 232 (1971) 548--549.
https://doi.org/10.1038/232548b0

\end{thebibliography}
\end{document}